\documentclass{article}
\usepackage[a4paper,margin=2.5cm]{geometry}
\usepackage{times}
\usepackage[authoryear,round]{natbib}
\date{}

\usepackage{amsmath,amsthm,amsfonts,amssymb, bbm}
\usepackage{booktabs}
\usepackage{comment}
\usepackage{graphicx}
\usepackage{hyperref}
\usepackage{placeins}
\usepackage{subcaption}
\usepackage{url}
\usepackage{xspace}
\usepackage{xcolor}
\usepackage{todonotes}
\usepackage{float}
\usepackage{tabularx}
\usepackage{array}

\usepackage[most]{tcolorbox}
\usepackage{algorithm}
\usepackage[noend]{algpseudocode}
\usepackage{amsmath,amssymb}
\usepackage{algorithm}
\usepackage{algpseudocode}
\usepackage[most]{tcolorbox}
\newenvironment{CFblock}[2]{%
    \par\noindent
    \def\CFblocklabel{#2}%
    \def\CFblockcolor{#1}%
    \begin{minipage}[c]{0.77\linewidth}
    \begin{tcolorbox}[
        colback=#1!3,
        colframe=#1!65!black,
        boxrule=0.8pt,
        arc=2mm,
        left=2mm,
        right=2mm,
        top=1mm,
        bottom=1mm,
        before skip=3pt,
        after skip=3pt
    ]
}{%
    \end{tcolorbox}
    \end{minipage}
    \hfill
    \begin{minipage}[c]{0.20\linewidth}
        \centering
        \color{\CFblockcolor!65!black}
        \CFblocklabel
    \end{minipage}
    \par
}

\newcolumntype{Y}[1]{>{\raggedright\arraybackslash\hsize=#1\hsize}X}

\newtheorem{theorem}{Theorem}

\newtheorem{proposition}[theorem]{Proposition}
\newtheorem{lemma}[theorem]{Lemma}

\newtheorem{definition}[theorem]{Definition}

\newcommand{\np}{\operatorname{nc}}
\newcommand{\cons}{\operatorname{cons}}
\newcommand{\rob}{\operatorname{rob}}
\newcommand{\cf}{\ensuremath{\textsc{CF}_{\rho}}\xspace}

\algrenewcommand{\algorithmicrequire}{\textbf{Input:}}
\algrenewcommand{\algorithmicensure}{\textbf{Output:}}

\title{\begin{center}
    Harnessing Randomization in \\
Learning-Augmented Contract Scheduling
\end{center}}

\author{
\makebox[\textwidth][c]{%
    \textbf{Imrane Zaakour}$^{1,2,3}$
    \qquad\qquad
    \textbf{Mathis Degryse}$^{4}$
    \qquad\qquad
    \textbf{Christoph Dürr}$^{4,5}$
}
\\[1ex]
\makebox[\textwidth][c]{%
    \textbf{Vianney Perchet}$^{3,6}$
    \qquad\qquad
    \textbf{Spyros Angelopoulos}$^{1,5}$
}
\\[1.5ex]
\makebox[\textwidth][c]{%
    \small
    $^{1}$International Laboratory on Learning Systems (ILLS), Montreal, Canada
}
\\[-0.2ex]
\makebox[\textwidth][c]{%
    \small
    $^{2}$CentraleSupélec, Université Paris-Saclay, France
}
\\[-0.2ex]
\makebox[\textwidth][c]{%
    \small
    $^{3}$CREST, ENSAE Paris, FairPlay Joint Team, France
}
\\[-0.2ex]
\makebox[\textwidth][c]{%
    \small
    $^{4}$Sorbonne University, LIP6, Paris, France
}
\\[-0.2ex]
\makebox[\textwidth][c]{%
    \small
    $^{5}$CNRS, France
}
\\[-0.2ex]
\makebox[\textwidth][c]{%
    \small
    $^{6}$Criteo AI Lab, France
}
}

\begin{document}

\maketitle

\begingroup
\renewcommand{\thefootnote}{}
\footnotetext{%
    \href{mailto:imrane.zaakour@centralesupelec.fr}
    {\texttt{contact: imrane.zaakour@ensae.fr}}%
}
\endgroup

\begin{abstract}
Contract scheduling is a fundamental framework for systems that trade computation time for solution quality when the available running time is unknown. While deterministic contract schedules have been extensively studied, the benefits of randomization remain largely unexplored. In this work, we study randomized contract scheduling both in the classical, agnostic setting and in the presence of predictions. First, we settle the agnostic setting by proving a tight lower bound on the best-possible performance of a randomized schedule. We then address  \emph{learning-augmented} contract scheduling, where the scheduler receives a prediction of the interruption time. We characterize the consistency--robustness tradeoff by providing a lower bound and a randomized schedule with nearly matching guarantees. We further mitigate the brittleness inherent in consistency-optimized algorithms via smoothing, obtaining provably gradual degradation under prediction error at only a small cost in consistency. Finally, we give the first analysis of a general sequential learning game that uses historical prediction data to calibrate trust in subsequent predictions, and determine the appropriate smoothness. Our theoretical and experimental results demonstrate that randomization can significantly improve the performance of interruptible systems based on contract scheduling.
\end{abstract}

\section{Introduction}
\label{sec:introduction}

The ability to trade computation time for solution quality is central to  intelligent systems operating under uncertainty. In many applications, including medical diagnosis, robotic planning, autonomous systems, and financial decision making, the available computation time is determined by external events and is therefore unknown to the algorithm. For example, a medical system must be capable of producing a diagnosis at any critical time, e.g., if the patient experiences a sudden complication. 
This raises the question of designing systems whose performance improves as computation progresses, while remaining efficient when execution is terminated unexpectedly.

A rich body of work has studied this challenge through the framework of {\em anytime} algorithms, which provide a principled way of trading computation time for solution quality. Within this framework,~\citep{DBLP:journals/ai/ZilbersteinR96} introduced the distinction between {\em interruptible} and {\em contract} algorithms. Interruptible algorithms can be queried at arbitrary times during their execution and return a progressively improving solution. Contract algorithms, in contrast, require the available computation time to be specified in advance: when allowed to run for at least this prescribed contract length, they guarantee a valid output, but they may fail to provide a meaningful solution if interrupted earlier. Despite this limitation, contract algorithms are often easier to design and implement, making them attractive building blocks for systems operating under computational constraints.

{\em Contract scheduling} provides a general methodology for building interruptible systems from contract algorithms by repeatedly executing the contract algorithm with increasing contract lengths~\citep{RZ.1991.composing}. More precisely, a schedule is specified by the sequence of lengths allocated to{} these executions, with the objective of guaranteeing that, at any possible interruption time, the system has completed a sufficiently long contract to provide a high-quality solution. For example, consider the doubling schedule, in which the $i$-th contract has length $2^i$. If an interruption occurs at time $T$, then the longest completed contract has length at least $T/4$, regardless of the value of $T$. The factor $4$ captures the overhead introduced by not knowing the interruption time in advance and by allocating computation to a sequence of contracts rather than to a single execution.

Formally, given a contract algorithm $A$, a contract schedule is defined as an increasing sequence $X=(x_i)_{i\geq 0}$, where $x_i$ denotes the length of the $i$-th contract execution of $A$. The performance of a schedule is measured by its {\em acceleration ratio}~\citep{RZ.1991.composing}. Let $\ell(X,T)$ denote the length of the longest contract completed by time $T$. The acceleration ratio of $X$ is defined as
\begin{equation}
    R(X)=\sup_{T} \frac{T}{\ell(X,T)}.
    \label{eq:acc.ratio}
\end{equation}
This measure captures the worst-case loss incurred by using a schedule that does not know the interruption time in advance. The optimal deterministic acceleration ratio is equal to $4$, achieved by the doubling schedule $X=(2^i)_{i\geq 0}$, and no deterministic schedule can achieve a smaller value.

Contract scheduling has an extensive  literature spanning AI and real-time systems. Beyond the single-processor setting, where the doubling schedule achieves the optimal deterministic acceleration ratio of 4, a rich body of work has investigated more complex environments including multiprocessor systems~\citep{BPZF.2002.scheduling}, multiple concurrent problem instances~\citep{ZilbersteinCC03}, and combinations of these settings~\citep{steins,aaai06:contracts}. Other directions have considered relaxed interruption models~\citep{soft-contracts}, alternative performance measures~\citep{ALO:multiproblem}, adaptive schedules~\citep{DBLP:journals/jcss/AngelopoulosP23}, end guarantees on completion time~\citep{DBLP:conf/ijcai/0001J19}, and learning-augmented settings~\citep{DBLP:conf/aaai/0001K21,DBLP:conf/ijcai/0001BD024}. 

Contract scheduling belongs in a broader class of {\em sequencing} problems under uncertainty, including problems such as {\em searching on the infinite line}~\citep{beck:yet.more} and {\em online bidding}~\citep{ChrobakKNY08,ChrKen06}. Such problems require committing to a sequence of actions (such as contract lengths, search lengths, or bids) without knowing the event determining  its quality (i.e., the interruption time, or hider's position, or target value, respectively). The performance is evaluated against an optimal strategy that knows the relevant event in advance, typically using a worst-case metric such as the {\em competitive ratio}~\citep{borodin1998online}.

Randomization has been a powerful tool in online search and online bidding, where randomized strategies are known to outperform deterministic ones and their optimal competitive ratios are well understood~\citep{Gal80, ray:2randomized,ChrobakKNY08, angelopoulos2026learning}. This raises the natural question of whether randomization can similarly improve contract scheduling. However, randomized contract schedules remain largely unexplored: the only existing result provides an upper bound of 2.455 on the randomized acceleration ratio~\citep{spyros:rays}, without showing whether this bound is tight. Moreover, even in settings where the scheduler is provided with predictions about the interruption time, all existing approaches rely on deterministic strategies~\citep{DBLP:conf/aaai/0001K21,DBLP:conf/ijcai/0001BD024, angelopoulos2026decision}, and the potential benefits of randomization in this prediction-based setting remain completely unknown.

\subsection{Contribution}
\label{subsec:contribution}

We investigate the power of randomization in contract scheduling, both in the classical, i.e., agnostic setting, and in the presence of predictions. We first settle the agnostic setting by proving a matching lower bound on the acceleration ratio (Theorem~\ref{thm:vanilla.lower}). Together with the upper bound of~\citep{spyros:rays}, this establishes that the optimal randomized acceleration ratio is equal to $2.455$.

We then consider the learning-augmented setting, where the scheduler receives a prediction of the interruption time. We first study the {\em consistency--robustness} tradeoff, a standard performance criterion in learning-augmented algorithms. Here, consistency measures the performance under error-free prediction, whereas robustness is the worst-case acceleration ratio under arbitrary prediction error~\citep{DBLP:conf/icml/LykourisV18}.
We derive a lower bound on the consistency--robustness tradeoff 
(Theorem~\ref{thm:cons-lower-bound}). We then design and analyze a schedule whose consistency nearly matches this lower bound for every robustness $R\geq 2.65$ (Theorem~\ref{thm:upper.easy}). For $R\in[2.455,2.65)$, the same performance analysis applies, however the feasibility is supported by computer-assisted verification.


While our learning-augmented schedule is near-optimal with respect to consistency and robustness, it exhibits a common limitation of algorithms optimizing this tradeoff: brittleness, whereby even small prediction errors can lead to significant performance degradation. We address this issue using a smoothing approach, showing that smooth degradation can be enforced at only a small loss in consistency (Theorem~\ref{thm:smoothness_guarantees}). Furthermore, we introduce and study a general sequential game in which the algorithm uses the oracle's past performance to estimate its error and adapt the degree of smoothness so as to optimize overall performance (Theorem~\ref{thm:learning_smoothness}). This departs from previous work based on a single, static prediction by allowing past prediction performance to guide future decisions. An experimental evaluation demonstrates that our schedules consistently outperform the state of the art.


From a technical perspective, our approach relies on an abstraction that we call \emph{contract function}, extending the framework recently developed for online bidding~\citep{degryse2026pareto,lee2026optimal}. This abstraction replaces  discrete randomized schedules with continuous objects, allowing for a more systematic analysis. Despite this conceptual similarity, contract scheduling presents fundamentally different challenges. The key distinction is that online bidding minimizes the cost appearing in the numerator of the competitive ratio, whereas contract scheduling maximizes the longest completed contract, which appears in the denominator of the acceleration ratio. Consequently, key tools for bidding no longer apply. In particular, local exchange arguments establishing the equivalence between bidding functions and strategies do not carry over to contract scheduling, making the correspondence between contract functions and schedules considerably more delicate. 

Moreover, whereas optimal bidding functions can be characterized through {\em positive} delay differential equations, contract scheduling gives rise to a {\em mixed} delay differential equation, which is significantly harder to analyze. This loss of positivity complicates both the derivation of candidate schedules and the proof of their feasibility and performance guarantees. We overcome these obstacles using tools from complex analysis such as Laplace-transform methods, which provide the analytical and computational machinery required to certify the guarantees of our schedules.


\subsection{Further Related Work}
\label{subsec:further_related_work}

Algorithms augmented with a machine-learned prediction oracle have witnessed remarkable growth in recent years, starting with the seminal works~\citep{DBLP:conf/icml/LykourisV18,NIPS2018_8174}. In particular, several works have studied the tradeoff between performance when predictions are accurate and worst-case guarantees when predictions are unreliable. This consistency-robustness perspective has been investigated in a variety of problems, including caching, covering, energy management, and search~\citep{sun_pareto-optimal_2021,DBLP:conf/eenergy/Lee0HL24,DBLP:conf/icml/BenomarCP025,bamas2020primal,DBLP:conf/aistats/ChristiansonSW23,almanza2021online}. For contract scheduling,~\citep{DBLP:conf/aaai/0001K21} gave optimal tradeoffs for deterministic algorithms. In contrast, the study of randomized consistency-robustness tradeoffs is more recent and has been explored for problems such as ski rental~\citep{wei2020optimal}, search games~\citep{angelopoulos2026search}, and online bidding, for which the recent works~\citep{degryse2026pareto,lee2026optimal} gave optimal randomized strategies.

\section{A Tight Bound for Agnostic Contract Scheduling}
\label{sec:a_tight_bound_for_randomized_contract_scheduling}

We begin with the study of the agnostic setting, in which the scheduler has no prediction of the interruption time. Let $X=(x_i)_{i \in \mathbb{Z}}$\footnote{As in previous work on contract scheduling and related incremental allocation problems, we consider bi-infinite sequences;  e.g.,~\citep{DBLP:conf/ijcai/0001BD024}. This convention simplifies exposition and avoids additional technical assumptions, such as requiring that the interruption occurs after at least a contract has been completed.} denote a schedule in which the contract lengths $x_i$ are random variables. Following~\citep{spyros:rays}, the acceleration ratio is defined as
\begin{equation}
R(X)=\sup_{T} \frac{T}{\mathbb{E}[\ell(X,T)]}.
\label{eq:acc.ratio.randomized}
\end{equation} 
Define 
\begin{equation}
    R^* =\inf_{b>1} \frac{b^2 \log b}{(b-1)^2} \approx 2.455.    
    \label{eq:rho}
\end{equation}

The following upper bound, due to~\citep{spyros:rays} shows that an acceleration ratio at most $R^*$ can be achieved by schedules with geometrically increasing lengths, and a random shift in $[0,1]$.

\begin{theorem}
Given $b>1$ and $\lambda \sim \mathcal{U}[0,1]$, the schedule $X=(b^{i+\lambda})_{i\in \mathbb Z}$ has acceleration ratio equal to $\frac{b^2 \log b}{(b-1)^2}$. Thus, there exists a schedule of acceleration ratio at most $R^*$.
\label{thm:vanilla.upper}
\end{theorem}

We show a tight lower bound that establishes the optimality of such geometric schedules.

\begin{theorem}
For any schedule $X$ and every $\varepsilon>0$, it holds that $R(X)\geq R^* - \varepsilon$.
\label{thm:vanilla.lower}
\end{theorem}

\begin{proof}[Proof sketch]
Using Yao’s principle \citep{yao1977probabilistic}, it suffices to give a matching lower bound on the expected acceleration ratio of a deterministic schedule, for an appropriately chosen distribution for the interruption; specifically, we consider a log-uniform distribution. This choice is motivated by the scale invariance of contract scheduling. The log-uniform distribution has density proportional to $1/t$ , so every interval $[a,ca]$ has the same probability, independently of $a$, provided it lies within the support. This prevents any schedule from gaining an advantage simply by choosing large contract lengths. 
The technical part consists of decomposing the acceleration ratio over consecutive completion-time intervals, and obtaining a telescoping sum arbitrarily close to $R^*$, as the support of the distribution tends to infinity. 
\end{proof}


\section{The Learning-Augmented Setting}
\label{sec:learning_augmented_contract_scheduling}
In this section, we study the learning-augmented setting and prove near-matching upper and lower bounds on the consistency-robustness tradeoff. 
We begin with some preliminary definitions and notation. We denote by $\widehat{T}$ the oracle's prediction of the interruption time.
In our randomized setting, the consistency and robustness are defined as natural extensions of the deterministic counterpart~\citep{DBLP:conf/aaai/0001K21}, namely:
\[
\cons(X)=\np(X,\widehat{T}), \quad \text{and} \quad
\rob(X)=\sup_{T}\np(X,T),
\]
where $\np(X,T):=T/\mathbb{E}[\ell(X,T)]$ denotes the 
{\em normalized cost} of $X$ for interruption $T$. 

Note that the normalized cost is invariant under scaling; i.e., for every $\delta>0$,  $\np(X,\widehat{T})=\np(\delta X,\delta\widehat{T})$. This implies that for every prediction, there exists a schedule $X$ such that 

\begin{equation}
\cons(X)=\inf_{T}\np(X,T) \ \textrm{and} \  \rob(X)=\sup_{T}\np(X,T),
\label{def:cons-rob}
\end{equation}
which provides a convenient equivalent definition for our metrics.



We say that $X$ is $R$-robust and $C$-consistent if it has robustness and consistency at most $R$ and $C$, respectively. Note that $R$ must be at least the optimal agnostic acceleration ratio $R^*$ of Eq.~\eqref{eq:rho}.

\subsection{Lower bound}
\label{subsec:prediction.lower}

The following result establishes a lower bound on the consistency of any $R$-robust schedule. 


\begin{theorem} \label{thm:cons-lower-bound}
Any $R$-robust schedule $X$ has consistency that satisfies $\cons(X)\geq \left(1-\frac{\ln(2)}{R}\right)^{-1}.$
\label{thm:prediction.lower}
\end{theorem}

\begin{proof}[Proof sketch] 
The proof relies on showing a key inequality which  expresses a fundamental constraint: the expected length of the longest completed contract at a given interruption time cannot be optimized independently of the performance at earlier interruption times. More precisely, for any schedule $X$ and interruption time $T$, we establish  $\frac{\mathbb{E}[\ell(X,T)]}{T}
+ \int_{T/2}^{T} \frac{\mathbb{E}[\ell(X,t)]}{t^2}\,dt
\leq 1.$ Setting $T=\widehat{T}$, the first term equals $1/\cons(X)$. On the other hand, $R$-robustness requires $\mathbb{E}[\ell(X,t)] \geq t/R$ for every interruption time $t$, implying that the integral is at least $\frac{1}{R}\int_{\widehat{T}/2}^{\widehat{T}} \frac{dt}{t}
= \frac{\ln 2}{R}.$ Consequently, $
\frac{1}{\cons(X)} + \frac{\ln 2}{R} \leq 1,
$
which establishes the lower bound on the consistency, as a function of $R$.
\end{proof}

\subsection{Contract Functions}
\label{subsec:contract.functions}

We define formally the concept of the {\em contract function}, which is instrumental in our algorithm design and analysis. This notion is inspired by the concept of the bidding function, or {\em profile}, introduced recently in \citep{degryse2026pareto,lee2026optimal} in the context of the online bidding problem. While the contract and bidding functions are conceptually similar, they yield much different analyses, as discussed in Section~\ref{subsec:contribution}.

\begin{definition}
A contract function is a nondecreasing function $B:\mathbb{R}\to\mathbb{R}^+$ such that $\lim_{t\to-\infty}B(t)=0$, $\lim_{t\to+\infty}B(t)=+\infty$ and $B(0)=1$.
Its induced randomized schedule $X_B$ is defined as 
$
\bigl(B(i+\lambda)-B(i-1+\lambda)\bigr)_{i\in\mathbb{Z}},
$
where $\lambda \sim U[0,1]$.
\label{def:contract.function}
\end{definition}
For a fixed shift $\lambda$, contract $i$ completes at time $B(i + \lambda).$ Its length is therefore $B(i+ \lambda) - B(i + \lambda - 1)$. This definition implies the following useful interpretation of consistency and robustness. We also define the transform
$
\widetilde{B}(t)\mathrel{:=} \int_{t-1}^{t} B(x)-B(x-1)\,\mathrm{d}x.
$


\begin{proposition} \label{prop:contract.function}
Let $B$ be a contract function and $X_B$ be its induced sequence. 
Then 
\[
\cons(B)\mathrel{:=}\cons(X_B)
\leq \inf_{t\in\mathbb{R}}\frac{B(t)}{\widetilde{B}(t)}, \quad \textrm{and} \quad  
\rob(B)\mathrel{:=}\rob(X_B)
\leq \sup_{t\in\mathbb{R}}\frac{B(t)}{\widetilde{B}(t)}.
\]
\end{proposition} 

Contract functions provide a principled framework based on continuous functions instead of discrete sequences. Proposition~\ref{prop:contract.function} reduces the search for good consistency-robustness guarantees to the following continuous optimization problem $P$. Refer to Appendix~\ref{app:opt_problem} for the  proof.
\begin{align}
\max\quad & O=\int_{-1}^{0} B(x)-B(x-1)\,\mathrm{d}x \tag{P}\\
\text{s.t.}\quad \forall t\in\mathbb{R},\ &R \int_{t-1}^{t} B(x)-B(x-1)\,\mathrm{d}x\geq B(t) \label{eq:constraint} \\
& B(0)=1. \notag
\end{align}

\subsection{Upper bound}
\label{subsec:prediction.upper}

In this section, we derive and analyze our algorithm, namely a schedule induced by an appropriate contract function, denoted by $B$. Ideally, $B$ would be obtained from an optimal solution to $P$, which is difficult to characterize directly. Instead, discretizing and solving $P$ experimentally reveals structural properties that guide our analytical construction.
Specifically, for $t<-\tau$, for some $\tau$, $B$ is exponential and has normalized cost equal to the robustness requirement  $R$; for $t\in [-\tau,0]$, $B$ is constant, with a jump at $0^+$; and for $t>0$, $B$ satisfies constraint~\eqref{eq:constraint} with equality, giving rise to a Delay Differential Equation (DDE) formulation.
These requirements can be formalized as follows:
\begin{alignat}{2}
B(t) &= e^{\alpha(t+\tau)},
&\qquad &\forall t\leq-\tau
\label{eq:def_exp_left}\\
B(t) &= 1,
& &\forall -\tau\leq t\leq0
\label{eq:def_constant}\\
B(0^+) &= R\cdot\widetilde{B}(0),
& &
\label{eq:def_discontinuity}\\
B'(t) &= R\bigl(B(t)-2B(t-1)+B(t-2)\bigr),
& &\forall t>0.
\label{eq:DDE}
\end{alignat}
Two technical challenges remain: determining suitable values for the parameters $\tau$ and $\alpha$, and ensuring that the solution to~\eqref{eq:DDE} indeed defines a feasible contract function according to Definition~\ref{def:contract.function}. 

For the parameter $\alpha$, we enforce~\eqref{eq:constraint} with equality by choosing $\alpha$ as the largest solution to
\[
\Phi(x) := \frac{x}{(1-e^{-x})^2} = R.
\]
Having fixed $\alpha$, we choose $\tau$ to maximize $O$. Intuitively, $\tau$ controls the extent to which the schedule exploits the prediction, balancing premature termination of a recently started contract against leaving a long contract unfinished at the predicted time. This is optimized by
$\tau = 1-{\ln(2-e^{-\alpha})}/{\alpha}.$

It remains to ensure that the solution to the DDE~\eqref{eq:DDE} defines a feasible contract function. For a broad range of robustness values, namely for $R\geq R_{\mathrm{th}}:=2.65$, we can in fact use an exponential function that achieves the same consistency bound as the DDE solution and yields a feasible contract function. We formalize this result in the following theorem.

\begin{theorem} \label{thm:upper.easy}
For a given $R\geq R_{\mathrm{th}}:=2.65$, let $\beta < \alpha$ be the roots of $\Phi(x)=R$, and  ${\tau=1-\frac{\ln(2-e^{-\alpha})}{\alpha}}$. Define the contract function $\mathrm {CF}$ 
\begin{equation}
\mathrm{CF}(t)=
\begin{cases}
 e^{\alpha(t+\tau)} & \text{if }t<-\tau,\\
 1 & \text{if }-\tau\leq t\leq 0,\\
 R\tau e^{\beta t} & \text{if }0<t.
\end{cases}
\label{eq:B.simple}
\end{equation}
Then, CF is $R$-robust and has consistency 
$
\cons(\mathrm{CF})\leq\left(1-\frac{\ln(2-e^{-\alpha})}{\alpha}\right)^{-1}.
$
\end{theorem}
\begin{proof}[Proof sketch]
The main technical challenge is to show that $R\cdot \widetilde{\mathrm{CF}}(t) \geq \mathrm{CF}(t)$ for all $t \in \mathbb{R}$. We reduce this claim to a collection of inequalities involving the parameters $\alpha$, $\beta$, and $\tau$ proved in Appendix~\ref{app:proof_upper_easy}.
\end{proof}

The remaining regime $R\in[2.455, 2.65)$ requires a considerably more technical approach. In this regime, we rely on explicit solutions to the DDE~\eqref{eq:DDE}, since exponential approximations and other ``simple'' functions  yield poor bounds. A natural approach is to solve the DDE computationally using the same choice of $\tau$ as above; however, the resulting function is infeasible for $R<2.54$.


For smaller $R$, a simple exponential tail no longer gives a sufficiently strong guarantee, so we work directly with the solution of the DDE~\eqref{eq:DDE}. Although this solution has no convenient closed form, its Laplace transform can be computed explicitly. We use this transform to choose $\tau$. With the previous choice of $\tau$, the coefficient of the $e^{\alpha t}$ mode becomes negative below a critical value $R_c$, rendering $B$ infeasible. We therefore choose $\tau$ so that this mode is cancelled, i.e., $c_\alpha = 0$. See Appendix~\ref{app:complex_analysis} for the Laplace-transform derivation.

\begin{theorem}
Let $B$ be the unique solution of
\eqref{eq:def_exp_left}-\eqref{eq:DDE} with 
$\tau =
\begin{cases}
1-\dfrac{\log(2-e^{-\alpha})}{\alpha} & \text{if }R\geq R_c,\\[1ex]
1+\dfrac{\log(p)}{\alpha} & \text{if }R\leq R_c,
\end{cases}
$
where, for $R\leq R_c$, $p$ is the unique root of
\begin{align*}
    \Xi(x) = \alpha+\log x + 1 + 2 e^{-\alpha} - e^{-2\alpha} + x \bigl(\alpha e^{-\alpha}+(2-e^{-\alpha}) \log x - 2(2-e^{-\alpha})\bigr)=0
\end{align*}

in the interval $\left[e^{-\alpha},\frac{1}{2-e^{-\alpha}}\right]$, and  $R_c=\Phi(\alpha_c) \approx 2.538$ where $\alpha_c$ is the unique solution of
$
1-\frac{\log(2-e^{-x})}{x}
=
\frac{1-e^{-x}}{2-e^{-x}}+\frac{(1-e^{-x})^2}{2x}.
$

Assuming that $B$ is feasible, for all $R\geq 2.455$, $B$ is $R$-robust and $\chi(R)$-consistent, where:
\begin{equation}
\centering   
\chi(R)=
\begin{cases}
\left(1-\dfrac{\ln(2-e^{-\alpha})}{\alpha}\right)^{-1} & \text{if }R\geq R_c,\\[2ex]
\left(1+\dfrac{\log(p)+1-(2-e^{-\alpha}) p}{\alpha}\right)^{-1} & \text{if }R<R_c.
\label{eq:xi(R)}
\end{cases}
\end{equation}
\label{thm:upper.hard}
\end{theorem}
\begin{proof}[Proof sketch]
For $R<R_c$, cancelling the $e^{\alpha t}$ mode of the DDE solution
reduces the choice of $\tau$ to $\Xi(p)=0$, where
$p=e^{\alpha(\tau-1)}$. Concavity and the endpoint signs of $\Xi$
ensure a unique admissible $p$ and well-defined parameters. Assuming feasibility, robustness follows from 
$B(t)\leq R\widetilde B(t)$,
while evaluation at $t=0$ gives
$\cons(B)\leq\chi(R)$.
\end{proof}

Theorem~\ref{thm:upper.hard} holds under the assumption that the resulting function $B$ is feasible according to Definition~\ref{def:contract.function}. While establishing feasibility analytically is technically very challenging, it suffices to verify that $B'(t)>0$ for all $t > 0$ and that $B(t)$ diverges to infinity. In Appendix~\ref{app:numeric_check_DDE},  we provide strong computational evidence that these properties hold for several values of $R \in [2.455, 2.65)$.

\begin{figure}[t]
    \centering
    \begin{minipage}[c]{0.48\columnwidth}
        \centering
        \includegraphics[width=\linewidth]{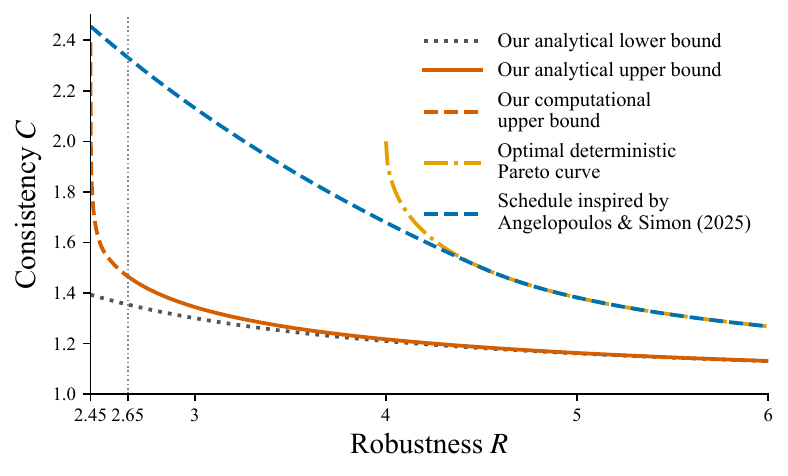}
    \end{minipage}
    \hfill
    \begin{minipage}[c]{0.48\columnwidth}
        \caption{Consistency--robustness tradeoffs for various schedules and
        ranges of the robustness $R$. The blue dashed curve corresponds to an
        adaptation of the 
        randomized online bidding algorithm
        of~\citep{angelopoulos2026learning} to the contract scheduling problem.
        The optimal deterministic (yellow dashed-dotted) curve is due
        to~\citep{DBLP:conf/aaai/0001K21}.}
        \label{fig:contract-pareto}
    \end{minipage}
\end{figure}

Figure~\ref{fig:contract-pareto} provides an illustration of our results, and a comparison to the state of the art. 

\section{Smoothness Guarantees}
\label{sec:Smoothness}

In this section, we go beyond the  consistency--robustness tradeoffs, by extending the schedule of Section~\ref{subsec:prediction.upper} so as to guarantee a \emph{smooth} dependence of the performance on the prediction error.
Smoothness is an important goal in learning-augmented algorithm design, ensuring graceful degradation as prediction error increases. 
This is particularly significant for algorithms optimizing consistency--robustness tradeoffs  since they are often \emph{brittle}, in that an arbitrarily small prediction error may lead to a significant degradation in performance, as noted in~\citep{elenter2024overcoming}.


To mitigate this phenomenon, we adopt the \emph{smoothing mechanism} introduced by~\citep{benomartradeoffs} in the context of deterministic learning-augmented algorithms. The key idea is to add a small random perturbation to the prediction so as to reduce the algorithm's sensitivity to small prediction errors. This is conceptually related to the paradigm of {\em smoothed analysis}, in which small random perturbations are used to alleviate worst-case phenomena~\citep{spielman2004smoothed}. In contrast to~\citep{benomartradeoffs}, however, our underlying schedules are themselves randomized, making the analysis of the smoothed schedules considerably more subtle.

In Section~\ref{subsec:smooth.simple} we discuss the smoothness mechanism and prove its guarantees, namely the tradeoff between smoothness and consistency. 
In Section~\ref{subsec:smooth.learning}, we introduce a more general setting, in which the algorithm uses the oracle’s past performance so as to choose the right amount of smoothness.

\subsection{Smoothness-consistency tradeoff}
\label{subsec:smooth.simple}

Given a schedule $X$, a prediction $\widehat{T}$, and a {\em smoothing} parameter $\rho \in [0,1]$, we define by $X_\rho$ the algorithm that relies on the perturbed prediction
\begin{equation}
\widetilde{T}=\frac{\widehat{T}}{1+\rho\xi},
\label{def:tilde_T}
\end{equation}
i.e., uses $\widetilde{T}$ as the prediction, instead of $\widehat{T}$. Here, $\xi$ is a random perturbation
defined as 
\begin{equation}
\mathbb{P}(\xi\ge s)
=
\frac{1}{(1+s)^2},
\qquad
s\ge0.
\label{eq:inverse-prediction-shift}
\end{equation}
The parameter $\rho$ controls the magnitude of the perturbation, and hence the degree of smoothing, following~\eqref{def:tilde_T}. At the extreme value $\rho=0$ there is no smoothing, hence $X_0 \equiv X$. As $\rho$ increases, so does the smoothness, but this comes at the expense of an increased consistency.

Let us denote by \cf \ the smoothed version of the contract-function based schedule CF we presented in Section~\ref{subsec:prediction.upper}.
We define the prediction {\em error}
$\eta$ as $\eta=\max\{\frac{\widehat{T}}{T},\frac{T}{\widehat{T}}\}-1$, where $T$ denotes the actual interruption time. 
Theorem~\ref{thm:smoothness_guarantees} upper bounds the normalized cost of \cf, as a function of the prediction error $\eta$ and the parameter $\rho$, thus establishing smoothness.
Define
\begin{equation}
L:=\sup_{T>\widehat T}|T\np'(\textrm{CF},T)|,\;
C:=\cons(\text{CF}),\quad
\Psi(\rho):=\mathbb E_\xi[\log(1+\rho\xi)]
=\begin{cases}
\frac{\rho(1-\rho+\rho\log\rho)}{(1-\rho)^2},&\rho<1,\\
\frac12,&\rho=1.
\end{cases}
\label{eq:psi}
\end{equation}

\begin{theorem}\label{thm:smoothness_guarantees}
For any $R>R_{\mathrm{th}}$, $\rho\in(0,1]$ and prediction \(\widehat T \), \cf \ is $R$-robust and satisfies
\begin{align}
    \np\left(\textrm{CF}_\rho,T\right)&
    \leq
      C + L\Psi(\rho)
    + \begin{cases}
        L\eta,
        & \displaystyle T \geq \widehat{T}, \\[1ex]
         \left(L+
        \displaystyle\frac{2(R-C)}{\rho}
        \right)\eta,
        & \displaystyle {T}<\widehat{T}.
        \end{cases}
\end{align}
\end{theorem}
\begin{proof}[Proof sketch]
The proof first establishes the continuity of the smoothed normalized cost by dominated convergence. We then upper bound its harmonic representation by an arithmetic average, and apply logarithmic regularity to bound the loss in consistency. 
\end{proof}

Let us explain the significance of Theorem~\ref{thm:smoothness_guarantees}. Since the term $2(R-C)/\rho$ is decreasing in $\rho$, the smoothness improves as $\rho$ increases. On the other hand, as $\rho \to 0$, $\Psi(\rho) \to 0$, and thus $\np(\cf,\widehat{T}) \to C$. Hence, \cf recovers the consistency of CF as $\rho \to 0$. In addition, when $\eta=0$, i.e., the prediction is perfect, the smoothed algorithm \cf has consistency at most  $C+L\Psi(\rho)$; here the term $L\Psi(\rho)$ quantifies the loss in consistency relative to {\sc CF} incurred by smoothing.

\subsection{Adaptive smoothness via sequential learning}
\label{subsec:smooth.learning}

While Theorem~\ref{thm:smoothness_guarantees} establishes a useful tradeoff between smoothness and consistency, it assumes a single, static prediction $\widehat{T}$. 
A more challenging question is how to leverage historical data on the oracle's accuracy to learn the appropriate value of the smoothness parameter $\rho$.

We address this question through a novel sequential learning game.
Consider a sequence of (past) interruption times $T_i$. On each instance $i$, the oracle provides a prediction $\widehat T_i$ before the algorithm executes its schedule, and the actual interruption time $T_i$ is observed afterwards. We assume that the prediction--interruption pairs are i.i.d., in that $(\widehat T_i,T_i)\overset{\text{i.i.d.}}{\sim} P$, where $P$ is unknown. Given the {\em history} $\mathcal H_n=\left\{(\widehat T_i,T_i)\right\}_{i=1}^n$, the algorithm chooses a smoothing parameter $\hat \rho$ for the next instance. The objective is to minimize the conditional expected normalized cost, namely

\begin{equation}
      \mathcal L_P(\hat \rho)
  :=
  \mathbb E_P\!\left[
    \np
    \bigl(\mathrm{CF}_{\hat \rho}(\widehat T),T\bigr)
    \,\middle|\,\mathcal H_n
  \right].
\label{eq:expected_loss}
\end{equation}

Theorem~\ref{thm:learning_smoothness} extends Theorem~\ref{thm:smoothness_guarantees} to the adaptive setting. It provides an explicit estimator of $\hat\rho$, and a  corresponding upper bound on the expected normalized cost. 
We first introduce some notation. We define
$\eta_-=(\widehat T/T-1)_+$,
$\mu=\mathbb E_P[\eta_-]$, and
$\widehat\mu_{n}=n^{-1}\sum_{i=1}^n
(\widehat T_i/T_i-1)_+$, where $(x)_+=\max (x,0)$. Using the refined global bound \eqref{eq:smooth_global_exact}, established as part of the proof of Theorem~\ref{thm:smoothness_guarantees}, and taking expectations over the joint distribution $P$ of $(\widehat T,T)$, we obtain
$\mathcal L_P(\rho)\leq\min\{R,\mathcal U_P(\rho)\}$,
where 
\begin{equation}
    \mathcal U_P(\rho)
    = C+L\mathbb E_P\!\left|\log(T/\widehat T)\right|
    +L\Psi(\rho)+\frac{2(R-C)\mu}{\rho},
\label{eq:upper_bound_smooth}
\end{equation}  
Define $G:(0,1] \to (0,1/3]$, with $G(\rho)=\rho^2\Psi'(\rho)$, and note that $G$ is strictly increasing in $(0,1)$. For any $\varepsilon \in (0,1]$, define $Q_{\varepsilon}$ as the inverse of $G$ saturated to $[\varepsilon,1]$, namely
\[
Q_{\varepsilon}(z)
=
G^{-1}\!\left(
\min\!\left\{G(1),\,\max\!\left\{G(\varepsilon),z\right\}\right\}
\right).
\]

\begin{theorem}
Let $n \geq 1 $. Suppose that $\eta<M$ almost surely for some $M>0$. For $\varepsilon=n^{-1/4}$, consider the estimator
$
  \hat \rho
  =Q_{\varepsilon}\!\left(\frac{2(R-C)}{L}\widehat\mu_{n}\right),
$
which minimizes the empirical estimation of~$\mathcal U_P$
over $[\varepsilon,1]$. Then, for any $\delta\in(0,1)$, the following holds with probability at least $1-\delta$:
\[
\mathcal L_P(\hat \rho)
\le
\min\left\{
R,\;
\inf_{\rho\in[\,\varepsilon,\,1\,]}\mathcal U_P(\rho)
+
4(R-C)M
\sqrt{\frac{\log(2/\delta)}{2\sqrt n}}
\right\}.
\]
\label{thm:learning_smoothness}
\end{theorem}
\vspace{-0.3cm}

Let us explain the significance of Theorem~\ref{thm:learning_smoothness}. From its definition, $\hat{\mu}_n$ is the average overprediction error of the oracle over the $n$ past samples. 
Since $Q_\varepsilon$ is increasing, a larger empirical error leads to a larger smoothness parameter $\hat \rho$. Thus, the algorithm adapts the amount of smoothing to the observed reliability of the oracle. In particular, when $n$ is small, there is limited information on  the reliability of the oracle, and the smoothness parameter is expected to be large. In contrast, as $n$ grows, the bound converges to the tightest upper bound obtainable from Theorem~\ref{thm:smoothness_guarantees} by optimizing the smoothing parameter \(\hat \rho\) over its full range. Moreover, if $\hat{\mu}_n$ is small, i.e., the oracle is deemed reliable, then $\hat \rho$ is close to $\varepsilon$, and the schedule approaches the schedule CF of Theorem~\ref{thm:upper.easy} that optimizes the consistency. We refer to Appendix~\ref{app:Smoothness} for the proofs of Theorems~\ref{thm:smoothness_guarantees} and~\ref{thm:learning_smoothness}.


  \section{Experimental Evaluation}
\label{sec:experimental_evaluation}

\noindent
{\bf Benchmarks.} \ For a given robustness $R\geq 2.65$, we evaluate the following scheduling algorithms: i)  CF, which optimizes the consistency-robustness tradeoff as shown in Theorem~\ref{thm:upper.easy}; ii) Its (static) smoothed variant \cf, defined in Section~\ref{subsec:smooth.simple}, with smoothness parameter $\rho \in (0,1)$; and iii) The adaptive smoothed algorithm $CF_{\hat\rho}$, as defined in Section~\ref{subsec:smooth.learning}, where $\hat{\rho}$ is the learned smoothness parameter, using a historical dataset ${\mathcal H}_n = \{(\hat{T}_i, T_i)\}$ of size $n$.\\

\noindent We compare our algorithms to AS, an adaptation to contract scheduling of the randomized online bidding algorithm of~\citep{angelopoulos2026learning}, as well as its smoothed variant AS$_\rho$, using the same smoothness parameter $\rho$ as \cf. 
Furthermore, to better evaluate our learning-based schedule, we define the best  smoothness {\em in hindsight} $\rho_{h}$. This is the smoothness value that minimizes the average normalized cost of \cf, assuming knowledge of the joint distribution $P$ of \((\widehat{T},T)\). Namely,
\(
\rho_{h}=\arg \min_{\rho} \mathbb{E}_P\left[\np(\cf(\hat T),T)\right].
\)\\

\noindent{\bf Performance evaluation.} 
\ We evaluate the empirical acceleration ratio of the various algorithms. We consider an oracle that outputs a noisy prediction $\widehat{T}$ of the actual interruption time $T$, generated according to $\widehat{T}=Te^Z$, where $Z\sim\mathcal{N}(0,\sigma^2)$ and $\sigma^2\in[0,0.5]$. This means that with probability at least $0.95$, $\hat{T} \in [0.25T,4T]$. By scaling invariance, the choice of $T$ is immaterial, and we thus set $T=1$. We consider 51 values of \(\sigma^2\in[0,0.5]\) with step size $0.01$. For each $\sigma^2$, 
we generate a dataset \(\mathcal H _{100}\) of 100 i.i.d. samples from $P$.
For the statistical evaluation of the acceleration ratio,  we generate 200 i.i.d. samples of $\left\{(\widehat{T_i},T_i)\right\}_{i=1}^{200}$ from the distribution $P$. For each sample $\widehat{T_i}$, and every schedule $X$ in our benchmarks, we compute the ratio $T_i/\widehat \ell(X,T_i)$, where $\widehat \ell(X,T_i)$ is the {\em average} contract length completed by $T_i$ in $X$. Here, the average, $\widehat \ell$, is computed over 3000 independent samples for the parameters $(\xi,\lambda)$ of Eq.~\eqref{def:tilde_T} and Definition~\ref{def:contract.function}, respectively. The average, over the 200 samples of $\widehat{T_i}$, of this ratio is the average normalized cost of the schedule, to which we refer as the {\em empirical} acceleration ratio. 
Furthermore, for each value of $\sigma^2$, we numerically evaluate the hindsight-optimal smoothing parameter $\rho_h$. That is, $\rho_h=\underset{\rho}{\arg \min} \frac{1}{200}\sum_{i=1}^{200}
\mathrm{nc}\bigl(\cf(\widehat T_i),T_i\bigr)$.\\

\begin{figure}[t]
    \centering

        \includegraphics[
            width=\linewidth,
        ]{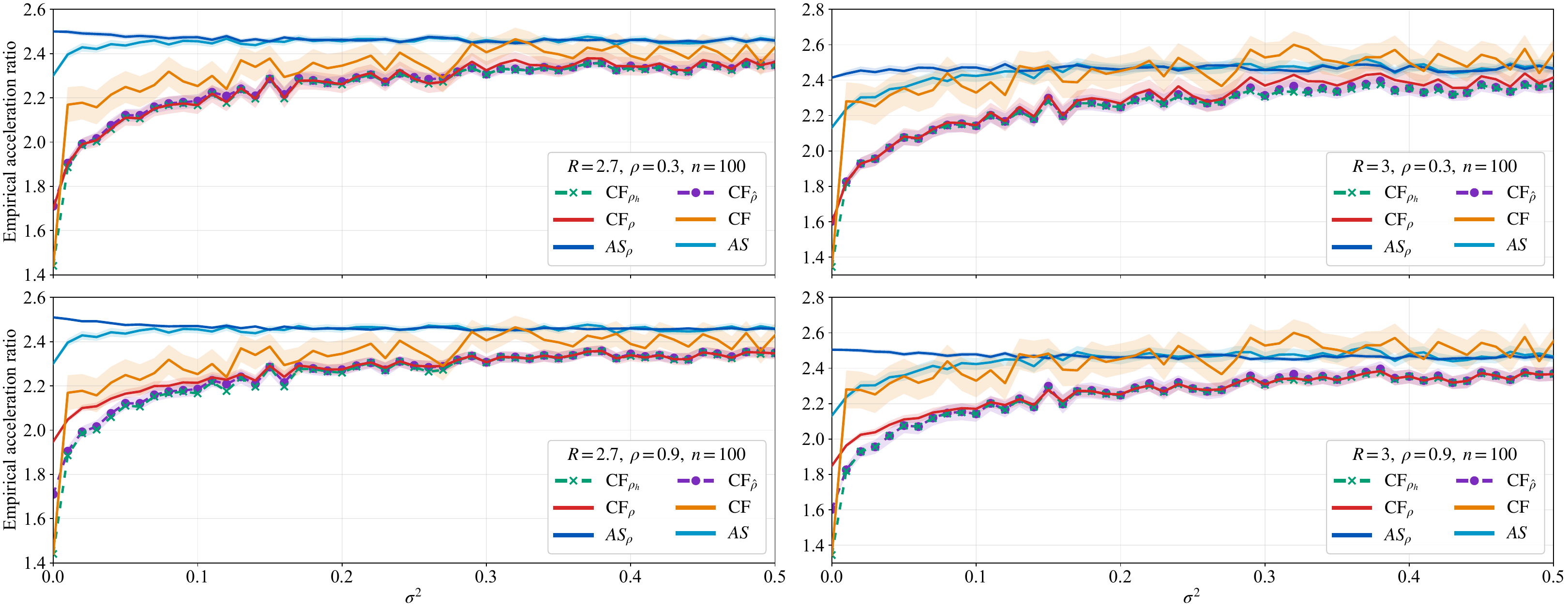}
    \caption{
        Empirical acceleration ratio as a function of $\sigma^2$ for $R \in \{2.7,3\}$ and $\rho \in \{0.3, 0.9\}$.
    }
    \label{fig:exp_results}
\end{figure}

\noindent {\bf Results.} 
Figure~\ref{fig:exp_results} depicts the experimental results for $R\in\{2.7,3\}$ and $\rho\in \{0.3,0.9\}$ together with the corresponding $95\%$ confidence intervals.
We observe the following:\\

\noindent First, $\textsc{CF}$ outperforms AS and AS$_\rho$ for small and moderate prediction errors. This is consistent with the theoretical objective of optimizing the consistency given a robustness constraint. As the error increases, the advantage of 
$\textsc{CF}$ vanishes since this algorithm is not tailored to highly erroneous prediction oracles.\\

\noindent Furthermore, \cf outperforms $\textsc{CF}$ for both $\rho\in\{0.3,0.9\}$ for all $\sigma^2>0$.
We also observe that $\textsc{CF}_{0.3}$ performs better for relatively small prediction errors, while $\textsc{CF}_{0.9}$ performs better for relatively larger errors, as expected.
In contrast, for $\mathrm{AS}_\rho$, the gains from smoothing do not offset the loss in consistency, and $\mathrm{AS}$ generally performs better. This suggests that smoothing primarily benefits brittle algorithms with sharp consistency–robustness tradeoffs, unlike $\mathrm{AS}$. These results are consistent with the theoretical analysis of Section~\ref{subsec:smooth.simple}, and illustrate the impact of smoothing in mitigating the effect of the prediction error.\\

\noindent Last, the experiments show that the performance of our adaptive learning algorithm $\textsc{CF}_{\hat\rho}$ is remarkably close to the hindsight benchmark $\textsc{CF}_{\rho_h}$. $\textsc{CF}_{\hat\rho}$ also performs better than, or similarly to $\textsc{CF}_{0.3}$
and to $\textsc{CF}_{0.9}$, even in the error regimes which favor any of these two fixed-parameter algorithms. Specifically, by measuring the average
difference between the empirical acceleration ratio of $\textsc{CF}_{\hat\rho}$ and the empirical acceleration ratio of the hindsight benchmark $\textsc{CF}_{\rho_h}$, we report an improvement of 49.34\% and 62.75\%, relative to $\textsc{CF}_{0.3}$ and  $\textsc{CF}_{0.9}$, respectively. Here, the average is over all values of $\sigma^2\in[0,0.5]$ and $R\in \{2.7, 3\}$.\\

\noindent {\bf Additional Results.}
In Appendix~\ref{app:exp_eval} we report additional experimental results on the following settings: 

\medskip
\noindent
{\bf (i)} Robustness $R=4$, where we compare, in addition, against the optimal deterministic algorithm for the consistency-robustness tradeoff.  Figure~\ref{fig:exp_result_R_4} depicts of the CF class of algorithms, with a pronounced gain over the deterministic algorithm.

\medskip
\noindent
{\bf (ii)} Oracles with symmetric (unbiased) and highly asymmetric (biased) prediction error. Figure~\ref{fig:asymmetric_results}, in particular, shows that smoothing is particularly beneficial under overprediction, which corresponds to the brittle regime of $\textsc{CF}$.

\medskip
\noindent
{\bf (iii)} Convergence of the adaptive algorithm $\textsc{CF}_{\hat\rho}$, in terms of the number of samples $n$. Figure~\ref{fig:convergence} shows that the mean learned parameter fast approaches $\rho^{\mathcal U}$, which is the minimizer of~\eqref{eq:upper_bound_smooth}. Moreover, the empirical acceleration ratio of $\textsc{CF}_{\hat\rho}$ also converges quickly to that of $\textsc{CF}_{\rho^{\mathcal U}}$.

\medskip
\noindent

\noindent The pseudocode for the algorithms is provided in Algorithm~\ref{alg:unified_cf} in Appendix~\ref{app:pseudocode}.

\section*{Acknowledgments}
In this work, we used generative AI tools to assist in deriving some of the theoretical proofs, implementing and refining code, and polishing the exposition.
This research was partially funded by the Paris Île-de-France Région in the framework of DIM AI4IDF and by the French National Research Agency (ANR) under project \url{https://doi.org/10.67599/ANR-23-CE48-0010} and benefited from the support of the FMJH Program Gaspard Monge for optimization and operations research and their interactions with data science.



\bibliographystyle{plainnat}
\bibliography{randomized}

\appendix

\section{Supplementary material for Section~\ref{sec:a_tight_bound_for_randomized_contract_scheduling}}
\label{app:a_tight_bound_for_randomized_contract_scheduling}

\begin{proof}[Proof of Theorem~\ref{thm:vanilla.lower}]

The acceleration ratio of schedule $X$ can be written equivalently as: 

\begin{equation}
    R(X) =  \frac{1}{\inf_{T}
    \mathbb{E}
    \left[
        \frac{\ell(X,T)}{T}
    \right]}.
    \label{eq:standard_equiv}
\end{equation}

Let $D$ denote a distribution over interruption times. From \citep{yao1977probabilistic}, it follows that: 

\begin{equation}
\inf_{T} \
    \mathbb{E}
    \left[
        \frac{\ell(X,T)}{T}
    \right]
    \leq
    \sup_{A} \
    \mathbb{E}_{T\sim D}
    \left[
        \frac{\ell(A,T)}{T}
    \right],
    \label{eq:standard_Yao}
\end{equation}

where $A=(a_i)_{i\in\mathbb{Z}}$ denotes a \emph{deterministic} schedule. 

Consider the distribution $D_\varepsilon$, for any given $\varepsilon \in (0,1)$, as follows. Define

\begin{equation}
    S = e^{\frac{1-\varepsilon}{\varepsilon}}.
    \label{eq:def_S}
\end{equation}

$D_\varepsilon$ has density $\varepsilon/t$ on $[1,S)$, and an atom of mass equal to $\varepsilon$ at $S$. It is easy to verify that $D_\varepsilon$ is a valid distribution. For any deterministic schedule $A$, the definition of $D_\varepsilon$ implies that
\begin{equation}
        \mathbb{E}_{T\sim D_\varepsilon}
    \left[
        \frac{\ell(A,T)}{T}
    \right]
    =
    \varepsilon
    \left(
        \frac{\ell(A,S)}{S}
        +
        \int_1^S \frac{\ell(A,t)}{t^2}\,dt
    \right).
    \label{eq:standard_ratio}
\end{equation}

Let $y_i=\sum_{k\leq i} a_k$ denote the completion time of contract $i$ in $A$. Denote also by $p$ the first index such that $y_p \geq 1$ and by $q$ the last index such that $y_q\leq S$. Two cases arise: either there exists an index $i$ such that $y_i\in[1,S]$, or no contract is completed during $[1,S]$. In the first case, $y_p\leq y_q$, whereas in the second case, $y_p>y_q$. The latter case is straightforward and will be handled separately at the end of this proof, hence we can assume that $p\leq q$. Then, \eqref{eq:standard_ratio} gives

\begin{equation}
    \mathbb{E}_{T\sim D_\varepsilon}
    \left[
        \frac{\ell(A,T)}{T}
    \right]
    \leq \varepsilon
    \left(
        1
        +
        \int_{1}^{y_{p}} \frac{\ell(A,t)}{t^2}\,dt
        +
        \sum _{i=p}^{q-1} \int_{y_i}^{y_{i+1}} \frac{\ell(A,t)}{t^2}\,dt
        +
        \int_{y_q}^{S} \frac{\ell(A,t)}{t^2}\,dt
        \right),
    \label{eq:ratio_with_integral}
\end{equation}


For every \(i \in \mathbb{Z}\), define
\[
    z_i
    :=
    \frac{a_i}{y_i}
    =
    \frac{y_i-y_{i-1}}{y_i}
    =
    1-\frac{y_{i-1}}{y_i} \leq 1.
\]
With this notation, we obtain

\begin{equation}
        \int_{y_i}^{y_{i+1}}
    \frac{\ell(A,t)}{t^2}\,dt
    =
    a_i
    \left(
        \frac{1}{y_i}-\frac{1}{y_{i+1}}
    \right)
    =
    z_i z_{i+1} \leq 1.
    \label{eq:standard_z_iz_i+1}
\end{equation}

Using \eqref{eq:standard_z_iz_i+1}, it follows that the first and last integrals of \eqref{eq:ratio_with_integral} are each at most 1, therefore

\begin{equation}
        \mathbb{E}_{T\sim D_\varepsilon}
    \left[
        \frac{\ell(A,T)}{T}
    \right]
    \leq
    \varepsilon
    \left(
        3
        +
        \sum _{i=p}^{q-1} \int_{y_i}^{y_{i+1}} \frac{\ell(A,t)}{t^2}\,dt
        \right).
    \label{eq:standard_ratio_2}
\end{equation}

Define $\alpha = 1/R^*$, then from \eqref{eq:rho} $\alpha$ can be written equivalently as 

\begin{equation}
\alpha = \max_{z\in(0,1)} \frac{z^2}{-\log(1-z)},
\end{equation}

which also implies that for every $z \in (0,1)$ 

\begin{equation}
    z^2\leq -\alpha (\log(1-z)).
    \label{eq:inequality_alpha}
\end{equation}

Using \(uv\leq (u^2+v^2)/2\) and \eqref{eq:inequality_alpha}, we obtain, for all
\(u,v\in(0,1)\)

\begin{equation}
        uv
    \leq
    \frac{u^2+v^2}{2}
    \leq
    \frac{\alpha}{2}
    \bigl(
        -\log(1-u)-\log(1-v)
    \bigr).
    \label{eq:basic_inequality}
\end{equation}

Applying \eqref{eq:basic_inequality} with \(u=z_i\) and \(v=z_{i+1}\), implies after some steps that

\begin{equation}
        \sum_{i=p}^{q-1} z_i z_{i+1}
    \leq
    1 + \sum_{i=p+1}^{q-1} z_i z_{i+1}
    \leq
    1 + \alpha \sum_{i=p+1 }^{q} -\log(1-z_i).
    \label{eq:ineq_log}
\end{equation}

If $p=q$, the sum above is empty.
The right-hand side of \eqref{eq:ineq_log} is a telescoping sum since $-\log(1-z_i) =\log\frac{y_i}{y_{i-1}}$. Namely 

\begin{align*}
\sum_{i=p+1}^{q} -\log(1-z_i)
& = \log\left(\prod_{i=p+1}^{q} \frac{y_{i}}{y_{i-1}} \right) 
= \log\bigl(\frac{y_q}{y_p}\bigr)
\leq
    \log S.
\end{align*}
Therefore \eqref{eq:ineq_log} gives 
\begin{equation}
 \sum_{i=p}^{q-1} z_i z_{i+1}
    \leq
    1+\alpha\log S.
    \label{eq:growth_inequality}
\end{equation}

Combining \eqref{eq:standard_z_iz_i+1},  \eqref{eq:standard_ratio_2} and \eqref{eq:growth_inequality} we obtain 

\begin{equation}
            \mathbb{E}_{T\sim D_\varepsilon}
    \left[
        \frac{\ell(A,T)}{T}
    \right]
    \leq
    \varepsilon
    \left(
        4
        +
        \alpha \log S
        \right) = \frac{4+\alpha \log S}{1+\log S},
        \label{eq:finalratioupperbound}
\end{equation}

where the last equation follows from \eqref{eq:def_S}.
Last, note that for any $\delta>0$ the right-hand side of \eqref{eq:finalratioupperbound} is at most $\alpha +\delta$, for sufficiently large $S$ (i.e., for sufficiently small $\varepsilon$). The proof follows then from \eqref{eq:standard_Yao} and \eqref{eq:standard_equiv}. 

To conclude, we handle the remaining case where the algorithm does not complete any contract in $[1,S]$. In this case, \(\ell(A,T)\) is constant for $T \in [1,S]$, and is equal to $a_q<1$. Choose $S$ sufficiently large so that $\varepsilon<\alpha+\delta$.

\begin{align*}
                \mathbb{E}_{T\sim D_\varepsilon}
    \left[
        \frac{\ell(A,T)}{T}
    \right]
    &=
    \varepsilon
    \left(
        \frac{a_q}{S}
        +
        \int_1^S \frac{a_q}{t^2}\,dt
    \right)\\
    &\leq\varepsilon
    \left(
        \frac{1}{S}
        +
        a_q(1-\frac{1}{S})
    \right) \leq \varepsilon < \alpha + \delta ,
\end{align*}

and the analysis falls back to the general case. 
\end{proof}

\section{Supplementary material for Section~\ref{sec:learning_augmented_contract_scheduling}}
\label{app:learning_augmented_contract_scheduling}
\subsection{Justification of the optimization problem $P$} \label{app:opt_problem}

For a contract function $B$, recall the notation
\[
    \widetilde B(t)
    :=
    \int_{t-1}^{t} \bigl(B(x)-B(x-1)\bigr)\,dx,
\]
By Proposition~\ref{prop:contract.function}, the randomized schedule $X_B$ induced by $B$
satisfies
\[
    \operatorname{cons}(X_B)
    \leq \inf_{t\in\mathbb R} \frac{B(t)}{\widetilde B(t)},
    \qquad
    \operatorname{rob}(X_B)
    \leq \sup_{t\in\mathbb R} \frac{B(t)}{\widetilde B(t)}.
\]

Fix a robustness requirement $R$. We show that optimizing the
consistency guarantee supplied by Proposition~\ref{prop:contract.function} is equivalent to
Problem~$P$.

\begin{proposition}
Let $\mathcal B$ be the set of contract functions satisfying
\[
    B(t) \leq R\widetilde B(t),
    \qquad t\in\mathbb R.
\]
We have
\[
    \inf_{B\in\mathcal B}
    \inf_{t\in\mathbb R}
    \frac{B(t)}{\widetilde B(t)}
    =
    \frac{1}{O_R^\star},
\]
where
\[
    O_R^\star
    :=
    \sup
    \left\{
        \int_{-1}^{0}
        \bigl(B(x)-B(x-1)\bigr)\,dx
        :
        B\in\mathcal B,\ B(0)=1
    \right\}.
\]
Consequently, every feasible solution of Problem~$P$ with objective
value $O$ induces an $R$-robust schedule whose consistency is at most
$1/O$.
\end{proposition}

\begin{proof}
We first observe that the robustness constraint in Problem~$P$ is
precisely
\[
    B(t)\leq R\widetilde B(t),
    \qquad t\in\mathbb R,
\]
or equivalently $ \forall t \in \mathbb{R}, B(t) / \widetilde B(t) \leq R.$ Hence, by Proposition~\ref{prop:contract.function}, every feasible contract function induces an $R$-robust schedule. Moreover, since $B(0)=1$, the objective of Problem~$P$ is
\[
    O
    =
    \int_{-1}^{0}
        \bigl(B(x)-B(x-1)\bigr)\,dx
    =
    \widetilde B(0),
\]
and therefore $B(0) / \widetilde B(0) = 1/O.$ Proposition~\ref{prop:contract.function} then immediately yields
\[
    \operatorname{cons}(X_B)
    \leq
    \inf_{t\in\mathbb R} \frac{B(t)}{\widetilde B(t)}
    \leq
    \frac{B(0)}{\widetilde B(0)}
    =
    \frac1O.
\]
Thus maximizing $O$ minimizes the consistency guarantee obtained at
$t=0$. It remains to show that fixing the distinguished point to be $t=0$ causes no loss of generality. Let $B\in\mathcal B$ and fix any $s\in\mathbb R$.
Consider the translated and normalized contract function
\[
    B_s(t)
    :=
    \frac{B(t+s)}{B(s)}.
\]
Clearly $B_s(0)=1$, and $B_s$ is again a contract function. Its
transform is
\[
\begin{aligned}
    \widetilde B_s(t)
    &=
    \int_{t-1}^{t}
       \bigl(B_s(x)-B_s(x-1)\bigr)\,dx\\
    &=
    \frac{1}{B(s)}
    \int_{t-1}^{t}
       \bigl(B(x+s)-B(x+s-1)\bigr)\,dx\\
    &=
    \frac{\widetilde B(t+s)}{B(s)}.
\end{aligned}
\]
Consequently $B_s(t) / \widetilde B_s(t)
= B(t+s) / \widetilde B(t+s).$
In particular, the robustness certificate is invariant under this translation:
\[
    \sup_t \frac{B_s(t)}{\widetilde B_s(t)}
    =
    \sup_t \frac{B(t)}{\widetilde B(t)}
    \leq R.
\]
Hence $B_s$ is feasible whenever $B$ is feasible. On the other hand, its objective value is $\widetilde B_s(0) = \frac{\widetilde B(s)}{B(s)}.$
Thus, translating $B$ by $s$ makes the consistency certificate at $s$ become the certificate at $0$. Taking the supremum over all $s$ gives
\[
    \sup_{s\in\mathbb R}\widetilde B_s(0)
    =
    \sup_{s\in\mathbb R}\frac{\widetilde B(s)}{B(s)}
    =
    \frac{1}{\inf_{s\in\mathbb R}\frac{B(s)}{\widetilde B(s)}}.
\]
Finally, taking the supremum over all $R$-feasible contract functions gives
\[
\begin{aligned}
    O_R^\star
    &=
    \sup_{B\in\mathcal B}
    \sup_{s\in\mathbb R}
    \frac{\widetilde B(s)}{B(s)}\\
    &=
    \frac{1}{
        \displaystyle
        \inf_{B\in\mathcal B}
        \inf_{s\in\mathbb R}
        \frac{B(s)}{\widetilde B(s)}
    },
\end{aligned}
\]
which concludes the proof.
\end{proof}

\subsection{Proof of Theorem~\ref{thm:cons-lower-bound}}
\label{app:subsec_thm_cons_low_bound}

\begin{proof} 
Let $A$ be a deterministic algorithm. We denote by $\ell(A,T)$ the largest completed contract by $A$ by time $T$. 

Let $T>0$ and let $b$ be the last completion time at or before $T$ and $a$ be the preceding completion time so that $\ell(A,T)=b-a$. We want to prove that
\begin{equation} \label{eq:cons-low-bound-yao}
    \frac{\ell(A,T)}{T}+\int_{T/2}^{T}\frac{\ell(A,t)}{t^2}\,d t \leq 1. 
\end{equation}

We first treat the case of $T$ being a completion time, i.e. $b=T$. Let $x$ and $y$ be the last two completed contract lengths, with $x = b - a$. We distinguish two cases:

\begin{itemize}
  \item If $a\leq T/2$, then
  \begin{align*}
    \frac{\ell(A,T)}{T}+\int_{T/2}^{T}\frac{\ell(A,t)}{t^2}\,dt
    &=\frac{x}{T}+y\left(\frac{2}{T}-\frac{1}{T}\right)
      =\frac{x+y}{T}\leq 1.
  \end{align*}

  \item If $a>T/2$, then
  \begin{align*}
    \frac{\ell(A,T)}{T}+\int_{T/2}^{T}\frac{\ell(A,t)}{t^2}\,dt
    &\leq \frac{x}{T}+x\left(\frac{2}{T}-\frac{1}{T}\right)
      =\frac{2x}{T}\leq 1,
  \end{align*}
  where the last inequality comes from $x=b-a\leq T-T/2=T/2$.
\end{itemize}

So \eqref{eq:cons-low-bound-yao} holds when $T$ is a completion time. We now consider an arbitrary $T$:

\begin{itemize}
  \item If $b\leq T/2$, then for all $t\in[T/2,T]$, we have $\ell(A,t)=b-a$. Therefore
  \begin{align*}
    \frac{\ell(A,T)}{T}
    &+\int_{T/2}^{T}\frac{\ell(A,t)}{t^2}\,d t\\
    &=\frac{b-a}{T}+(b-a)\left(\frac{2}{T}-\frac{1}{T}\right)\\
    &=\frac{2(b-a)}{T}\leq \frac{2b}{T}\leq 1.
  \end{align*}

  \item If $b>T/2$, we have
  \begin{align*}
    &\frac{\ell(A,T)}{T}
      +\int_{T/2}^{T}\frac{\ell(A,t)}{t^2}\,d t\\
    &=\frac{b-a}{T}
      +\int_{T/2}^{b}\frac{\ell(A,t)}{t^2}\,d t
      +\int_b^T\frac{\ell(A,t)}{t^2}\,d t\\
    &=\frac{b-a}{T}
      +\int_{T/2}^{b}\frac{\ell(A,t)}{t^2}\,d t
      +(b-a)\left(\frac{1}{b}-\frac{1}{T}\right)\\
    &\leq \frac{b-a}{b}
      +\int_{b/2}^{b}\frac{\ell(A,t)}{t^2}\,d t\\
    &=\frac{\ell(A,b)}{b}
      +\int_{b/2}^{b}\frac{\ell(A,t)}{t^2}\,d t\leq 1,
  \end{align*}
  where the last inequality is given by \eqref{eq:cons-low-bound-yao} applied to $b$, which is a completion time.
\end{itemize}

Let $\mathcal A$ be a randomized algorithm. Taking the expectation in the above inequality gives us, for all $T>0$,
\[
  \frac{\mathbb{E}[\ell(\mathcal A, T)]}{T}
  +\int_{T/2}^{T}\frac{\mathbb{E}[\ell(\mathcal A, t)]}{t^2}\,d t\leq 1.
\]

Choose $T$ such that $\mathbb{E}[\ell(\mathcal A, T)]/T \ge \frac1C - \varepsilon$. We have as well $\mathbb{E}[\ell(\mathcal A, t)]/t\geq 1/R$ by definition of the robustness, for all $t\in[T/2,T]$. Hence we get
\[
  \frac{1}{C} - \varepsilon +\frac{1}{R}\bigl(\ln(T)-\ln(T/2)\bigr)
  =\frac{1}{C} +\frac{\ln(2)}{R} - \varepsilon \leq 1.
\]

As $\varepsilon$ tends to $0$, we get the desired inequality.
\end{proof}

\subsection{Proof of Proposition~\ref{prop:contract.function}}

We first prove that for every $s\in\mathbb R$ such that $B(s)\leq T$,
\begin{equation}
  \mathbb E[\ell(X_B,T)]\geq \widetilde B(s).
  \label{eq:exp_big_CRB}
\end{equation}

We fix some interruption time $T$, $s\in\mathbb R$ with $B(s)\leq T$ and a random seed $\lambda\in[0,1)$. Let $j:=\lfloor s-\lambda\rfloor$. By definition of a contract function, $B$ is nondecreasing, so we have
\[
  B(j+\lambda)\leq B(s)\leq T.
\]

Thus contract $j$ is already completed at time $T$, and has length $D(j+\lambda):=B(j+\lambda)-B(j+\lambda-1)$, hence we get
\[
  \ell(X_B,T)\geq D(j+\lambda).
\]

Now notice that $\sigma=s-\lambda-\lfloor s-\lambda\rfloor$ is also uniform on $[0,1)$, and $j+\lambda=s-\sigma$, so taking the expectation over $\sigma$ instead of $\lambda$ gives us~\eqref{eq:exp_big_CRB}:
\begin{align*}
  \mathbb E[\ell(X_B,T)]
  &\geq \int_0^1 D(j + \lambda)\,d\lambda \\
  &= \int_0^1 D(s-\sigma)\,d\sigma \\
  &= \widetilde B(s).
\end{align*}

For the consistency inequality, fix $t\in\mathbb R$ and consider $T=B(t)$ and $s=t$. We obtain
\[
  \np(X_B,B(t))\leq \frac{B(t)}{\widetilde B(t)}.
\]
Taking the infimum over $t\in\mathbb R$,
\[
  \operatorname{cons}(X_B)\leq \inf_{t\in\mathbb R}\frac{B(t)}{\widetilde B(t)}.
\]

For the robustness, we use the right limit
\[
  B(r^+):=\lim_{\substack{s\downarrow r\\s>r}}B(s),
\]
and the generalized inverse
\[
  r_B(T)=\sup\{s\in\mathbb R:B(s)\leq T\}.
\]

Fix $T>0$, for every $s<r_B(T)$, we have $B(s)\leq T$, therefore~\eqref{eq:exp_big_CRB} gives
\[
  \mathbb E[\ell(X_B,T)]\geq \widetilde B(s).
\]

By continuity of $\widetilde B$, as $s\uparrow r_B(T)$, we obtain
\[
  \mathbb E[\ell(X_B,T)]\geq \widetilde B(r_B(T)),
\]
which means that
\begin{align*}
  \np(X_B,T)
  &\leq \frac{T}{\widetilde B(r_B(T))}\\
  &\leq \frac{B(r_B(T)^+)}{\widetilde B(r_B(T))}\\
  &\leq \sup_{t\in\mathbb R}\frac{B(t)}{\widetilde B(t)}.
\end{align*}

We finish the proof by taking the supremum over $T$, obtaining
$\operatorname{rob}(X_B)\leq\sup_{t\in\mathbb R}B(t)/\widetilde B(t)$.

\subsection{Proof of Theorem~\ref{thm:upper.easy}} \label{app:proof_upper_easy}

We first establish in Lemmas~\ref{lemma:numerical-bounds}-\ref{lem:intermediate-inequalities} several inequalities on the parameters $\alpha, \beta$ and $\tau$. These bounds are then used to verify the robustness requirement $\mathrm{CF}(t) \le R \widetilde{\mathrm{CF}} (t)$ for every $t \in \mathbb{R}$. Since the expression of $\widetilde{\mathrm{CF}} (t)$ changes at the breakpoints of $\mathrm{CF}$, the proof proceeds by considering the corresponding intervals separately. 

\begin{lemma} \label{lemma:numerical-bounds}
Let $R \geq R_{\mathrm{th}}$, let $\beta < \alpha$ be the two positive roots of $\Phi(x) = R$, and $\tau = 1 - \frac{\ln(2 - e^{-\alpha})}{\alpha}$. We have the following numerical bounds:
\begin{align}
  1.948 &\leq \alpha, \label{eq:alpha_inequality} \\
  \beta &\leq 0.789, \label{eq:beta_inequality}\\
  e^{-\alpha} &\leq 0.145,  \label{eq:e_alpha_inequality}\\
  0.682 &\leq \tau<1,\label{eq:tau_inequality}\\
  (1-e^{-\alpha})^2 &>0.73,\label{eq:1_e_alpha_inequality}\\
  \beta e^{-\beta}(2-e^{-\beta}) &<0.558,\label{eq:beta_stuff_inequality}\\
  2\beta e^{-\beta} &<0.719 \label{eq:beta_stuff_prime_ineq}
\end{align}

And for the specific case $R = R_{\mathrm{th}} = 2.65$, we have 
\begin{align}
  1.948 &\leq \alpha_{\mathrm{th}} \leq 1.949  \label{eq:alpha_th_inequality} \\
  0.788 &\leq \beta_{\mathrm{th}} \leq 0.789  \label{eq:beta_th_inequality}\\
  0.682 &\leq \tau_{\mathrm{th}} \leq 0.683  \label{eq:tau_th_inequality}
\end{align} 

\end{lemma}

\begin{proof}
For every $R$, the values $\beta(R),\alpha(R)>0$ are the two solutions of
$R=\Phi(x)$, where $\Phi(x)=x/(1-e^{-x})^2$. Notice that $\Phi$ is decreasing
on $(0,r^*)$ and increasing on $(r^*,+\infty)$, where $r^*$ is around $1.256$
and $\Phi(r^*)=R^*$. Hence $\beta(R)$ is decreasing, whereas
$\alpha(R)$ is increasing.

We have $\Phi(1.948)<R_{\mathrm{th}}<\Phi(1.949) $ and $\Phi(0.789) < R_{\mathrm{th}} < \Phi(0.788)$, which gives us the two inequalities \eqref{eq:alpha_th_inequality} and \eqref{eq:beta_th_inequality}. 

For \eqref{eq:tau_inequality} and \eqref{eq:tau_th_inequality}, we prove that $\tau$ is an increasing function of $\alpha$. Indeed, 
\[
   \frac{\mathrm{d} \tau}{\mathrm{d}\alpha} = \frac{\ln(2 - e^{-\alpha}) - \frac{\alpha e^{-\alpha}}{2 - e^{-\alpha}}}{\alpha^2}.
\]

Let $h(\alpha) = \ln(2 - e^{-\alpha}) - \frac{\alpha e^{-\alpha}}{2 - e^{-\alpha}}$, we have $h(0) = 0$ and $\frac{\mathrm{d} h}{\mathrm{d}\alpha} = \frac{2 \alpha e^{-\alpha}}{(2 - e^{-\alpha})^2} > 0$. Hence $h$ is positive and so $\tau$ is increasing in $\alpha$. Now recall that $\alpha$ is increasing in $R$, so $\frac{\mathrm{d} \tau}{\mathrm{d}R} > 0$. Computations then give us the inequalities. 

Every other inequality follows from monotonicity, namely:
\begin{itemize}
  \item $e^{-\alpha}$ is decreasing in $\alpha$.
  \item $(1 - e^{-\alpha})^2$ is increasing in $\alpha$.
  \item $\beta e^{-\beta} (2 - e^{-\beta})$ is increasing in $\beta$.
  \item $2 \beta e^{-\beta} $ is increasing in $\beta$,
\end{itemize}
which concludes the proof.
\end{proof}

\begin{lemma}
Let $R\geq R_{\mathrm{th}}$, and let $\beta(R)<\alpha(R)$ be the two
positive solutions of $x=R(1-e^{-x})^2$. The function
$R\mapsto\alpha(R)\beta(R)$ is decreasing.
\label{lemma:beta-alpha-decreasing}
\end{lemma}

\begin{proof}
Since $R\mapsto\alpha(R)$ is strictly increasing, define $b$ by
\[
  b(\alpha(R))=\beta(R).
\]
Thus $b(\alpha)$ is the small root corresponding to the large root $\alpha$.
Let $P(\alpha)=\alpha b(\alpha)$; it suffices to prove that
$\mathrm{d}P/\mathrm{d}\alpha\leq0$. We have
$\Phi(x)=x/(1-e^{-x})^2$, hence
$\log\Phi(x)=\log x-2\log(1-e^{-x})$, which gives
\[
  \frac{x\Phi'(x)}{\Phi(x)}=1-\frac{2x}{e^x-1}.
\]

We know that $\Phi(b(\alpha))=\Phi(\alpha)$. Differentiating with respect
to $\alpha$ gives
\[
  \Phi'(b(\alpha))\frac{\mathrm{d}b}{\mathrm{d}\alpha}
  =\Phi'(\alpha).
\]
Let $L(x)=x\Phi'(x)/\Phi(x)$. We have
\[
  \frac{\mathrm{d}b}{\mathrm{d}\alpha}
  =\frac{\Phi'(\alpha)}{\Phi'(b(\alpha))}
  =\frac{b(\alpha)L(\alpha)}{\alpha L(b(\alpha))},
\]
and finally
\[
  \frac{\mathrm{d}P}{\mathrm{d}\alpha}
  =b(\alpha)+\alpha\frac{\mathrm{d}b}{\mathrm{d}\alpha}
  =\frac{b(\alpha)\bigl(L(\alpha)+L(b(\alpha))\bigr)}
         {L(b(\alpha))}.
\]
Note that $L(x)$ is negative on the small-root branch, which is the
range of $b$, and positive on the large-root branch, which is the domain of
$\alpha$. Hence
\[
  \frac{\mathrm{d}P}{\mathrm{d}\alpha}\leq0
  \quad\Longleftrightarrow\quad
  L(\alpha)+L(b(\alpha))\geq0,
\]
which itself is equivalent to
$\alpha/(e^{\alpha}-1)+b(\alpha)/(e^{b(\alpha)}-1)\leq1$.
In order to prove this inequality, we introduce $A(x)=x/(e^x-1)$; we 
need $A(\alpha)+A(b(\alpha))\leq1$.

Since $R\geq R_{\mathrm{th}}$, we have $\alpha\geq1.948$, we start by proving this inequality when $1.948\leq\alpha\leq10$.

Note that $A$ is decreasing on $\mathbb R^+$, indeed
\[
    A'(x)=\frac{e^x-1-xe^x}{(e^x-1)^2}<0.
  \]
  The function $b$ is decreasing. Choose a partition of $[1.948,10]$ and
  consider one of its intervals $[u,v]$. For every $\alpha\in[u,v]$, we have
  \[
    \alpha\geq u,\qquad b(\alpha)\geq b(v).
  \]
  Since $A$ is decreasing, we get that $A(\alpha)\leq A(u)$ and
  $A(b(\alpha))\leq A(b(v))$. Hence
  \[
    A(\alpha)+A(b(\alpha))\leq A(u)+A(b(v)).
  \]
  We will verify that $A(u)+A(b(v))\leq1$, for each $[u,v]$. The following nine intervals suffice; $U$ denotes the certified upper bound $A(u)+A(b(v))$, and the last
  column is $1-U$.

  \begin{table}[ht]
    \centering
    \caption{Interval certificate for $1.948\leq\alpha\leq10$.}
    \begin{tabular}{cccc}
      \hline
      interval $[u,v]$ & $b(v)$ enclosure & $U$ & $1-U$\\
      \hline
      $[1.948,2.000]$ & $[0.765860106,0.765860107]$ & $0.989353357$ & $0.010646643$ \\
$[2.000,2.070]$ & $[0.736546629,0.736546630]$ & $0.989566832$ & $0.010433168$ \\
$[2.070,2.160]$ & $[0.701526530,0.701526531]$ & $0.988840464$ & $0.011159536$ \\
$[2.160,2.290]$ & $[0.655639525,0.655639526]$ & $0.989323050$ & $0.010676950$ \\
$[2.290,2.490]$ & $[0.594226405,0.594226406]$ & $0.990170469$ & $0.009829531$ \\
$[2.490,2.800]$ & $[0.516405749,0.516405750]$ & $0.989031536$ & $0.010968464$ \\
$[2.800,3.360]$ & $[0.413313644,0.413313645]$ & $0.988831081$ & $0.011168919$ \\
$[3.360,4.670]$ & $[0.274885966,0.274885967]$ & $0.989756281$ & $0.010243719$ \\
$[4.670,10.000]$ & $[0.111690346,0.111690347]$ & $0.989376762$ & $0.010623238$ \\
      \hline
    \end{tabular}
  \end{table}

  It remains to prove the case $\alpha\geq10$.

  Since $\alpha\geq10$, we must have $b(\alpha)\leq1$ (in fact even close
  to $0.1$). We have the inequality
  \[
    \forall x\in(0,1],\qquad A(x)\leq1-\frac{x}{3},
  \]
  indeed, $e^x-1\geq x(1+x/2)$ and so
  $A(x)\leq1/(1+x/2)\leq1-x/3$. This last inequality can be seen as
  $(1-x/3)(1+x/2)=1+x(1-x)/6\geq1$.

  Applying this new inequality to $b(\alpha)$ gives
  $A(b(\alpha))\leq1-b(\alpha)/3$, so we only need to prove that
  $A(\alpha)\leq b(\alpha)/3$. We have, since $\alpha\geq10$,
  \[
    A(\alpha)=\frac{\alpha}{e^{\alpha}-1}
    \leq2\alpha e^{-\alpha}
    \leq\frac{1}{6\alpha},
  \]
  where the last inequality uses that $12\alpha^2e^{-\alpha}$ is decreasing
  for $\alpha\geq10$ and $1200e^{-10}<1$. We need a last relation between
  $b(\alpha)$ and $\alpha$. We have
  $1-e^{-b(\alpha)}\leq b(\alpha)$, so
  $\Phi(b(\alpha))\geq1/b(\alpha)$. Since
  $\Phi(b(\alpha))=\Phi(\alpha)$, we have
  \[
    b(\alpha)\geq\frac{1}{\Phi(\alpha)}
    =\frac{(1-e^{-\alpha})^2}{\alpha}
    \geq\frac{1}{2\alpha}.
  \]
  The last inequality also holds because $\alpha\geq10$. This finally gives
  us $A(\alpha)\leq1/(6\alpha)\leq b(\alpha)/3$, which means
  $\mathrm{d}P/\mathrm{d}\alpha\leq0$.
\end{proof}

\begin{lemma} \label{lemma:a-r-exp-beta-a}
Let $R\geq R_{\mathrm{th}}$, let $\beta<\alpha$ be the solutions of
$\Phi(x)=R$, and let $\tau=1-\ln(2-e^{-\alpha})/\alpha$. It holds that \[
    \tau R e^{-\beta \tau} > 1.04.
\]
\end{lemma} 

\begin{proof}
    We make the dependence on $R$ explicit and define
    \begin{align*}
      g(R)&=\tau(R)R e^{-\beta(R)\tau(R)},\\
      \tau(R)&=1-\frac{\ln(2-e^{-\alpha(R)})}{\alpha(R)}.
    \end{align*}
    We show that $\mathrm{d}g/\mathrm{d}R\geq0$. We have
    \begin{align}
        \frac{\mathrm{d}}{\mathrm{d}\alpha}
        \left(\frac{\tau}{\alpha}\right)
        &= \frac{
         2 \ln(2 - e^{-\alpha}) - \alpha - \frac{\alpha e^{-\alpha}}{2 - e^{-\alpha}}
        }{\alpha^3} \notag \\
        &\leq \frac{2 \ln(2) - \alpha}{\alpha^3} \leq 0 \label{eq:tau_alpha_decreasing}
    \end{align}
    using that $\alpha \geq 1.948$ from \eqref{eq:alpha_inequality}. Moreover,
    \[
      \beta(R)\tau(R)
      = \left(\alpha(R)\beta(R)\right) \cdot \left(\frac{\tau(R)}{\alpha(R)}\right).
    \]
    Both factors on the right hand side are decreasing in $R$, the first one by
    Lemma~\ref{lemma:beta-alpha-decreasing} and the second one by equation~\eqref{eq:tau_alpha_decreasing}; hence
    $\beta(R)\tau(R)$ is decreasing. Since $\tau(R)$ is increasing, all three
    positive factors in $g(R)$ are increasing, and therefore
    $\mathrm{d}g/\mathrm{d}R\geq0$. We obtain
    \[
     g(R) \geq R_{\mathrm{th}}\tau(R_{\mathrm{th}})
       e^{-\beta(R_{\mathrm{th}})\tau(R_{\mathrm{th}})}.
    \]
    
    Now recall that \begin{align*}
        1.948 < \alpha(R_{\mathrm{th}}) < 1.949 \\
        0.788 < \beta(R_{\mathrm{th}}) < 0.789 \\
        0.682 < \tau(R_{\mathrm{th}}) < 0.683. \\
    \end{align*}
    
    This gives us that
    $\beta(R_{\mathrm{th}})\tau(R_{\mathrm{th}})\leq0.538887$ and thus
    \[
        g(R) \geq 0.682 \cdot R_{\mathrm{th}} \cdot e^{-0.538887} > 1.04.
    \]

\end{proof}

\begin{lemma}\label{lem:intermediate-inequalities}
Let $R \ge R_{\mathrm{th}}$, and let $0<\beta<\alpha$ be the two
solutions of
\[
    \Phi(x)=\frac{x}{(1-e^{-x})^2}=R.
\]
Let $\tau = 1-\frac{\ln(2-e^{-\alpha})}{\alpha},
K=\frac{R\tau}{\beta},\delta=K-\tau$, and $m=\delta-2Ke^{-\beta}$. Finally, define
\begin{align*}
    F(t) &:= \delta e^{\beta t} -K-2(t-1)-\tau +\frac{e^{\alpha(\tau+t-2)}-1}{\alpha}, \\ 
     G(t) &:= m\beta e^{\beta t} +e^{\alpha(\tau+t-2)}.
\end{align*}
Then $G$ is nondecreasing on $[1,2-\tau]$ and:
\begin{align}
    G(2-\tau)&<0,\label{eq:G-endpoint} \\
    \delta\beta^2 &\le \alpha, \label{eq:delta-beta}\\
    m &<0, \label{eq:m-negative}\\
    F(t) &\ge 0,& 1-\tau\le t\le 1. \label{eq:F-positive}
\end{align}
\end{lemma}

\begin{proof}
Since $\Phi(\beta)=R$, we first have
\begin{equation}
    K
    =\frac{R\tau}{\beta}
    =\frac{\tau}{(1-e^{-\beta})^2}. \label{eq:K_def}
\end{equation}
Consequently,
\begin{equation}
    \delta
    =
    \tau
    \frac{e^{-\beta}(2-e^{-\beta})}
         {(1-e^{-\beta})^2},
    \qquad
    m
    =
    -\tau
    \frac{e^{-2\beta}}
         {(1-e^{-\beta})^2}.
    \label{eq:delta-m-identities}
\end{equation}

We prove the four claims separately.

\paragraph{Proof of~\eqref{eq:G-endpoint}.}
Differentiating gives
\[
    G'(t)
    =
    m\beta^2e^{\beta t}
    +\alpha e^{\alpha(\tau+t-2)}.
\]
Using~\eqref{eq:delta-m-identities} and
$\Phi(\alpha)=\Phi(\beta)$, the inequality $G'(t)\ge0$ is
equivalent to
\begin{equation}
    e^{\alpha(\tau+t-2)+\beta(2-t)}
    \ge
    \frac{\tau\beta}{(1-e^{-\alpha})^2}.
    \label{eq:Gprime-reduced}
\end{equation}
Since $\alpha>\beta$, the left-hand side is increasing in $t$.
It is therefore enough to verify~\eqref{eq:Gprime-reduced} at
$t=1$. Using $e^{\alpha(\tau-1)} = \frac{1}{2-e^{-\alpha}},$
the desired inequality becomes
\[
    \tau\beta e^{-\beta}(2-e^{-\alpha})
    \le
    (1-e^{-\alpha})^2.
\]
By Lemma~\ref{lemma:numerical-bounds},
\[
    \tau\beta e^{-\beta}(2-e^{-\alpha})
    \le
    2\beta e^{-\beta}
    <0.719
    <0.73
    <(1-e^{-\alpha})^2.
\]
Thus $G'(t)\ge0$ for every $t\in[1,2-\tau]$. At the right endpoint,
\begin{align*}
    G(2-\tau) &= 1+\beta m e^{\beta(2-\tau)}\\
    &= 1 - \frac{\tau\beta e^{-\beta\tau}}{(1-e^{-\beta})^2}\\
    &= 1-\tau R e^{-\beta\tau}.
\end{align*}

Lemma~\ref{lemma:a-r-exp-beta-a} gives $\tau R e^{-\beta\tau}>1.04$, and therefore $G(2-\tau)<0$.

\paragraph{Proof of~\eqref{eq:delta-beta}.}
Using $\Phi(\alpha)=\Phi(\beta)$ and
\eqref{eq:delta-m-identities}, we obtain
\[
\begin{aligned}
    \delta\beta^2
    &=
    \tau\beta^2
    \frac{e^{-\beta}(2-e^{-\beta})}
         {(1-e^{-\beta})^2} \\
    &=
    \tau\alpha
    \frac{\beta e^{-\beta}(2-e^{-\beta})}
         {(1-e^{-\alpha})^2}.
\end{aligned}
\]
By Lemma~\ref{lemma:numerical-bounds}, we have $\tau<1$ as well as $\beta e^{-\beta}(2-e^{-\beta})<0.558$ and $(1-e^{-\alpha})^2>0.73.$ Hence
\[
    \frac{\delta\beta^2}{\alpha}
    <
    \frac{0.558}{0.73}
    <1,
\]
which proves~\eqref{eq:delta-beta}.

\paragraph{Proof of~\eqref{eq:m-negative}.}
The second identity in~\eqref{eq:delta-m-identities} gives directly
\[
    m
    =
    -\tau
    \frac{e^{-2\beta}}
         {(1-e^{-\beta})^2}
    <0.
\]

\paragraph{Proof of~\eqref{eq:F-positive}.}
We have
\begin{align*}
    F'(t) &= \delta\beta e^{\beta t} - 2 + e^{\alpha(\tau+t-2)}, \\
    F''(t) &= \delta\beta^2e^{\beta t} + \alpha e^{\alpha(\tau+t-2)}>0, \\
    F'''(t) &= \delta\beta^3e^{\beta t} + \alpha^2e^{\alpha(\tau+t-2)}>0,
\end{align*}
so $F''$ is positive and increasing on $[1 - \tau,1]$. Suppose that, on a given range of $\alpha$, we have certified bounds
\[
    F(1 - \tau)\ge A,
    \qquad
    F'(1 - \tau)\ge B,
    \qquad
    F''(1 - \tau)\ge\mu>0.
\]
For $s=t-1+\tau \ge0$, Taylor's theorem gives
\[
    F(1 - \tau + s)
    \ge
    A + B s + \frac{\mu}{2}s^2.
\]
Therefore
\begin{equation}
    F(t)
    \ge
    A-\frac{\max\{0,-B\}^2}{2\mu}.
    \label{eq:F-taylor-bound}
\end{equation}

We have the following equalities
\[
\begin{aligned}
    F(1 - \tau) &=
    \delta\bigl(e^{\beta(1-\tau)}-1\bigr)
    +\frac{e^{-\alpha}-1}{\alpha},\\
    F'(1 - \tau)
    &=
    \delta\beta e^{\beta(1-\tau)}
    -2+e^{-\alpha},\\
    F''(1 - \tau)
    &=
    \delta\beta^2 e^{\beta(1-\tau)}
    +\alpha e^{-\alpha}.
\end{aligned}
\]
Using the monotonicity of $\beta$ and $\tau$ with respect to
$\alpha$, together with outward-rounded interval arithmetic,
gives the following certificate.

\begin{table}[h]
\centering
\small
\begin{tabular}{c|rrrr}
\hline
$\alpha$-interval
& $A_{\mathrm{low}}$
& $B_{\mathrm{low}}$
& $\mu_{\mathrm{low}}$
& margin \\
\hline
$[\alpha(R_{\mathrm{th}}),1.980]$
& $0.018486955$
& $-0.226181399$
& $1.554393652$
& $0.002031013$ \\

$[1.980,2.000]$
& $0.025606903$
& $-0.207977098$
& $1.548438669$
& $0.011639778$ \\

$[2.000,2.200]$
& $0.029655186$
& $-0.197371832$
& $1.490417639$
& $0.016586486$ \\

$[2.200,2.350]$
& $0.071979140$
& $-0.073220859$
& $1.452074242$
& $0.070133059$ \\

$[2.350,3.000]$
& $0.099677848$
& $0.023156089$
& $1.315131951$
& $0.099677848$ \\

$[3.000,+\infty)$
& $0.103691952$
& $0.213651136$
& $0.602011391$
& $0.103691952$ \\
\hline
\end{tabular}
\caption{Certified lower bounds for
Equation~\eqref{eq:F-taylor-bound}.}
\label{tab:F-certificate}
\end{table}

In each interval the last column, namely
\[
    A_{\mathrm{low}}
    -
    \frac{\max\{0,-B_{\mathrm{low}}\}^2}
         {2\mu_{\mathrm{low}}},
\]
is strictly positive. Hence
\[
    F(t)\ge0
    \qquad
    \text{for every }t\in[1-\tau,1],
\]
which proves~\eqref{eq:F-positive}.
\end{proof}

We now use Lemma~\ref{lem:intermediate-inequalities} to prove that $\mathrm{CF}$ satisfies the robustness requirement. We also check that $\mathrm{CF}$ is indeed a contract function, and that its consistency matches the one stated in the theorem. 

\begin{proof}[Proof of Theorem~\ref{thm:upper.easy}]
We first verify that $\mathrm{CF}$ is a contract function. Recall that
\[
\mathrm{CF}(t)=
\begin{cases}
e^{\alpha(t+\tau)}, & t<-\tau,\\
1, & -\tau\le t\le0,\\
R\tau e^{\beta t}, & t>0.
\end{cases}
\]
The function is clearly nondecreasing except possibly at $t=0$. By Lemma~\ref{lemma:a-r-exp-beta-a}, $R\tau e^{-\beta\tau}>1$.
In particular, $R\tau>1$, so the jump at $t=0$ is also nondecreasing. Moreover,
\[
    \lim_{t\to-\infty}\mathrm{CF}(t)=0,
    \qquad
    \lim_{t\to+\infty}\mathrm{CF}(t)=+\infty,
    \qquad
    \mathrm{CF}(0)=1.
\]
Thus $\mathrm{CF}$ is indeed a contract function. It remains to prove the robustness condition
\begin{align}
    \mathrm{CF}(t)\le R\widetilde{\mathrm{CF}}(t),
    \qquad t\in\mathbb R. \label{eq:rob_criterion_thm}
\end{align}

We define $J(x):=\int_0^x \mathrm{CF}(s)\,ds$, which gives
\[
J(x)=
\begin{cases}
\displaystyle
\frac{e^{\alpha(x+\tau)}-1}{\alpha}-\tau,
    & x\le-\tau,\\[1ex]
x,
    & -\tau\le x\le0,\\[1ex]
\displaystyle
K(e^{\beta x}-1),
    & x\ge0,
\end{cases}
\]
where $K:=\frac{R\tau}{\beta}$. Moreover,
\begin{equation}
    \widetilde{\mathrm{CF}}(t)
    =J(t)-2J(t-1)+J(t-2).
    \label{eq:CFtilde-J}
\end{equation}

We set
\[
    \Delta(t)
    :=
    \widetilde{\mathrm{CF}}(t)
    -\frac{\mathrm{CF}(t)}{R},
\]
so that the robustness criterion \eqref{eq:rob_criterion_thm} reduces to the following property
\[
    \Delta(t)\ge0
    \qquad\text{for every }t\in\mathbb R.
\]

The expression of $\Delta$ changes whenever one of the arguments
$t$, $t-1$, or $t-2$ crosses one of the breakpoints $-\tau$ and $0$
of $\mathrm{CF}$. We therefore verify the inequality successively on
the following intervals:
\[(-\infty,-\tau), [-\tau,0],
[0,1-\tau], [1-\tau,1],
[1,2-\tau],[2-\tau,2],
[2,+\infty).
\]

\textbf{Case 1: $t<-\tau$.}

In this case, all three arguments $t$, $t-1$, and $t-2$ in
\eqref{eq:CFtilde-J} lie in the exponential part of $\mathrm{CF}$.
Hence
\[
    \widetilde{\mathrm{CF}}(t)
    =
    e^{\alpha(t+\tau)}
    \frac{(1-e^{-\alpha})^2}{\alpha}.
\]
Since $\Phi(\alpha)=R$, we have
\[
    \frac{(1-e^{-\alpha})^2}{\alpha}
    =
    \frac1R,
\]
and therefore $\widetilde{\mathrm{CF}}(t) = \mathrm{CF}(t) / R.$ Thus
\[
    \Delta(t)=0,
    \qquad t<-\tau.
\]

\textbf{Case 2: $-\tau\le t\le0$.}

Direct substitution into \eqref{eq:CFtilde-J} gives
\[
    \widetilde{\mathrm{CF}}(t)
    =
    t+\tau+\frac{1}{\alpha}
    +\frac{
        e^{\alpha(\tau+t-1)}(e^{-\alpha}-2)
    }{\alpha}.
\]
Using $(2-e^{-\alpha})e^{\alpha(\tau-1)}=1$, which follows directly from the definition of $\tau$, we obtain
\[
    \widetilde{\mathrm{CF}}'(t)
    =
    1-e^{\alpha t}
    \ge0.
\]
Hence $\widetilde{\mathrm{CF}}$ is nondecreasing on $[-\tau,0]$. At the left endpoint,
\[
    \widetilde{\mathrm{CF}}(-\tau)
    =
    \frac{(1-e^{-\alpha})^2}{\alpha}
    =
    \frac1R.
\]
Since $\mathrm{CF}(t)=1$ on $[-\tau,0]$, it follows that $\widetilde{\mathrm{CF}}(t)
    \ge
    1/R
    =
    \mathrm{CF}(t) / R.$
Therefore
\[
    \Delta(t)\ge0,
    \qquad -\tau\le t\le0.
\]

\textbf{Case 3: $0 < t\le1-\tau$.}

On this interval, direct substitution in \eqref{eq:CFtilde-J} gives
\[
    \Delta(t)
    =
    \delta(e^{\beta t}-1)
    +\frac{1-e^{\alpha t}}{\alpha}.
\]
Consequently,
\[
    \Delta''(t)
    =
    \delta\beta^2e^{\beta t}
    -\alpha e^{\alpha t}.
\]
By Lemma~\ref{lem:intermediate-inequalities}, $\delta\beta^2\le\alpha.$ Since $\beta<\alpha$ and $t\ge0$, we also have $e^{\beta t}\le e^{\alpha t}.$ Thus
\[
    \Delta''(t)\le0,
\]
so $\Delta$ is concave on $(0,1-\tau]$. Moreover, $\Delta(0^+)=0,$
while, by the definition of $F$ and Lemma~\ref{lem:intermediate-inequalities},
\[
    \Delta(1-\tau)
    =
    F(1-\tau)
    \ge0
\]
By concavity, $\Delta$ lies above the chord joining its endpoint values. Since both endpoint values are nonnegative,
\[
    \Delta(t)\ge0,
    \qquad 0 < t\le1-\tau.
\]

\textbf{Case 4: $1-\tau\le t\le1$.}

On this interval,
\[
    \Delta(t)
    =
    \delta e^{\beta t}
    -K
    -2(t-1)
    -\tau
    +\frac{e^{\alpha(\tau+t-2)}-1}{\alpha}
    =F(t).
\]
Therefore the condition $\Delta(t) \geq 0$ follows directly from Lemma~\ref{lem:intermediate-inequalities}.

\textbf{Case 5: $1\le t\le2-\tau$.}

Here,
\[
    \Delta(t)
    =
    \delta e^{\beta t}
    -2Ke^{\beta(t-1)}
    +K-\tau
    +\frac{e^{\alpha(\tau+t-2)}-1}{\alpha}.
\]
Differentiating yields
\[
    \Delta'(t)
    =
    m\beta e^{\beta t}
    +e^{\alpha(\tau+t-2)}
    =
    G(t).
\]
By Lemma~\ref{lem:intermediate-inequalities}, $G$ is nondecreasing
on $[1,2-\tau]$ and $G(2-\tau)<0.$ Hence, for every $t\le2-\tau$ we have
\[
    G(t)\le G(2-\tau)<0.
\]
Thus $\Delta'(t)<0$ throughout $[1,2-\tau]$, and so $\Delta$ is decreasing on this interval. It will be proved in the next case that
\[
    \Delta(2-\tau)\ge0.
\]
Since $\Delta$ is decreasing, this implies
\[
    \Delta(t)\ge\Delta(2-\tau)\ge0,
    \qquad 1\le t\le2-\tau.
\]

\textbf{Case 6: $2-\tau\le t\le2$.}

Equation~\eqref{eq:CFtilde-J} gives
\begin{align*}
    \Delta(t)
    &=
    me^{\beta t}+K+t-2, \\
    \Delta'(t)
    &=
    m\beta e^{\beta t}+1.
\end{align*}
Since $m<0$ by Lemma~\ref{lem:intermediate-inequalities},
$\Delta'$ is decreasing. Furthermore,
\[
    \Delta'(2-\tau)
    =
    1+m\beta e^{\beta(2-\tau)}
    =
    G(2-\tau)
    <0.
\]
Therefore
\[
    \Delta'(t)<0,
    \qquad 2-\tau\le t\le2,
\]
so $\Delta$ is decreasing on this interval as well. At the right endpoint,
\begin{align*}
    \Delta(2)
    &=
    me^{2\beta}+K\\
    &=
    K(e^\beta-1)^2-\tau e^{2\beta}\\
    &=0,
\end{align*}
where the last equality follows from the definition of $K$ and $\beta$, given as \eqref{eq:K_def}. Since $\Delta$ is decreasing and $\Delta(2)=0$, we obtain
\[
    \Delta(t)\ge0,
    \qquad 2-\tau\le t\le2.
\]
In particular, we get the inequality needed for the previous case, i.e. \[
    \Delta(2-\tau)\ge0.
\]

\textbf{Case 7: $t\ge2$.}

For $t\ge2$, all three arguments $t$, $t-1$, and $t-2$ in
\eqref{eq:CFtilde-J} belong to the exponential tail. Therefore
\[
\begin{aligned}
    \widetilde{\mathrm{CF}}(t)
    &=
    K e^{\beta t}(1-e^{-\beta})^2\\
    &=
    \tau e^{\beta t}\\
    &=
    \frac{\mathrm{CF}(t)}{R}.
\end{aligned}
\]
Thus
\[
    \Delta(t)=0,
    \qquad t\ge2.
\]

\medskip

Combining the seven cases, we have proved that $
    \Delta(t)\ge0
    \qquad\text{for every }t\in\mathbb R.
$ Equivalently,
\[
    \mathrm{CF}(t)
    \le
    R\widetilde{\mathrm{CF}}(t)
    \qquad\text{for every }t\in\mathbb R.
\]
Hence $\mathrm{CF}$ is $R$-robust by
Proposition~\ref{prop:contract.function}. It remains to compute its consistency guarantee. At $t=0$,
\[
\begin{aligned}
    \widetilde{\mathrm{CF}}(0)
    &=
    \tau
    +\frac{
        1-2e^{\alpha(\tau-1)}
        +e^{\alpha(\tau-2)}
    }{\alpha}\\
    &=
    \tau
    +\frac{
        1-e^{\alpha(\tau-1)}(2-e^{-\alpha})
    }{\alpha}\\
    &=\tau,
\end{aligned}
\]
again by the definition of $\tau$. Proposition~\ref{prop:contract.function}
therefore gives
\[
    \operatorname{cons}(\mathrm{CF})
    \le
    \frac{\mathrm{CF}(0)}
         {\widetilde{\mathrm{CF}}(0)}
    =
    \frac1\tau
    =
    \left(
        1-\frac{\ln(2-e^{-\alpha})}{\alpha}
    \right)^{-1}.
\]
Thus $\mathrm{CF}$ is $R$-robust and
\[
    \left(
        1-\frac{\ln(2-e^{-\alpha})}{\alpha}
    \right)^{-1}\text{-consistent}.
\]

\end{proof}

\subsection{Laplace Transform motivation for the choice of $\tau$}
\label{app:complex_analysis}

The purpose of this section is to motivate the choice of the parameter $\tau$ used in Theorem~\ref{thm:upper.hard}. We first study general solutions of the DDE \eqref{eq:DDE}, independently of the particular construction of Theorem~\ref{thm:upper.hard}. In particular, we establish an exponential growth bound, which guarantees that their Laplace transform is well defined in a right half-plane. We then specialize to a contract function which verifies \eqref{eq:def_constant}-\eqref{eq:def_discontinuity}, derive an explicit expression for the Laplace transform and examine the contribution associated with the characteristic root $\alpha$. This suggests choosing $\tau$ so that the corresponding coefficient is nonnegative, and, in the low-robustness regime, setting it to zero. This analysis is used only to guide the construction; feasibility of the resulting function is not treated. 

\begin{lemma} \label{lemma:B-exp-bounded}
Let $R > 0$, and let $B$ be any contract function satisfying \eqref{eq:DDE}. Then
\[
  |B(t)|=O(e^{4Rt})\qquad(t\to+\infty).
\]
\end{lemma}

\begin{proof}
Let us define $M(t)=\max \{|B(0^+)| ,\sup_{-2\leq s\leq t}|B(s)| \}$. Since $B$ is bounded on $[-2,0]$ we get $M(0)<+\infty$. From \eqref{eq:DDE},
\begin{align*}
  |B'(t)|
  &\leq R\bigl(|B(t)|+2|B(t-1)|+|B(t-2)|\bigr)\\
  &\leq4RM(t).
\end{align*}
Thus for all $t\geq0$,
\begin{align*}
  |B(t)|
  &\leq|B(0^+)|+\int_0^t|B'(s)|\,ds\\
  &\leq M(0)+4R\int_0^tM(s)\,ds.
\end{align*}

This gives $M(t)\leq M(0)+4R\int_0^tM(s)\,ds$ and so by Grönwall's Lemma,
$|B(t)|\leq M(t)\leq M(0)e^{4Rt}$.
\end{proof}

We now specialize to contract functions which satisfy \eqref{eq:def_constant}-\eqref{eq:DDE}. Let us fix $R > R^*$ and let
\[
  \widehat{B}(z):=\int_0^{+\infty}e^{-zt}B(t)\,dt
\]
be the Laplace Transform of $B$. Note that by Lemma~\ref{lemma:B-exp-bounded}, this converges on the half-plane $\Re z>4R$. Recall that $B(0^+)=R\widetilde B(0)$ and for all $t>0$,
$B'(t)=R(B(t)-2B(t-1)+B(t-2))$, multiplying this equality by $e^{-zt}$ and integrating from $0$ to $+\infty$ gives us
\begin{align*}
  \int_0^{+\infty}e^{-zt}B'(t)\,dt
  &=R\left(\widehat{B}(z)-2e^{-z}A_1(z)
  -2e^{-z}\widehat{B}(z)+e^{-2z}A_2(z)
  +e^{-2z}\widehat{B}(z)\right),\\[1ex]
  A_1(z)
  &:=\int_{-1}^{0}e^{-zt}B(t)\,dt
  =\frac{e^{\tau z}-e^{\alpha(\tau-1)+z}}{\alpha-z}
    +\frac{e^{\tau z}-1}{z},\\[1ex]
  A_2(z)
  &:=\int_{-2}^{0}e^{-zt}B(t)\,dt
  =\frac{e^{\tau z}-e^{\alpha(\tau-2)+2z}}{\alpha-z}
    +\frac{e^{\tau z}-1}{z}.\\[1ex]
\end{align*}
Integration by part gives, for all $z\in\mathbb C$ such that $\Re z > 4R$:
\begin{align*}
  \int_0^{+\infty}e^{-zt}B'(t)\,dt
  &=\bigl[e^{-z t} B(t)\bigr]_0^{+\infty}
    +z\widehat{B}(z)\\
  &= z \widehat{B}(z) - B(0^+) \\
  &=z\widehat{B}(z)-R\widetilde B(0).
\end{align*}

Hence we get that for sufficiently large $\Re z$,
\[
  \widehat{B}(z)
  =\frac{R\bigl(e^{-2z}A_2(z)-2e^{-z}A_1(z)+\widetilde B(0)\bigr)}
         {z-R(1-e^{-z})^2}.
\]

Hence we define
$\mathcal{N}(z)=R(e^{-2z}A_2(z)-2e^{-z}A_1(z)+\widetilde B(0))$ and
$\mathcal{H}(z)=z-R(1-e^{-z})^2$. We get that $\mathcal{N}/\mathcal{H}$ is the meromorphic continuation of $\widehat{B}$ on $\mathbb C$.

To motivate the choice of the parameters, we only compute the coefficient associated with the characteristic root $\alpha$. Since $\alpha$ is a simple root of $\mathcal{H}$, which we can check by $\mathcal{H}'(\alpha)\neq0$, we have around $z=\alpha$:
\[
  \mathcal{H}(z)=\mathcal{H}'(\alpha)(z-\alpha)+O((z-\alpha)^2).
\]
Adding that $\mathcal{N}(z)=\mathcal{N}(\alpha)+O(z-\alpha)$, we get that
\[
  \frac{\mathcal{N}(z)}{\mathcal{H}(z)}
  =\frac{\mathcal{N}(\alpha)}{\mathcal{H}'(\alpha)}\frac{1}{z-\alpha}+F(z),
\]
where $F$ is a function holomorphic near $\alpha$. Under the standard inverse-Laplace correspondence, a pole with residue $c_{\alpha}$ contributes a term $c_{\alpha} e^{\alpha t}$, hence the coefficient associated with the mode $e^{\alpha t}$ is
\[
  c_{\alpha}=\frac{\mathcal{N}(\alpha)}{\mathcal{H}'(\alpha)}.
\]

The residue $c_\alpha$ can be interpreted as the coefficient associated with the $e^{\alpha t}$ mode. A negative value of $c_\alpha$ is therefore an indication that the resulting function will fail to remain feasible. This motivates requiring $c_{\alpha} \geq 0$.

With the original choice $\tau = 1 - \frac{\ln(2 - e^{-\alpha})}{\alpha},$ the coefficient $c_\alpha$ becomes negative below the critical value $R_c$. This motivates modifying $\tau$ in the low-robustness regime. We choose $\tau$ so that $c_\alpha = 0$; writing $p = e^{\alpha (\tau - 1)}$, this condition is equivalent to $\Xi(p, \alpha) = 0$, which yields the definition used in Theorem~\ref{thm:upper.hard}. 

\subsection{Proof of Theorem~\ref{thm:upper.hard}}
\label{app:proof_DDE_construction}

We first verify that the parameters $\alpha_c$ and $p$ used in the construction are well defined. Let $\alpha^*$ denote $\alpha(R^*)$, i.e. the minimizer of $\Phi$. Recall that \[
    \Phi'(\alpha) = \frac{h(\alpha)}{(1 - e^{-\alpha})^3}, \quad h(\alpha) := 1 - (2 \alpha + 1) e^{-\alpha},
\]
and therefore that $h(\alpha^*) = 0,$ and $h(\alpha) > 0$ for $\alpha > \alpha^*$. For convenience, we redefine $\Xi$ as a two-variable function, i.e. \[
    \Xi(x, \alpha) := \alpha + \log x + 1 + 2 e^{-\alpha} - e^{- 2 \alpha} + x (\alpha e^{-\alpha} + (2 - e^{-\alpha}) \log x - 2(2 - e^{-\alpha}))
\]
which is defined for $\alpha \ge \alpha^*$ and $x \in I_\alpha = [e^{-\alpha}, (2 - e^{-\alpha})^{-1}]$. 

\paragraph{Proof that $\alpha_c$ is well defined}

Differentiating $\Xi$ twice with respect to the first variable gives \[
    \frac{\partial\, \Xi(x, \alpha)}{\partial x^2} =-\frac{1}{x^2}+\frac{2-e^{-\alpha}}{x}
    =\frac{x(2-e^{-\alpha})-1}{x^2}\leq 0,
\]
with strict inequality in the interior of $I_\alpha$. Hence $\Xi(\cdot, \alpha)$ is strictly concave on $I_\alpha$. At the left endpoint, we have \[
    \Xi(e^{-\alpha}, \alpha) = (1 - e^{-\alpha}) h(\alpha) \ge 0,
\]
with equality only for $\alpha = \alpha^*$. We now study the value at the right endpoint. Define \begin{equation*} 
    \psi(\alpha) = \Xi((2 - e^{-\alpha})^{-1}, \alpha). 
\end{equation*}
A direct computation gives us \[ 
    \psi(\alpha) = \frac{2\alpha}{2-e^{-\alpha}}
    -2\log(2-e^{-\alpha}) -(1-e^{-\alpha})^2.
\]
Notice that the equation $\psi(\alpha) = 0$ is the defining equation of $\alpha_c$ in Theorem~\ref{thm:upper.hard}. We next show that this equation has a unique solution for $\alpha \ge \alpha^*$. Differentiating $\psi$ yields \[ 
    \psi'(\alpha) = \frac{2}{(2 - e^{-\alpha})^2} ((1 - e^{-\alpha})^3 (2 - e^{-\alpha}) - \alpha e^{-\alpha}).
\]

Since $h(\alpha) \ge 0$ for $\alpha \ge \alpha^*$, we get $(2 \alpha + 1) e^{-\alpha} \le 1$ and thus $\alpha e^{-\alpha} \le \frac{1 - e^{-\alpha}}{2}$. Moreover, $\alpha^* > 1$, and therefore $e^{-\alpha} \le e^{-1} < 0.4$. Consequently, \[
    (1 - e^{-\alpha})^2 (2 - e^{-\alpha}) > (0.6)^2 \cdot \frac85 > \frac12,
\]
and thus $(1 - e^{-\alpha})^3 (2 - e^{-\alpha}) > \frac{1 - e^{-\alpha}}{2} \ge \alpha e^{-\alpha}$, which gives \[
    \psi'(\alpha) > 0, \quad \forall \alpha \ge \alpha^*.
\]

We now consider $\alpha = \alpha^*$, we have the equalities \begin{align*}
    \Xi(e^{-\alpha^*}, \alpha^*) &= 0 \\
    \frac{\partial\, \Xi}{\partial x}(e^{-\alpha^*}, \alpha^*) &= 0.
\end{align*}
Since $\Xi(\cdot, \alpha^*)$ is strictly concave, it follows that $\psi(\alpha^*) = \Xi((2 - e^{-\alpha^*})^{-1}, \alpha^*) < 0$.

On the other hand, as $\alpha \rightarrow +\infty$, we get $\psi(\alpha) = \alpha - 2 \log 2 - 1 + o(1)$, which gives us by continuity and monotonicity of $\psi$ that there exists a unique $\alpha_c > \alpha^*$ such that $\psi(\alpha_c) = 0$.

\paragraph{Proof that $p$ is well defined}

It only remains to show that $p$ is well defined when $R^* \le R \le R_c$, or equivalently when $\alpha^* \le \alpha \le \alpha_c$. From the previous calculations, we have \[
    \Xi(e^{-\alpha}, \alpha) \ge 0, \quad \Xi((2 - e^{-\alpha})^{-1}, \alpha) = \psi(\alpha) \le 0.
\]
Hence, by continuity, $\Xi(\cdot, \alpha)$ has a zero in $I_\alpha$, which we call $p$. Strict concavity shows that this zero is unique. 

\paragraph{Proof that $\tau$ is well defined}

If $R\geq R_c$, then $\tau > 0$ is equivalent to $2 \le e^{\alpha} + e^{-\alpha}$, which is true since $\alpha > 0$. 

Else, if $R < R_c$ we use that $p\in I_\alpha$, which means that $p \ge e^{-\alpha}$ and that $\log(p)\ge -\alpha$, hence $\tau \ge 0$.

\paragraph{Robustness requirement of $B$}

Let us assume, as stated in the theorem, that the obtained function $B$ is indeed a contract function (it is nondecreasing on $\mathbb R$). We start by verifying that the construction is $R$-robust, i.e. that $B(t)\leq R\widetilde B(t)$ for all $t\in\mathbb R$. We consider the following three cases:
\begin{itemize}
  \item If $t<-\tau$, then notice that since $\alpha$ is a root of $\Phi(x)=R$, we get $B(t)=R\widetilde B(t)$ on the whole interval.

  \item If $-\tau\leq t\leq0$, then we use the same argument as for the interval $[-\tau,0]$ of Theorem~\ref{thm:upper.easy}, replacing the equality $(2 - e^{-\alpha}) e^{\alpha (\tau - 1)} = 1$ by the inequality $(2 - e^{-\alpha}) e^{\alpha (\tau - 1)} \le 1$.

  \item If $t\geq0$, then we have by construction
  \[
    B'(t)=R\bigl(B(t)-2B(t-1)+B(t-2)\bigr),
  \]
  which is equivalent to $(B(t)-R\widetilde B(t))'=0$ on the same interval. Hence for all $t>0$, we have
  \[
    B(t)-R\widetilde B(t)=B(0^+)-R\widetilde B(0^+).
  \]
  We also have by definition $B(0^+)=R\widetilde B(0)$ and by continuity of $\widetilde B$ that $B(0^+) = R \widetilde B(0^+)$. This gives us that $B(t)=R\widetilde B(t)$ for all $t>0$.
\end{itemize}

\paragraph{Consistency of $B$}

We have in general that \[
    \widetilde B(0) = \tau + \frac{1 - (2 - e^{-\alpha}) e^{\alpha (\tau - 1)}}{\alpha}.
\]

If $R \geq R_c$, then $e^{\alpha (\tau - 1)} = \frac{1}{2 - e^{-\alpha}}$, thus \[
    \widetilde B(0) = \tau = 1 - \frac{\log(2 - e^{-\alpha})}{\alpha}.
\]

If $R < R_c$, then $e^{\alpha (\tau - 1)} = p$, so \[
\widetilde B(0) = 1 + \frac{\log p + 1 - (2 - e^{-\alpha}) p}{\alpha}
\]

In both cases, we have $B(0)/\widetilde B(0) = \chi(R)$, thus the consistency of $B$ is at most $\chi(R)$.

\subsection{Numerical evaluation of the DDE solution} \label{app:numeric_check_DDE}

We provide numerical evidence that the solution $B$ in Theorem~\ref{thm:upper.hard} is a contract function. For some given $R$, we compute $B$ iteratively using the method of steps: starting from $t = 0$, we solve the DDE successively on intervals where the delayed terms $B(t-1)$ and $B(t-2)$ are already known. This yields explicit exponential-polynomial expressions for $B$ on each interval, which can be evaluated together with their derivatives. Our implementation follows this interval-by-interval construction rather than using a standard time-stepping DDE solver. 

Since $B$ is already nondecreasing on $(-\infty,0)$ and the jump at $t = 0$ is upward, one only needs to check that $B'(t) > 0$ for $t > 0$ in order to verify monotonicity of $B$.

Moreover, the Laplace-transform analysis of Appendix~\ref{app:complex_analysis} suggests that the large-$t$ behavior of $B$ is governed by its dominant positive characteristic mode. In particular, we expect \[
    B'(t) \sim_{t \rightarrow +\infty} \begin{cases}
    \beta c_\beta e^{\beta t},& \quad R \le R_c \\
    \alpha c_\alpha e^{\alpha t},& \quad R > R_c.
    \end{cases}
\]
This motivates plotting the normalized derivative $B'(t) e^{-\gamma t}$, where $\gamma$ is equal to $\beta$ or $\alpha$ depending on $R$, as seen above. If the expected behavior holds, this function should converge to a positive constant that should approach $0$ when $R$ is slightly above $R_c$ as $c_\alpha$ tends to $0$. The implementation directly computes and plots this normalized derivative.

\begin{figure}[t]
    \centering

    \begin{subfigure}[t]{0.48\linewidth}
        \centering
        \includegraphics[width=\linewidth]{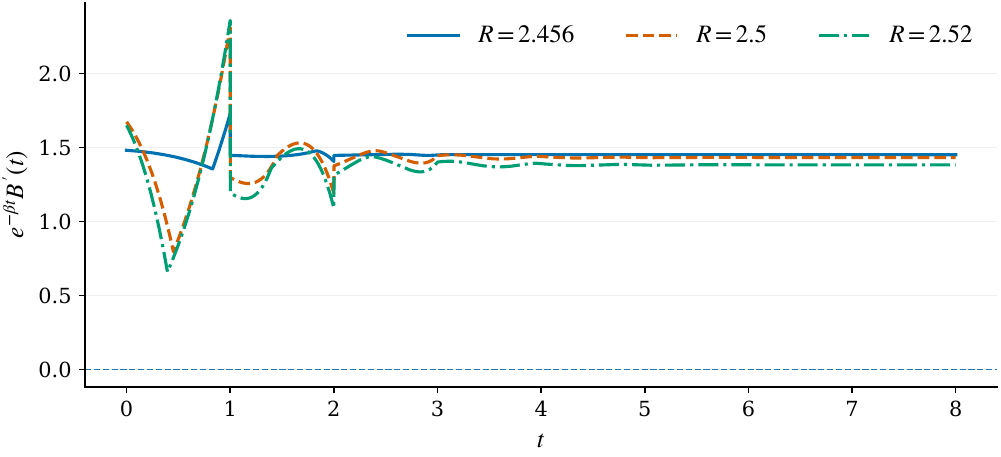}
        \caption{Normalized derivative $e^{-\beta t} B'(t)$.}
        \label{fig:normalized-derivative}
    \end{subfigure}
    \hfill
    \begin{subfigure}[t]{0.48\linewidth}
        \centering
        \includegraphics[width=\linewidth]{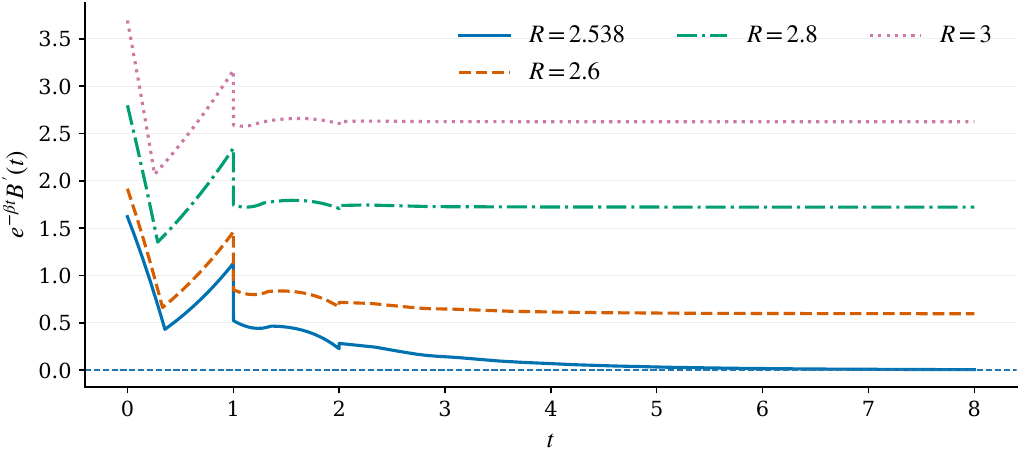}
        \caption{Normalized derivative $e^{-\alpha t} B'(t)$.}
        \label{fig:log-B}
    \end{subfigure}

    \caption{
        Numerical evaluation of the DDE solution for several values of $R$.
    }
    \label{fig:dde-numerical}
\end{figure}

Figure~\ref{fig:dde-numerical} shows $B'(t) e^{-\gamma t}$ for representative values of $R$. In all tested cases, the normalized derivative remains positive and stabilizes away from zero, providing numerical evidence that $B$ is nondecreasing and diverges to $+\infty$. Moreover, as expected, the limiting value is close to $0$ when $R$ is slightly above $R_c \approx 2.538$.

\section{Supplementary material for Section~\ref{sec:Smoothness}}
\label{app:Smoothness}

\begin{figure}[t]
    \centering
    \includegraphics[width=0.7\linewidth]{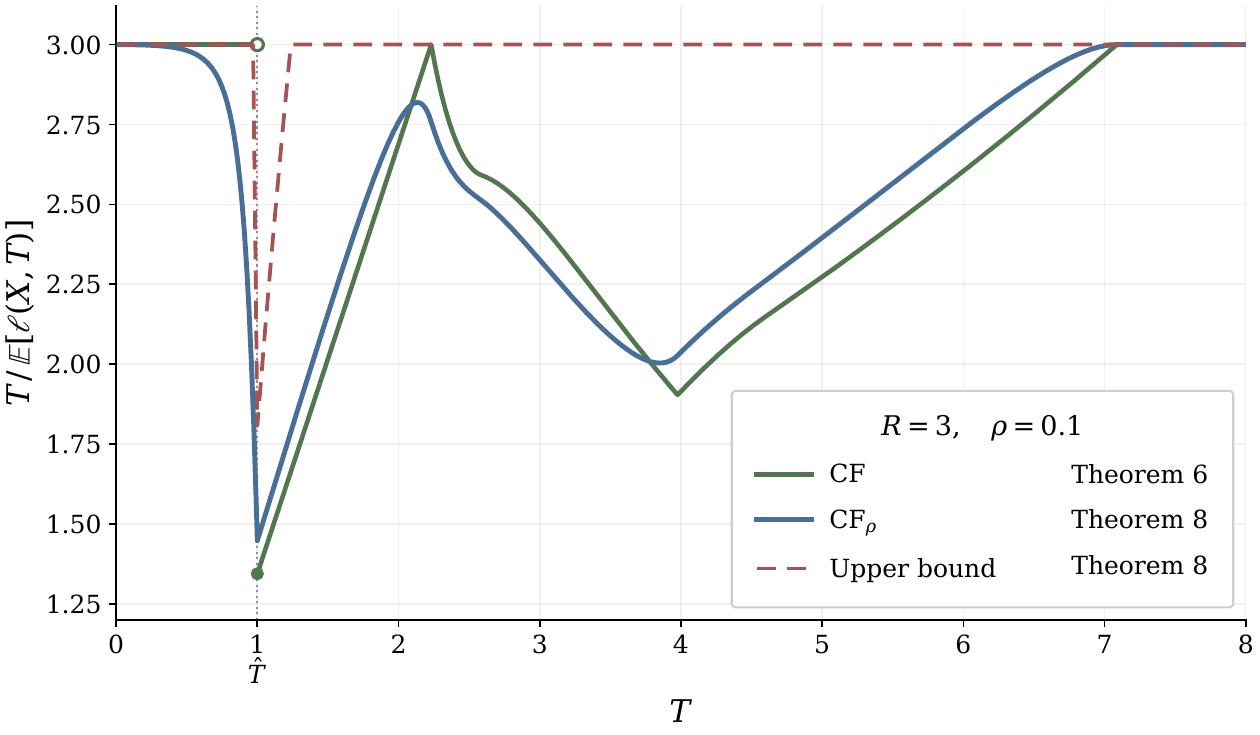}
    \caption{Normalized cost of CF and \cf\ as a function of the interruption time, together
    with the upper bound of Theorem~\ref{thm:smoothness_guarantees}. }
    \label{fig:acc_ratio_cf}
\end{figure}

We first illustrate in Figure~\ref{fig:acc_ratio_cf} the smoothness improvement achieved by \cf, introduced in Theorem~\ref{thm:smoothness_guarantees}, in comparison to the schedule \(\textrm{CF}\), from Theorem~\ref{thm:upper.easy}. The figure also depicts the upper bound of Theorem~\ref{thm:smoothness_guarantees} established below.

\subsection{Proof of Theorem~\ref{thm:smoothness_guarantees}}
\label{app:proof_smoothness_guarantee}

We first give a high-level description of the proof. We begin with a lemma establishing regularity of the normalized-cost function of CF, including local absolute continuity when \(T>\widehat T\) and a uniform bound on its logarithmic derivative. We then prove Theorem~\ref{thm:smoothness_guarantees}, fixing a prediction \(\widehat T>0\). First, we establish continuity of the smoothed normalized cost, showing that \cf is non-brittle. Next, we bound its harmonic representation by an arithmetic average and use the regularity lemma to quantify the consistency loss
:
\[
\np(\cf,\widehat T)-\np(\textrm{CF},\widehat T)
\leq L\Psi(\rho).
\]
Finally, writing
\(\eta=\max\{\widehat T/T,T/\widehat T\}-1\),
we analyze separately the cases \(T\geq\widehat T\) and \(T<\widehat T\). Logarithmic variation bounds, together with a bound on the probability of crossing the discontinuity, yield global estimates valid for every \(T>0\). Simplifying these estimates gives the stated guarantee, without an asymptotic expansion in \(\eta\). We first establish a regularity property of the normalized-cost function of $\mathrm{CF}$.

\begin{lemma}
\label{lem:CF-function-regularity}
Let $R>R_{\mathrm{th}}$, fix a prediction $\widehat T>0$, and let $\mathrm{CF}$ be the randomized schedule of Theorem~\ref{thm:upper.easy}. Define its normalized-cost function by
\[
f(T):=\np(\mathrm{CF},T), \qquad T>0.
\]
Then
\[
1\leq f(T)\leq R
\qquad\text{for every }T>0,
\]
and
\[
f(T)=R
\qquad\text{for }0<T<\widehat T.
\]

Moreover, $f$ is locally absolutely continuous on $[\widehat T,\infty)$. In particular, $f$ is continuous on $(0,\infty)\setminus\{\widehat T\}$ and right-continuous at $\widehat T$.

Let $\beta>0$ denote the exponent of the right exponential tail of the contract function defined in Theorem~\ref{thm:upper.easy}. Then the log-slope of $f$ is uniformly bounded:
\[
L:=
\sup_{\substack{T>\widehat T\\ f'(T)\text{ exists}}}
\left|T f'(T)\right|
\leq
R+\frac{R^2}{\beta}
<\infty.
\]
Consequently, for every $\widehat T\leq x\leq y$,
\[
|f(y)-f(x)|
\leq
L\log\frac{y}{x}.
\]

\end{lemma}

\begin{proof}[Proof of Lemma~\ref{lem:CF-function-regularity}]

By scaling invariance, it suffices to consider $\widehat T=1$. This change of variables preserves local absolute continuity. Moreover, at every corresponding differentiability point,
\[
T f'(T)
=\frac{T}{\widehat T}\,
f_1'\!\left(\frac{T}{\widehat T}\right),
\]
so it also preserves the bound on the logarithmic derivative. For the remainder of the proof, we work with prediction $1$ and write $f=f_1$.

Let $X_{\textrm{CF}}$ denote the randomized schedule induced by the contract function CF of Theorem~\ref{thm:upper.easy}. By Definition~\ref{def:contract.function}, for a uniform random shift $\lambda\in[0,1)$, contract $i\in\mathbb Z$ has length
\[
x_i=\textrm{CF}(i+\lambda)-\textrm{CF}(i-1+\lambda)
\]
and completes at time $\textrm{CF}(i+\lambda)$. Since every contract completed by time $T$ has length at most $T$, we have $\mathbb E[\ell(X_{\textrm{CF}},T)]\leq T$. Together with the $R$-robustness established in Theorem~\ref{thm:upper.easy}, this gives
\[
1\leq f(T)\leq R
\qquad\text{for every }T>0.
\]
We next prove that $f(T)=R$ for every $0<T<1$. By~\eqref{eq:B.simple}, 
\[ 
\textrm{CF}(t)=e^{\alpha(t+\tau)},\qquad t<-\tau,
\] 
where \(\alpha\) is the larger of the two positive solutions of \(\Phi(x)=R\). On $(-\infty,-\tau)$, $\textrm{CF}$ is strictly increasing and maps this interval onto $(0,1)$. Thus, for any $T\in(0,1)$, there is a unique
\[
t=\frac{\log T}{\alpha}-\tau<-\tau \qquad\text{such that }\textrm{CF}(t)=T.
\]
Fix a shift $\lambda\in[0,1)$ and set $j=\lfloor t-\lambda\rfloor$. The contracts completed by time $T$ are exactly those with indices $i\leq j$, since $\textrm{CF}$ is strictly increasing on $(-\infty,-\tau)$ and $\textrm{CF}(u)\geq 1>T$ for every $u\geq-\tau$. Moreover, for each $i\leq j$, both arguments defining $x_i$ belong to $(-\infty,-\tau)$, where $\textrm{CF}$ is exponential. Hence,
\[
x_i=(1-e^{-\alpha})e^{\alpha(i+\lambda+\tau)}.
\]
These lengths are strictly increasing in $i$. Consequently, contract $j$ is the longest completed contract, and $\ell(X_\textrm{CF},T)=x_j$.

As in the proof of Proposition~\ref{prop:contract.function}, the fractional part \( \sigma=t-\lambda-\lfloor t-\lambda\rfloor \) is uniform on $[0,1)$, and $j+\lambda=t-\sigma$. Therefore,
\[
\ell(X_{\textrm{CF}},T)
=T(1-e^{-\alpha})e^{-\alpha\sigma},
\]
and hence
\[
\mathbb E[\ell(X_{\textrm{CF}},T)]
=T(1-e^{-\alpha})\int_0^1 e^{-\alpha s}\,ds
=T\frac{(1-e^{-\alpha})^2}{\alpha}
=\frac{T}{R},
\]
where the last equality follows from $\Phi(\alpha)=R$.
Thus $f(T)=R$ for every $0<T<1$.

We now establish regularity on $[1,\infty)$. Define
\[
m(T):=\mathbb E[\ell(X_\textrm{CF},T)]=\frac{T}{f(T)}.
\]

Recall $R\tau>1$, as established in the proof of Theorem~\ref{thm:upper.easy}. For $t>0$, we have
\[
\textrm{CF}(t)=R\tau e^{\beta t},
\]
where $\beta$ is the smaller of the two positive solutions of $\Phi(x)=R$. The range of $\textrm{CF}$ over this interval is $(R\tau,\infty)$. Hence, above time $1$ completion times can only occur in $(R\tau,\infty)$. To quantify these completions, recall that for every nonnegative measurable function $h$,
\[
\mathbb E_\lambda\!\left[
\sum_{i\in\mathbb Z}h(i+\lambda)
\right]
=\sum_{i\in\mathbb Z}\int_0^1h(i+\lambda)\,d\lambda
=\int_{\mathbb R}h(v)\,dv,
\]
by Tonelli's theorem. Applying this identity to $\textrm{CF}$ over $(0,\infty)$ and making the substitution $u=R\tau e^{\beta v}$ shows that, for every nonnegative measurable function $q$,\[
\mathbb E_\lambda\!\left[
\sum_{\substack{i\in\mathbb Z\\ i+\lambda>0}}
q\bigl(\textrm{CF}(i+\lambda)\bigr)
\right]
= \int_{0} ^\infty q\left(R\tau e^{\beta v}\right)dv=\int_{R\tau} ^\infty q(u)\frac{du}{\beta u}.
\]
Thus, the expected density of completion times is $1/(\beta u)$ on $(R\tau,\infty)$ and zero on $(1,R\tau]$. More precisely, for any interval $I\subset(R\tau,\infty)$, the expected number of contracts completing in $I$ is
\[
\int_I \frac{du}{\beta u},
\]
whereas no contract can complete in $(1,R\tau]$.

For a fixed shift, the longest completed contract is nondecreasing in time and changes only at completion times. At a completion time $u$, its increase is at most the length of the newly completed contract, which is itself at most $u$. Consequently, for every $1\leq x\leq y$,

\begin{equation}
    0\leq m(y)-m(x)
    \leq \mathbb E_\lambda\!\left[ \sum_{\substack{i\in\mathbb Z\\
        x<\textrm{CF}(i+\lambda)\leq y}}    \textrm{CF}(i+\lambda)  \right] 
    =\int_{(x,y]}\frac{u\mathbf{1}_{\{u>R\tau\}}}{\beta u} du
    \leq\frac{y-x}{\beta}.
\end{equation}

In particular, $m$ is nondecreasing and Lipschitz continuous on $[1,\infty)$. Since $m(T)=T/f(T)\geq T/R>0$, its reciprocal is Lipschitz continuous on every compact subinterval of $[1,\infty)$. It follows that $f(T)=T/m(T)$ is locally absolutely continuous on $[1,\infty)$. In particular, $f$ is continuous on $(1,\infty)$ and right-continuous at $1$. Together with $f(T)=R$ on $(0,1)$, this proves continuity on $(0,\infty)\setminus\{1\}$.

At every $T>1$ where $f$ is differentiable, the identity $m(T)=T/f(T)$ implies that $m$ is differentiable at $T$, with
\[
m'(T)=\frac{f(T)-Tf'(T)}{f(T)^2}.
\]
The preceding Lipschitz and monotonicity bounds imply $0\leq m'(T)\leq1/\beta$ at every such point. Hence
\[
Tf'(T)=f(T)-f(T)^2m'(T),
\]
and therefore
\[
|Tf'(T)|
\leq f(T)+f(T)^2m'(T)
\leq R+\frac{R^2}{\beta}.
\]
Taking the supremum over all differentiability points $T>1$ gives
\[
L\leq R+\frac{R^2}{\beta}<\infty.
\]

Finally, local absolute continuity implies that, for every
$1\leq x\leq y$,
\[
|f(y)-f(x)|
\leq\int_x^y|f'(u)|\,du
\leq L\int_x^y\frac{du}{u}
=L\log\frac{y}{x}.
\]
Scaling back from prediction $1$ to $\widehat T$ yields all the claimed properties.
\end{proof}


\begin{proof}[Proof of Theorem~\ref{thm:smoothness_guarantees}]
Let $R>R_{\mathrm{th}}$, $\rho\in(0,1]$ and $\widehat T>0$. We denote by CF\((\widehat T)\) the learning-augmented schedule that observes the prediction \(\widehat T\), and simply by CF when the prediction is clear from the context. Let CF denote the schedule from Theorem~\ref{thm:upper.easy}, and \cf for its smoothed version discussed in Theorem~\ref{thm:smoothness_guarantees}.

A key property of the construction is its scaling invariance. Consider two predictions $\widehat T,\widehat T '>0$, and their respective induced schedules CF$(\widehat T)$ and CF$(\widehat T ')$. Hence, for every $T>0$, the normalized-cost of CF$(\widehat T)$ and CF$(\widehat T ')$ coincide up to a horizontal scaling by $\widehat T  / \widehat T '$. More precisely,
\begin{equation}
\np(\textrm{CF}(\widehat T' ),T)
=
\np\left(\textrm{CF}(\widehat T), T\frac{\widehat T}{\widehat T'}\right).
\label{eq:scaling_inv_smooth}
\end{equation}

Recall that for any randomized schedule $X$, $\np(X,T)=T/\mathbb E[\ell(X,T)]$. Conditional on the
smoothing noise $\xi$, scaling invariance therefore gives expected reward
$T/f(T(1+\rho\xi))$. Considering \ref{eq:scaling_inv_smooth}, with \(\widehat T ' = \widetilde T = \widehat T / (1+ \rho \xi)\) : 
\begin{align*}
    \frac{T}{\mathbb E[\ell(\cf(\widehat{T}),T)\mid\xi]} 
    &= \np(\mathrm{CF}(\widetilde T),T)
    =\np\!\left(
    \mathrm{CF}(\widehat T),
    T\frac{\widehat T}{\widetilde T}
    \right).
\end{align*}
Then, 
\begin{align*}
    \np(\cf(\widehat T),T)
    &=\frac{T}{\mathbb E[\ell(\cf(\widehat T),T)]}\\[2mm]
    &=\frac{T}{
    \mathbb E_\xi\!\left[
    \mathbb E[\ell(\mathrm{CF}(\widetilde T),T)\mid\xi]
    \right]}
    =\frac{T}{
    \mathbb E_\xi\!\left[
    \frac{T}{f(T(1+\rho\xi))}
    \right]}\\[2mm]
    &=\frac{T}{
    T\,\mathbb E_\xi\!\left[
    \frac{1}{f(T(1+\rho\xi))}
    \right]}
    =
    \left(\mathbb E_\xi\!\left[
    \frac{1}{f(T(1+\rho\xi))}
    \right]\right)^{-1}.
\end{align*}
For simplicity we write $f(T)=\np(\textrm{CF},T)$,\;
$g(T)=\np(\cf,T)$, and $C=f(\widehat T)$. Hence, 
\begin{align}
g(T) = \left(\mathbb E_\xi\left[\frac{1}{f(T(1+\rho\xi))}\right]\right)^{-1} &\leq \mathbb E_\xi\left[f(T(1+\rho\xi))\right]\\
 &=\int_0^\infty f(T(1+\rho s))\frac{2}{(1+s)^3}\,ds :=\bar g(T),
\label{eq:expected_scaling_smooth}
\end{align}
where the inequality is the harmonic--arithmetic mean inequality. Moreover, since $f(T)\leq R$ for every $T>0$ by the $R$-robustness of CF, we have $g(T) \leq \bar g(T)\leq R$.

By Lemma~\ref{lem:CF-function-regularity}, the normalized-cost function $f$ of $\mathrm{CF}$ is continuous except possibly at $T=\widehat T$, and satisfies $1\le f\le R$. We first use these properties to show that the normalized-cost function $g$ of the smoothed schedule $\cf$ is continuous in $T$. First, we verify that the function 
\begin{equation}
    s\longmapsto \frac{1}{f(T(1+\rho s))}\frac{2}{(1+s)^3}.
    \label{def:function_DCT}
\end{equation}

satisfies the assumptions of the \emph{Dominated Convergence Theorem} (DCT). For any $T>0$, consider a sequence $T_n\to T>0$. The only possible discontinuity of $f$ is at $\widehat T$, which corresponds to at most one value of $s\geq0$ such that $T(1+\rho s)=\widehat T$. Outside this set of Lebesgue measure zero,
\[
\frac{1}{f(T_n(1+\rho s))}\frac{2}{(1+s)^3}
\longrightarrow
\frac{1}{f(T(1+\rho s))}\frac{2}{(1+s)^3}.
\]
Moreover, since $f\geq1$,
\begin{equation}
    \left|\frac{1}{f(T_n(1+\rho s))}\frac{2}{(1+s)^3}\right|
    \leq \frac{2}{(1+s)^3},
\end{equation}
and the right-hand side is integrable on $[0,\infty)$ since it is the density of $\xi$.
The DCT gives
\[
    \int_0^\infty \frac{1}{f(T_n(1+\rho s))}\frac{2}{(1+s)^3}\,ds
    \longrightarrow
    \int_0^\infty \frac{1}{f(T(1+\rho s))}\frac{2}{(1+s)^3}\,ds.
\]
Both integrals are at least $1/R$, since $f\leq R$. Since $x\mapsto1/x$ is continuous on $(0,\infty)$, Eq.~\eqref{eq:expected_scaling_smooth} therefore gives $g(T_n)\to g(T)$.

The normalized cost $T \to \np(\cf,T)$ is continuous and \cf is non-brittle.   

We now bound the arithmetic upper bound $\bar g$ for arbitrary prediction errors. Since $f$ has a discontinuity at $\widehat T$, we analyze separately the cases \(T\geq\widehat T\) and \(T<\widehat T\). We combine the resulting estimates into a global bound to recover the guarantees of Theorem~\ref{thm:smoothness_guarantees}.

By Lemma~\ref{lem:CF-function-regularity}, $L$ is finite and, for every $\widehat T\le x\le y$,
\begin{equation}
|f(y)-f(x)|\le L\log\frac{y}{x}.
\label{eq:smooth_log_increment}
\end{equation}
In particular, taking $x=\widehat T$ and $y=T$, and recalling that $C=f(\widehat T)$, we obtain
\[
f(T)\le C+L\log\frac{T}{\widehat T},
\qquad T\ge\widehat T.
\]

At perfect prediction, $T=\widehat T$, the arithmetic upper bound satisfies 

\begin{align}
    \bar g(\widehat T) 
    & = \mathbb E_\xi \left[f(\widehat T (1+\rho\xi))\right] \nonumber\\
    &\leq C + L\mathbb E_\xi \left[ \log(1+\rho\xi) \right]\nonumber\\
    &= C + L\Psi(\rho).
    \label{eq:order_approx_cons}
\end{align}

Hence, \(\cons(\cf)=g(\widehat T)\leq \bar g(\widehat T)\leq C+L\Psi(\rho)\). Thus, the gain in smoothness comes at a controlled consistency cost, upper bounded by \(L\Psi(\rho)\). Since $\Psi(\rho)\leq1/2$, the dependence on the smoothing parameter remains controlled. The quantity $L$ provides a uniform global control on the log-slope of $f$, and therefore need not tightly capture the local consistency loss induced by smoothing. Nevertheless, it admits the upper bound $L\leq R+R^2/\beta$, where $\beta$ is defined in Theorem~\ref{thm:upper.easy}.

Therefore, an explicit expression for $\Psi(\rho)$ is obtained by integration by parts followed by the substitution $x=(1+s)^{-1}$:
\[
\Psi(\rho)=\int_0^\infty\frac{\rho}{(1+\rho s)(1+s)^2}\,ds
=\int_0^1\frac{\rho x}{\rho+(1-\rho)x}\,dx
=\begin{cases}
\displaystyle\frac{\rho(1-\rho+\rho\log\rho)}{(1-\rho)^2},&0<\rho<1,\\[1ex]
\displaystyle\frac12,&\rho=1.
\end{cases}
\]

Having bounded the consistency loss induced by smoothing, we now study the dependence of the smoothed normalized cost on the prediction error. We first treat the non-brittle case of CF. Let $T\geq\widehat T$, and write $T=\widehat T(1+\eta)$ with $\eta\geq0$. By~\eqref{eq:expected_scaling_smooth},
\[
\bar g(T)-\bar g(\widehat T)
=\int_0^\infty
\left[f\bigl(\widehat T(1+\eta)(1+\rho s)\bigr)
-f\bigl(\widehat T(1+\rho s)\bigr)\right]
\frac{2}{(1+s)^3}\,ds.
\]
Both arguments of $f$ belong to $[\widehat T,\infty)$, and their ratio
is $1+\eta$. Thus~\eqref{eq:smooth_log_increment} bounds the absolute
value of their difference by $L\log(1+\eta)$, uniformly in $s$.
Integration considering the probability density gives
\[
|\bar g(T)-\bar g(\widehat T)|\leq L\log(1+\eta).
\]
Combining this with~\eqref{eq:order_approx_cons} and $g\leq\bar g$, we obtain
\begin{equation}
g(T)\leq\bar g(T)\leq C+L\Psi(\rho)+L\log(1+\eta),
\qquad T\geq\widehat T.
\label{eq:smooth_global_right}
\end{equation}
This estimate holds for every $\eta\geq0$.

Now consider the brittle case of CF, when
$T<\widehat T=T(1+\eta)$ with $\eta>0$.
The smoothing mechanism is efficient when the perturbed prediction satisfies \(\widetilde T\leq T\) if and only if \(\xi\geq\eta/\rho\), since

\begin{equation}
    \widetilde T = \frac{\widehat{T}}{1+\rho \xi} = T\frac{1+\eta}{1+\rho \xi}.
\end{equation}

Hence by Lemma~\ref{lem:CF-function-regularity} for any \(s<\eta/\rho\,, f\left(\widehat T \frac{1+\rho s}{1+\eta}\right)= R\) therefore

\begin{align}
    \bar g(T) &= \int_0^\infty f(T(1+\rho s)) \frac{2}{(1+s)^3}\,ds, \nonumber\\
         & =\int_0^{\eta / \rho} f\left(\widehat T \frac{1+\rho s}{1+\eta}\right) \frac{2}{(1+s)^3}\,ds + \int_{\eta / \rho}^\infty f\left(\widehat T \frac{1+\rho s}{1+\eta}\right) \frac{2}{(1+s)^3}\,ds, \nonumber\\ 
         & = R \int_0^{\eta / \rho} \frac{2}{(1+s)^3}\, ds + \int_{\eta / \rho}^\infty f\left(\widehat T \frac{1+\rho s}{1+\eta}\right) \frac{2}{(1+s)^3}\,ds, 
\label{eq:left_split}
\end{align}

To compare \(\bar g(T)\) with the perfect-prediction case \(\bar g(\widehat T)\), we use the same decomposition and obtain

\begin{align}
\bar g(T)-\bar g(\widehat T)
={}&
\int_0^{\eta/\rho}
\left[
R-f\bigl(\widehat T(1+\rho s)\bigr)
\right]
\frac{2}{(1+s)^3}\,ds
\label{eq:left_difference_boundary}\\
&+
\int_{\eta/\rho}^{\infty}
\left[
f\left(
\widehat T\frac{1+\rho s}{1+\eta}
\right)
-
f\bigl(\widehat T(1+\rho s)\bigr)
\right]
\frac{2}{(1+s)^3}\,ds.
\label{eq:left_difference_smooth}
\end{align}
The two terms capture two distinct effects. The first is due to the probability mass crossing the discontinuity of $f$ at \(\widehat T\), while the second measures the variation of $f$ between two arguments in \([\widehat T, \infty)\). We combine the first term with $\bar g(\widehat T)$ and bound the second term separately.

Combining $\bar g(\widehat T)$ with the first integral
in~\eqref{eq:left_difference_boundary}, and using
$f(\widehat T(1+\rho s))\leq C+L\log(1+\rho s)$, gives
\begin{align}
&\bar g(\widehat T)
+\int_0^{\eta/\rho}
\left[R-f\bigl(\widehat T(1+\rho s)\bigr)\right]
\frac{2}{(1+s)^3}\,ds \nonumber\\
&=R\left[1-\left(1+\frac{\eta}{\rho}\right)^{-2}\right]
+\int_{\eta/\rho}^{\infty}
f\bigl(\widehat T(1+\rho s)\bigr)
\frac{2}{(1+s)^3}\,ds \nonumber\\
&\leq C
+(R-C)\left[1-\left(1+\frac{\eta}{\rho}\right)^{-2}\right]
+L\int_{\eta/\rho}^{\infty}
\log(1+\rho s)\frac{2}{(1+s)^3}\,ds \nonumber\\
&\leq C+L\Psi(\rho)
+(R-C)\left[1-\left(1+\frac{\eta}{\rho}\right)^{-2}\right].
\label{eq:smooth_boundary_global}
\end{align}

We now turn to~\eqref{eq:left_difference_smooth}.
For $s\geq\eta/\rho$, we have
\[
\widehat T
\leq \widehat T\frac{1+\rho s}{1+\eta}
\leq \widehat T(1+\rho s).
\]
Both arguments belong to $[\widehat T,\infty)$
and their ratio is $1+\eta$. Applying
\eqref{eq:smooth_log_increment} gives
\[
\left|
f\left(\widehat T\frac{1+\rho s}{1+\eta}\right)
-f\bigl(\widehat T(1+\rho s)\bigr)
\right|
\leq L\log(1+\eta).
\]
Since
$\int_{\eta/\rho}^{\infty}2(1+s)^{-3}\,ds
=(1+\eta/\rho)^{-2}$, we obtain

\begin{align}
&\int_{\eta/\rho}^\infty
\left[f\left(\widehat T\frac{1+\rho s}{1+\eta}\right)
-f\bigl(\widehat T(1+\rho s)\bigr)\right]
\frac{2}{(1+s)^3}\,ds\nonumber\\
&\qquad\leq L\log(1+\eta)
\left(1+\frac{\eta}{\rho}\right)^{-2}.
\label{eq:smooth_displacement_global}
\end{align}

Combining~\eqref{eq:left_difference_boundary}--%
\eqref{eq:left_difference_smooth}
with~\eqref{eq:smooth_boundary_global}
and~\eqref{eq:smooth_displacement_global},
and using $g\leq\bar g$, yields

\begin{equation}
g(T)\leq C+L\Psi(\rho)+L\log(1+\eta)\left(1+\frac{\eta}{\rho}\right)^{-2}
+(R-C)\left[1-\left(1+\frac{\eta}{\rho}\right)^{-2}\right],
\quad T<\widehat T.
\label{eq:smooth_global_left}
\end{equation}

This estimate holds for every \(\eta>0\).

We can now combine the two cases to obtain a global bound valid for
any prediction error. From
Eqs.~\eqref{eq:smooth_global_right} and~\eqref{eq:smooth_global_left}, we obtain
\begin{equation}
    \begin{aligned}
        \np(\cf,T)
        &\leq
        C+L\Psi(\rho)\\
        &\quad +
        \begin{cases}
        \displaystyle
        L\log(1+\eta),
        & T\geq\widehat T,\\[2ex]
        \displaystyle
        (R-C)
        \left[
        1-\left(1+\frac{\eta}{\rho}\right)^{-2}
        \right]
        +
        L\log(1+\eta)
        \left(1+\frac{\eta}{\rho}\right)^{-2},
        & T<\widehat T.
        \end{cases}
    \end{aligned}
\label{eq:smooth_global_exact}
\end{equation}

This refined bound can be simplified using, for every $x\geq0$,
  \[
  \log(1+x)\leq x,
  \qquad
  1-(1+x)^{-2}
  =\int_0^x\frac{2}{(1+s)^3}\,ds
  \leq 2x,
  \qquad
  (1+x)^{-2}\leq1.
  \]

Applying these inequalities to~\eqref{eq:smooth_global_exact} yields
the following simpler global bound:
\begin{equation}
\np(\cf,T)
\leq
C+L\Psi(\rho)
+
\begin{cases}
L\eta,
& T\geq\widehat T,\\[1.5ex]
\displaystyle
\left(
L+\frac{2(R-C)}{\rho}
\right)\eta,
& T<\widehat T.
\end{cases}
\label{eq:smooth_global_bound}
\end{equation}

This holds for any prediction error $\eta$. The constants $C$ and $L$ depend only on $R$. Hence, Eq.~\eqref{eq:smooth_global_bound} establishes the claimed smoothness guarantee and completes the proof.
\end{proof}


\subsection{Proof of Theorem~\ref{thm:learning_smoothness}}
\label{app:learning-}

We prove Theorem~\ref{thm:learning_smoothness} using the global upper bound established in the proof of Theorem~\ref{thm:smoothness_guarantees}. Since Eq.~\eqref{eq:smooth_global_exact} holds for any fixed pair $(\widehat T,T)$, taking expectations with respect to their joint distribution $P$ yields a population upper bound. This upper bound depends on the smoothing parameter $\rho$. We then characterize the minimizer of its empirical counterpart over $n$ observations, denoted by $\rho_{n+1}$, and uniformly control the resulting estimation error over the smoothing parameter, which yields the statistical guarantee.

Throughout the proof, \(R\) is fixed within the range for which the construction CF is valid, \(C=\cons(\mathrm{CF})\), \(R>2.65>C\), and \(L>0\) is the finite logarithmic derivative bound introduced in the smoothness analysis of Section~\ref{subsec:smooth.simple}. All these quantities are fixed independently of the \(n\) observations used in the learning procedure of Section~\ref{subsec:smooth.learning}.

\subsubsection{Statistical setting}
\label{app:learning-setting}

We consider independent instances of the same fixed oracle: the pairs $(\widehat T_i,T_i)$, $i\geq1$, are independent and identically distributed, take values in $(0,\infty)^2$, and have common joint distribution $P$. This does not assume that $\widehat T_i$ and $T_i$ are independent within an instance. For example, a fixed deterministic oracle applied to independent identically distributed instances satisfies this model. The dependence on the fixed oracle is suppressed in the notation $\mathcal L_P$ and in the population expectations. Independence across instances is a statistical assumption in addition to the oracle using the same prediction mechanism.

Let \(\mathcal H_n=((\widehat T_i,T_i))_{i=1}^n\) denote the observed history. We select a smoothness parameter \(\rho_{n+1}\), measurable with respect to \(\mathcal H_n\). Although the next prediction \(\widehat T_{n+1}\) is available before execution, its value is not used to select \(\rho_{n+1}\). Hence, \(\rho_{n+1}\) captures the historical accuracy of the oracle globally, independently of the particular value of the next prediction.

The estimator $\rho_{n+1}$ should adapt to the historical prediction error of the oracle. Due to the asymmetry of the problem, with brittleness occurring when \(T<\widehat T\), the estimation of $\rho_{n+1}$ focuses on overprediction errors, namely when \(T<\widehat T\). The relevant statistic is the unconditional mean overprediction error, \(\mu=\mathbb E_P[(\hat T/T-1)_+]\). When \(T\geq\widehat T\), the potential benefit of the smoothing mechanism is limited. 

For a fixed $\rho \in (0,1]$, the expected normalized cost is
\begin{equation}\label{eq:app-learning-risk}
 \mathcal L_P(\rho)
 :=\mathbb E_{(\widehat T,T) \sim P}\!\left[\np
       (\cf(\widehat T),T)\right].
\end{equation}
In particular, independence of the next pair from $\mathcal H_n$ gives
\begin{equation}\label{eq:app-learning-next}
 \mathbb E_{(\widehat{T}_{n+1},T_{n+1})\sim P}\!\left[\np
 (\text{CF}_{\rho_{n+1}}(\widehat T_{n+1}),T_{n+1})
       \mid\mathcal H_n\right]
 =\mathcal L_P(\rho_{n+1}).
\end{equation}
This averages over the next instance, including its prediction; it is not
a guarantee conditional on a particular value of $\widehat T_{n+1}$.

For any \(\rho \in (0,1]\), we derive from \eqref{eq:smooth_global_exact} an upper bound for \(\mathcal L_P(\rho)\). \eqref{eq:smooth_global_exact} holds for every $T,\widehat T>0$ and $\rho\in(0,1]$, with $\eta_-=(\widehat T/T-1)_+$,
\begin{equation}\label{eq:app-learning-pointwise}
 \np(\cf(\widehat T),T)
 \leq\min\left\{R,\,
 C+L\Psi(\rho)+L|\log(T/\widehat T)|
       +\frac{2(R-C)\eta_-}{\rho}\right\}.
\end{equation}
Indeed, for $\eta=\max\{\widehat T/T,T/\widehat T\}-1$,
$\log(1+\eta)=|\log(T/\widehat T)|$,
$(1+\eta/\rho)^{-2}\leq1$, and
$1-(1+\eta/\rho)^{-2}\leq2\eta/\rho$.
The bound by $R$ follows from the same theorem.
Now let $\eta_-=(\widehat T/T-1)_+$,
$\mu=\mathbb E[\eta_-]$, and
$m_P=\mathbb E[|\log(T/\widehat T)|]$.
Taking expectations in \eqref{eq:app-learning-pointwise} gives
\begin{equation}\label{eq:app-learning-certificate}
 \mathcal L_P(\rho)\leq\min\{R,\mathcal U_P(\rho)\},\qquad
 \mathcal U_P(\rho)=C+Lm_P+J_P(\rho),
 \quad J_P(\rho)=L\Psi(\rho)+\frac{2(R-C)\mu}{\rho}.
\end{equation}

The quantity $\mathcal U_P$ is an upper bound on the expected normalized cost when $(\widehat T,T)$ is drawn from the distribution $P$. We choose the smoothing parameter to obtain the tightest such guarantee based on the observed history $\mathcal H_n$.

Let \(\varepsilon \in (0,1]\), we choose the value of $\rho\in[\varepsilon,1]$ that minimizes $J(\rho)$. Since this objective depends on the joint distribution $P$, its minimizer, denoted by $\rho_P$, also depends on $P$. We thus associate with each distribution $P$ a smoothing parameter $\rho_P$. Since $P$ is unknown, we use the observed history $\mathcal H_n$ to construct the empirical distribution $P_n$ and define the estimator
\[
    \rho_{n+1} := \rho_{P_n}.
\]
In the following, we characterize this estimator through the first-order optimality condition for the empirical objective $J$. This amounts to finding $\rho$ such that
\[
    G(\rho)= \rho^2\Psi '(\rho) = \frac{2(R-C)}{L}\mu.
\]
We next show that $G$ is invertible on its domain, which allows us to characterize the solution explicitly.

\begin{lemma}\label{lem:app-learning-G}
The function $G(\rho)=\rho^2\Psi'(\rho)$ is continuously differentiable
and strictly increasing on $(0,1)$, with
\[
 G(0^+)=0,\qquad G(1^-)=\frac13,
 \qquad G(\rho)\sim\rho^2\quad(\rho\to 0).
\]
It extends continuously to $(0,1]$ with $G(1)=1/3$ and has a continuous
inverse from $(0,1/3]$ to $(0,1]$, with $G^{-1}(1/3)=1$.
\end{lemma}
\begin{proof}
Differentiation under the expectation is justified by the dominated convergence theorem. Indeed,
\[
    0 \leq \frac{\xi}{1+\rho\xi} \leq \xi,
\]
with $\mathbb E[\xi]=1$, and the corresponding difference quotients are locally dominated by an integrable multiple of $\xi$.

Hence,\begin{equation}\label{eq:app-learning-psi-derivative}
 \Psi'(\rho)=\mathbb E\!\left[\frac{\xi}{1+\rho\xi}\right],
 \qquad G(\rho)=\mathbb E\!\left[\frac{\rho^2\xi}{1+\rho\xi}\right].
\end{equation}
The derivative of the integrand in the latter expectation is
\[
 \frac{\rho\xi(2+\rho\xi)}{(1+\rho\xi)^2}
 =1-\frac1{(1+\rho\xi)^2},
\]
which lies in $[0,1]$. This provides an integrable bound for a second
differentiation under the expectation and for continuity of the derivative.
Since $\xi>0$ almost surely,
\[
 G'(\rho)=\mathbb E\!\left[1-(1+\rho\xi)^{-2}\right]>0.
\]
At zero, dominated convergence in
\eqref{eq:app-learning-psi-derivative}, with dominating variable $\xi$,
gives $\Psi'(\rho)\to\mathbb E[\xi]=1$. Thus $G(\rho)/\rho^2\to1$.
At one, the integrand defining $G$ is bounded by $\xi$ for $0<\rho<1$,
so dominated convergence again gives
\[
 G(1^-)=\mathbb E\left[\frac{\xi}{1+\xi}\right]
 =\int_0^\infty\frac{2s}{(1+s)^4}\,ds
 =2\left(\frac12-\frac13\right)=\frac13.
\]
Continuity, strict increase and these endpoint limits prove the stated range
and the existence of the continuous inverse.
\end{proof}

We have established that we would ideally choose $\rho_{n+1}$ such that
\[
    G(\rho_{n+1})=\frac{2(R-C)}{L}\mu_n.
\]
However, the right-hand side may lie outside the range of $G$. First, if
\[
    \frac{2(R-C)}{L}\mu_n \geq \frac{1}{3},
\]
we set $\rho_{n+1}=1$, corresponding to the maximum amount of smoothing allowed in our setting.

The critical case occurs when
\[
    \frac{2(R-C)}{L}\mu_n=0,
\]
or equivalently when $\mu_n=0$, meaning that the oracle makes no overprediction in the observed history. Since we require $\rho>0$ to avoid the brittleness of the original algorithm, we cannot set $\rho_{n+1}=0$. To overcome this issue, we introduce a lower cutoff $\varepsilon\in(0,1]$ and set $\rho_{n+1}=\varepsilon$
whenever
\[
    \frac{2(R-C)}{L}\mu_n \leq G(\varepsilon).
\]
This cutoff allows the amount of smoothing to remain arbitrarily small
when the empirical prediction error is negligible, while still providing
protection when the empirical error is not representative of the expected
prediction error, as may occur when only a small number of observations is
available. Therefore, the cutoff should decrease with the sample size $n$.

We set
\[
    \varepsilon=n^{-1/4}.
\]
This choice balances the convergence rate of the final statistical
guarantee with the restriction of the estimator to the interval
$[\varepsilon,1]$.
Let \(1\geq\varepsilon>0\), we define the saturated inverse explicitly by
\begin{equation}\label{eq:app-learning-Q}
 Q_{\varepsilon}(z)=
 \begin{cases}
 \varepsilon,&z\leq G(\varepsilon),\\
 G^{-1}(z),&G(\varepsilon)<z<1/3,\\
 1,&z\geq 1/3.
 \end{cases}
\end{equation}

The function $Q_{\varepsilon}$ is continuous, including at both thresholds. The following lemma characterizes the optimal smoothing parameter.

\begin{lemma}
\label{lem:app-learning-min}
For any \(u\geq 0\), consider
\[
    J_u(\rho):=L\Psi(\rho)+\frac{2(R-C)u}{\rho}.
\]
Its unique minimizer over $[\varepsilon,1]$ is\[
\rho_u= Q_\varepsilon\left(\frac{2(R-C)u}{L}\right).
\]
\end{lemma}

\begin{proof}
The function is continuous on the compact interval $[\varepsilon,1]$, so it attains a minimum. Set $z=2(R-C)u/L$. Direct differentiation gives
\begin{equation}\label{eq:app-learning-sign}
 J_u'(\rho)=\frac{L}{\rho^2}\bigl(G(\rho)-z\bigr).
\end{equation}
Because $L/\rho^2>0$, the sign is exactly that of $G(\rho)-z$. If $z\leq G(\varepsilon)$, the derivative is strictly positive on $(\varepsilon,1)$, so the unique minimum is $\varepsilon$; this includes $z=G(\varepsilon)$. If $z\geq G(1)$, it is strictly negative on $(\varepsilon,1)$, so the unique minimum is $1$, including $z=G(1)$. Otherwise, the strictly increasing function $G$ crosses $z$ once, at $\rho=G^{-1}(z)$.The derivative is negative for \(\rho<G^{-1}(z)\) and positive for \(\rho>G^{-1}(z)\). The function therefore strictly decreases and then strictly increases, proving that \(G^{-1}(z)\) is the unique minimizer in this case. These cases give \eqref{eq:app-learning-Q}.
\end{proof}

We first define the estimator based on the observed history $\mathcal H_n$. We then derive an upper bound on its expected normalized cost $\mathcal L_P(\rho_{n+1})$ from the smoothness guarantee of Theorem~\ref{thm:smoothness_guarantees}. Assume the independent-instance setting for the observed data, with $n\geq1$ and $\eta<M$ almost surely for some $M>0$. Since $\eta_-\leq\eta<M$ almost surely and $|\log(T/\widehat T)|=\log(1+\eta)$, we have $m_P=\mathbb E|\log(T/\widehat T)|  \leq\log(1+M)<\infty$..

Define
\[
    \mu_n
    =
    \frac{1}{n}\sum_{i=1}^n
    \left(\frac{\widehat T_i}{T_i}-1\right)_+,
    \qquad
    \widehat m_n
    =
    \frac{1}{n}\sum_{i=1}^n
    \left|\log\left(\frac{T_i}{\widehat T_i}\right)\right|.
\]
We use these two empirical quantities to construct the empirical counterpart of $\mathcal U_P$ defined in Eq.~\eqref{eq:app-learning-certificate}. For any $\rho$, this gives
\[
    \widehat{\mathcal U}_n(\rho)
    =
    C+L\widehat m_n+ J_{P_n}(\rho),
    \qquad
     J_{P_n}(\rho)
    =
    L\Psi(\rho)
    +
    \frac{2(R-C)\mu_n}{\rho},
\]
where the first two terms of $\widehat{\mathcal U}_n(\rho)$ do not depend on $\rho$.

Applying Lemma~\ref{lem:app-learning-min} with $u=\mu_n$ therefore shows that the unique minimizer of $\widehat{\mathcal U}_n$ over $[\varepsilon,1]$ is
\begin{equation}
\label{eq:app-learning-estimator}
    \rho_{n+1}
    =
    Q_\varepsilon\!\left(
        \frac{2(R-C)}{L}\mu_n
    \right).
\end{equation}

Since $\mu_n$ is measurable with respect to the observed history $\mathcal H_n$ and $Q_\varepsilon$ is continuous, the estimator $\rho_{n+1}$ is also measurable with respect to $\mathcal H_n$. Likewise, the population minimizer over $[\varepsilon,1]$ is
\[
    \rho_{\varepsilon}^\star
    =
    Q_{\varepsilon}\!\left(
        \frac{2(R-C)}{L}\mu
    \right).
\]

We control the difference between $\mathcal{U}_P(\rho_{n+1})$ and $\mathcal{U}_P(\rho_\varepsilon^\star)$. Applying Hoeffding's inequality to the empirical mean $\mu_n$ yields
\[
    \mathbb{P}\!\left(
        \left|\mu_n-\mu\right|>x
    \right)
    \leq
    2\exp\left(-\frac{2nx^2}{M^2}\right),
    \qquad x>0.
\]
Consequently, for any $\delta \in (0,1)$, the event
\begin{equation}
\label{eq:app-learning-event}
    \mathcal E_n
    =
    \left\{
        \left|\mu_n-\mu\right|
        \leq \sigma_n
    \right\},
    \qquad
    \text{where }
    \sigma_n
    =
    M\sqrt{\frac{\log(2/\delta)}{2n}},
\end{equation}
has probability at least $1-\delta$.

Recall that $P_n$ denotes the empirical distribution of the observed sample $\mathcal H_n$. On $\mathcal E_n$, for every $\rho\in[\varepsilon,1]$, we have
\begin{equation}
\label{eq:app-learning-uniform}
    \left|
         J_{P_n}(\rho)-J_P(\rho)
    \right|
    =
    \frac{2(R-C)}{\rho}
    \left|\mu_n-\mu\right|
    \leq
    \frac{2(R-C)}{\varepsilon}\sigma_n
    =:d_n.
\end{equation}
This single event controls all $\rho$ simultaneously, since the only random deviation is the scalar error in Eq.~\eqref{eq:app-learning-event}. Hence, no union bound over the parameter space is needed, and the inequality can in particular be evaluated at $\rho_{n+1}$.

Using Eq.~\eqref{eq:app-learning-uniform} at $\rho_{n+1}$ and $\rho_\varepsilon^\star$, together with the empirical optimality of $\rho_{n+1}$, gives
\begin{equation}
\begin{aligned}
    J_P(\rho_{n+1})
    &\leq
     J_{P_n}(\rho_{n+1})+d_n \\
    &\leq
     J_{P_n}(\rho_\varepsilon^\star)+d_n \\
    &\leq
    J_P(\rho_\varepsilon^\star)+2d_n.
\end{aligned}
\end{equation}

Adding $C+Lm_P$ to both sides and substituting the value of $d_n$ yields
\begin{equation}
\label{eq:app-learning-excess}
    \mathcal U_P(\rho_{n+1})
    \leq
    \inf_{\rho\in[\varepsilon,1]}\mathcal U_P(\rho)
    +
    \frac{4(R-C)M}{\varepsilon}
    \sqrt{\frac{\log(2/\delta)}{2n}}.
\end{equation}

The deterministic bound in Eq.~\eqref{eq:app-learning-certificate} holds for every $\rho\in[\varepsilon,1]$, and hence also for the realized $\rho_{n+1}$. Combining it with Eq.~\eqref{eq:app-learning-excess}, on $\mathcal E_n$ we obtain
\begin{align}
\label{eq:app-learning-final}
    \mathcal L_P(\rho_{n+1})
    &\leq
    \min\left\{
        R,\,
        \inf_{\rho\in[\varepsilon,1]}\mathcal U_P(\rho)
        +
        \frac{4(R-C)M}{\varepsilon}
        \sqrt{\frac{\log(2/\delta)}{2n}}
    \right\} \\
    &=
    \min\left\{
        R,\,
        \inf_{\rho\in[\varepsilon,1]}\mathcal U_P(\rho)
        +
        4(R-C)M
        \sqrt{\frac{\log(2/\delta)}{2\sqrt n}}
    \right\},
\end{align}
where the last equality follows from $\varepsilon=n^{-1/4}$. The resulting algorithm remains $R$-robust, and the upper bound by $R$ holds even outside $\mathcal E_n$. For $n=1$, the admissible interval is $[\varepsilon,1]=\{1\}$, so the empirical and population minimizers both equal $1$.

Finally, we characterize the estimator in the small-error regime before saturation. By Lemma~\ref{lem:app-learning-G},
\[
    G(\rho)\sim\rho^2
    \qquad (\rho\to0).
\]
Since $G$ is strictly increasing with $G(0^+)=0$, this implies
\[
    G^{-1}(u)\sim\sqrt{u}
    \qquad (u\to0).
\]
Therefore, in the unsaturated regime,
\[
    G^{-1}\!\left(
        \frac{2(R-C)}{L}\mu_n
    \right)
    \sim
    \sqrt{
        \frac{2(R-C)}{L}\mu_n
    }
    \qquad (\mu_n\to0).
\]
\section{Experimental evaluation}
\label{app:exp_eval}

We report supplemental experiments for  Section~\ref{sec:experimental_evaluation}. We first describe the schedule denoted by AS, which is inspired by the randomized geometric construction of \citet{angelopoulos2026learning}. Their work studies the closely related online bidding problem, where an algorithm submits a sequence of bids until the first one that exceeds an unknown target. In this setting, there is no interruption time: the algorithm pays the total length of all contracts it has started, including those that fail to reach the target and the first one that succeeds.

We adapt this construction to our contract-scheduling setting. For
\(\alpha>1\) and \(\beta\in(0,1]\), define the contract function
\[
B_{\alpha,\beta}(t) = \widehat T \alpha^{\lfloor t\rfloor+\beta\{t\}-\beta},
\]
where \(\{t\}=t-\lfloor t\rfloor\). 

The scalar $\alpha^{-\beta}$ is chosen such that the left limit of the function at time \(1\) is equal to the prediction \(\widehat T\):
\[
B_{\alpha,\beta}(1^-)=\widehat T.
\]

Given a prediction \(\widehat T\), the schedule induced by $B_{\alpha,\beta}$ is the schedule $(X_i)_i$, where for  \(\lambda\sim\mathrm{Unif}[0,1]\), we have 
\[
x_i =
 B_{\alpha,\beta}(i+\lambda) - B_{\alpha,\beta}(i-1+\lambda) = \frac{\alpha-1}{\alpha}B_{\alpha,\beta}(i+\lambda),
\qquad i\in\mathbb Z .
\]
Equivalently, since \(\{i+\lambda\}=\lambda\), this can be written as
\[
x_i
=
\widehat T\frac{\alpha-1}{\alpha}
\alpha^{\,i+\beta\lambda-\beta},
\qquad i\in\mathbb Z .
\]
Thus, AS is a geometric
contract schedule with base \(\alpha\).

Following an analysis along the lines of~\cite{angelopoulos2026learning}, for every \(\alpha\) and \(\beta\), we obtain the following expressions for the consistency and the robustness of the schedule. 

\[
\rob(B_{\alpha,\beta})
=
\frac{\alpha^2\beta\log(\alpha)}
{(\alpha-1)(\alpha^\beta-1)}.\qquad 
\cons(B_{\alpha,\beta})
=
\frac{\alpha^{\beta+1}\beta\log(\alpha)}
{(\alpha-1)(\alpha^\beta-1)}.
\]
For any given $R$, AS is defined as the schedule for which $\alpha, \beta$ are chosen so that $\rob(X)\leq R$ and $\cons(X)$ is minimized.

We also consider the optimal deterministic schedule DET from~\cite{DBLP:conf/aaai/0001K21}, which optimizes the deterministic consistency-robustness tradeoff. Note that this schedule can only be evaluated for $R\geq 4$, since no deterministic schedule can have robustness smaller than 4. DET is a brittle schedule; we define its smoothed variant by $\mathrm{DET}_\rho$, analogously to \cf and \(\mathrm{AS}_\rho\).

In the main paper we restricted our theoretical analysis to $\rho\in[0,1]$ for simplicity of exposition. However, as noted in~\citep{benomartradeoffs}, the smoothing readily extends to any $\rho>1$. Specifically, 
to investigate the behavior of the learning algorithm over a wider range of prediction-error variances $\sigma^2$, we extend the admissible range of the smoothing parameter in our empirical evaluation in Sections~\ref{sec:experimental_evaluation} and Appendix~\ref{app:exp_eval}: we use the definition of $\hat\rho$ from Theorem~\ref{thm:learning_smoothness} without truncating its value at $1$, namely for 
\[
\hat \rho
  =  G^{-1}\!\left(\,\max\!\left\{G(\varepsilon),\frac{2(R-C)}{L}\widehat\mu_{n}\right\}\right).
\]

\begin{figure}[t]
    \centering
        \includegraphics[width=\linewidth,
            ]{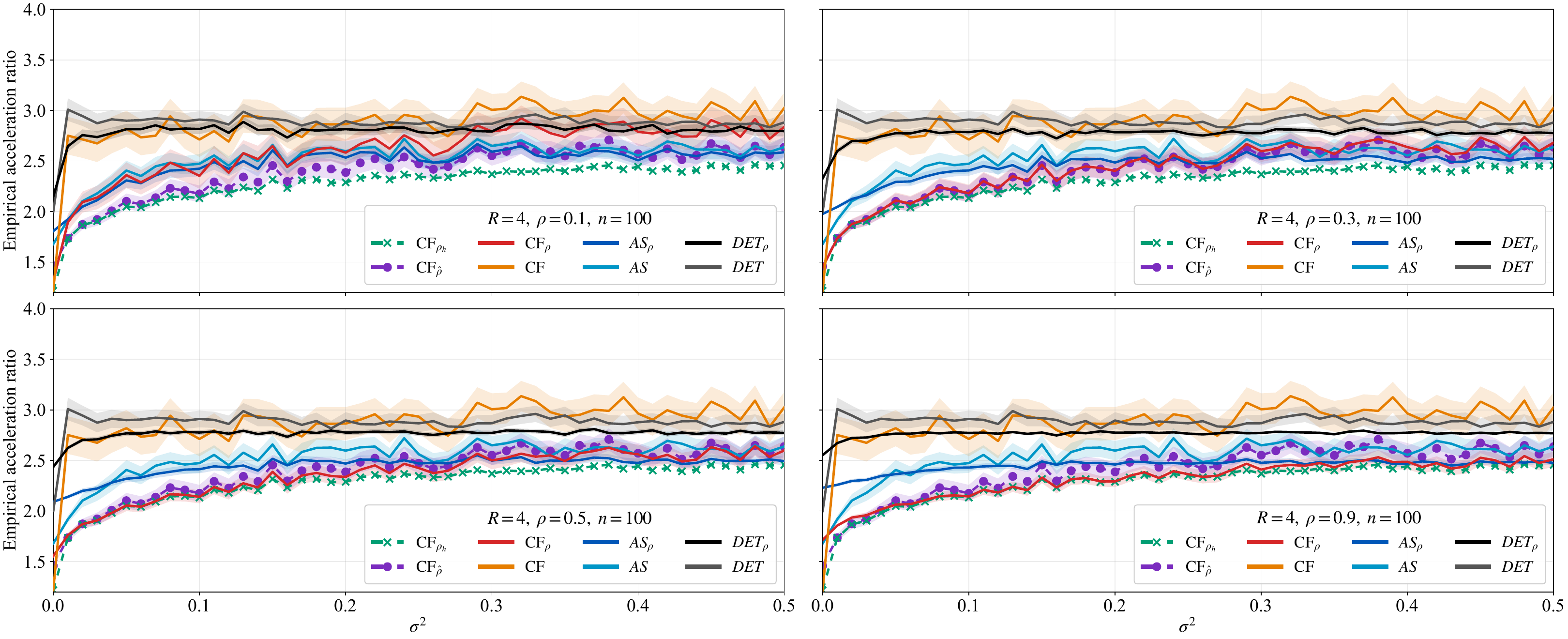}
    \caption{Empirical acceleration ratio as a function of \(\sigma^2\) for \(R=4\).}
    \label{fig:exp_result_R_4}
\end{figure}

\subsection{Comparison to deterministic algorithms for $R=4$}

The experimental results in Figure~\ref{fig:exp_result_R_4} broadly confirm the qualitative behavior observed for $R\in\{2.7,3\}$ under the distribution error $\widehat T=Te^Z$ with $Z\sim\mathcal{N}(0,\sigma^2)$. The smoothed CF schedules achieve low empirical acceleration ratios for small prediction errors and generally outperform $\mathrm{DET}$ and $\mathrm{DET}_\rho$. As the error increases, their performance deteriorates, while $\mathrm{AS}_\rho$ becomes competitive. The deterministic schedules exhibit similar performance for moderate to large errors, consistent with the periodic structure of the doubling schedule on the logarithmic scale.
The benefit of adaptive smoothing depends on the fixed parameter used for comparison. $\textsc{CF}_{\hat\rho}$ performs favorably against small fixed values of $\rho$, but this advantage diminishes for larger values such as  $\rho=0.9$. 

\subsection{Asymmetric errors}


We extend the empirical evaluation of Section~\ref{sec:experimental_evaluation} to strongly asymmetric and biased prediction errors. Specifically, we consider distributions $P$ for which $\widehat T/T=e^Z$, where $Z$ follows a skew-normal distribution with location 0, shape parameter $\alpha$ and variance $\sigma^2$. The shape parameter controls the direction and degree of asymmetry: positive values favor overprediction, while negative values favor underprediction. When $\alpha=0$, $Z$ follows the Gaussian distribution considered in Section~\ref{sec:experimental_evaluation}. In our experiments, we set $\alpha=3$ and $\alpha=-3$, corresponding to approximately $90\%$ overpredictions and underpredictions, respectively. To satisfy the bounded-error assumption of Theorem~\ref{thm:learning_smoothness}, we truncate the distribution of $Z$ to its $0.005$ and $0.995$ quantiles.

\begin{figure}[t]
    \centering

        \includegraphics[
            width=\linewidth,
        ]{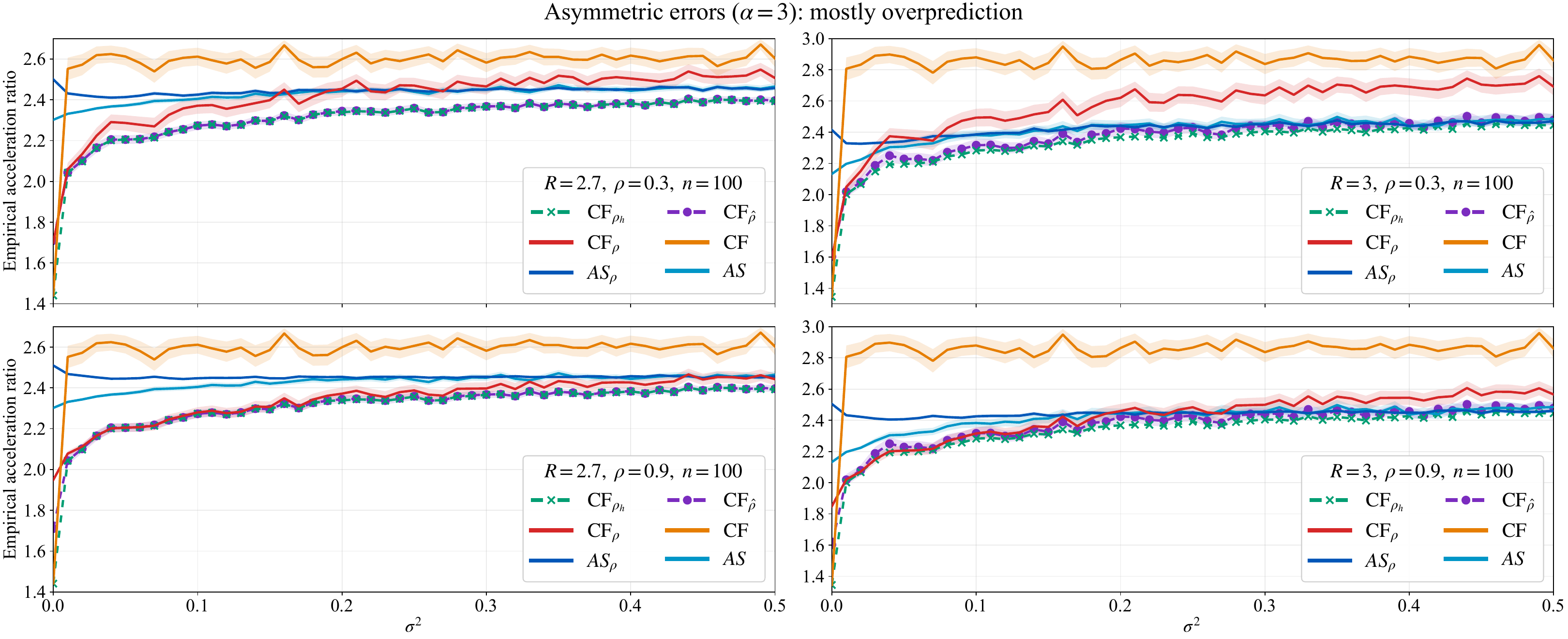}

        \includegraphics[
            width=\linewidth,
        ]{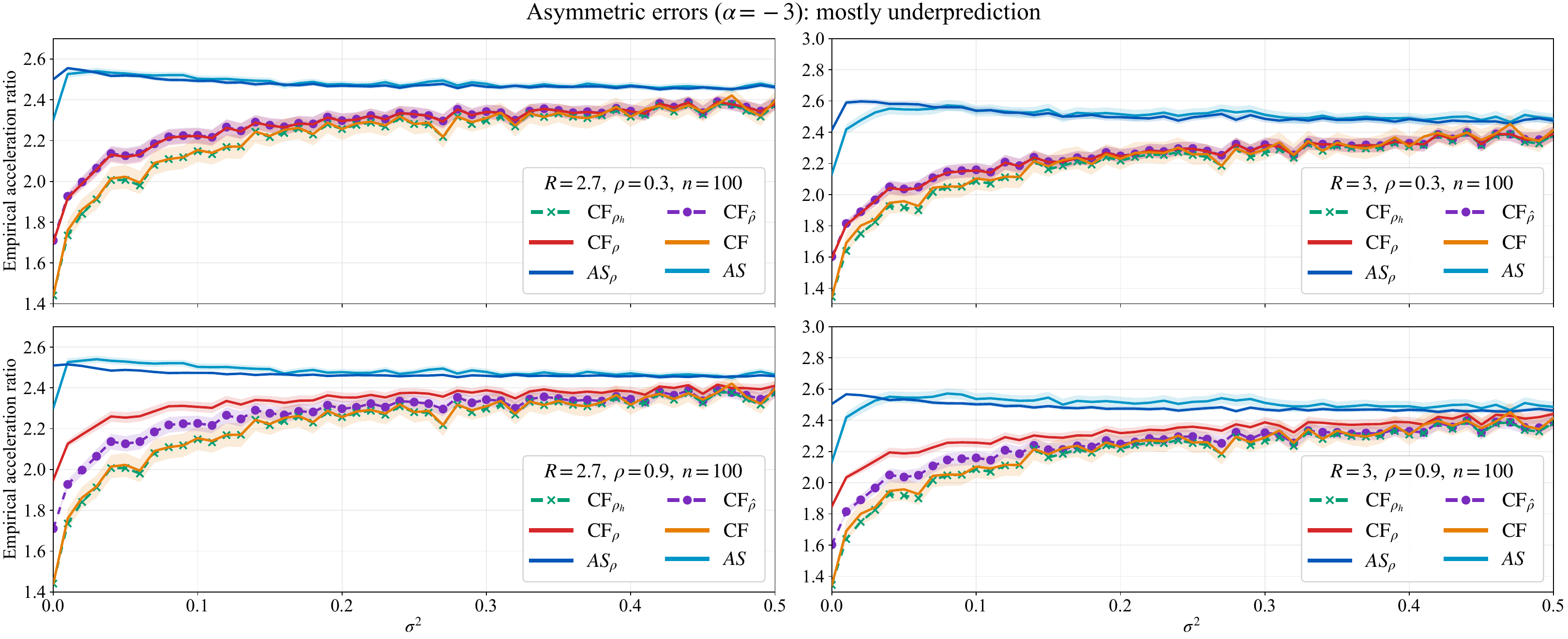}

    \caption{
Empirical acceleration ratio under asymmetric, biased prediction errors as a function of $\sigma^2$, for $R=2.7$ (left) and $R=3$ (right), with $\rho=0.3$ (top) and $\rho=0.9$ (bottom).
    }
    \label{fig:asymmetric_results}
\end{figure}

{\bf Results.}
Figure~\ref{fig:asymmetric_results} reports the empirical acceleration ratios obtained using the same evaluation as in Section~\ref{sec:experimental_evaluation}. The results reveal a clear contrast between overprediction ($\alpha=3$) and underprediction ($\alpha=-3$). In the challenging overprediction regime, only the adaptive algorithm $\textsc{CF}{\hat\rho}$ consistently outperforms AS and AS$_{\rho}$ across all tested configurations. In particular, $\textsc{CF}_{0.3}$ suffers from insufficient smoothing, while $\textsc{CF}_{0.9}$ achieves performance comparable to that of $\mathrm{AS}$ and $\mathrm{AS}_{\rho}$. 

In contrast, smoothing is less beneficial for underprediction ($\alpha=-3$). The unsmoothed algorithm $\textsc{CF}$ outperforms both $\textsc{CF}_{0.3}$ and $\textsc{CF}_{0.9}$, suggesting that the hindsight-optimal smoothing parameter is close to zero. The remaining gap between $\textsc{CF}_{\hat\rho}$ and $\textsc{CF}$ is explained by the constraint $\hat\rho\geq n^{-1/4}$ imposed in Theorem~\ref{thm:learning_smoothness}. As $n$ increases, this constraint becomes less restrictive, and $\textsc{CF}{\hat\rho}$ empirically approaches the performance of $\textsc{CF}_{\rho_h}$. These observations also provide empirical support for our choice to focus exclusively on overprediction errors when estimating $\hat\rho$, as smoothing appears unnecessary under predominantly underestimated interruption times.
These findings support the theoretical analysis in Section~\ref{subsec:smooth.simple}, suggesting that stronger smoothing is beneficial under substantial overprediction errors. 

\subsection{Symmetric errors}

We extend the empirical evaluation to symmetric and unbiased relative prediction errors. Specifically, we consider distributions $P$ for which $\frac{\widehat T}{T}-1=Z$, where $Z\sim\mathcal N(0,\sigma^2)$. Unlike the previous settings, the relative prediction error is Gaussian rather than log-normal. To satisfy the bounded-error assumption and ensure $\widehat T>0$, we truncate the distribution of $Z$ to $[-0.9,0.9]$. Since the truncation is symmetric, the relative prediction error remains symmetric and unbiased, yielding $\mathbb E_P[\widehat T]=T$. The empirical acceleration ratio is evaluated under the same protocol presented in Section~\ref{sec:experimental_evaluation}. 

\begin{figure}[t]
    \centering
        \includegraphics[
            width=\linewidth,
        ]{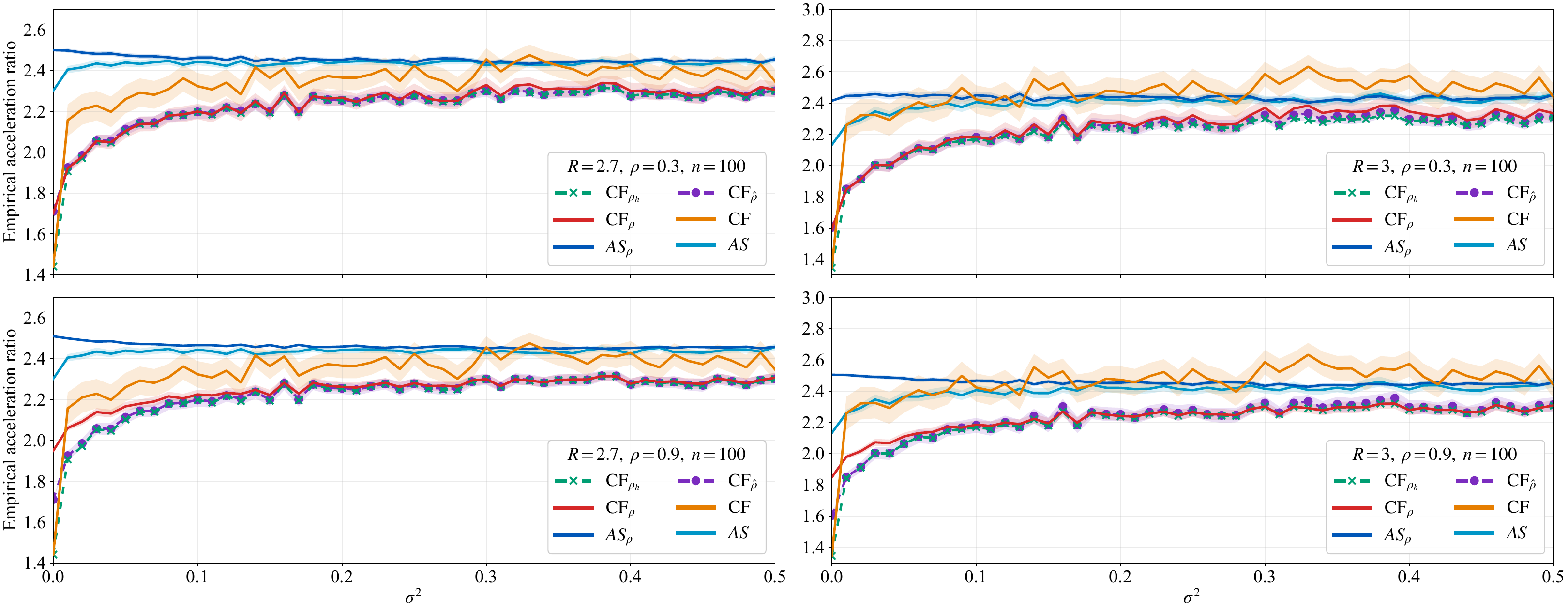}
    \caption{ Empirical acceleration ratio under symmetric, unbiased prediction errors as a function of $\sigma^2$, for $R=2.7$ (left) and $R=3$ (right), with $\rho=0.3$ (top) and $\rho=0.9$ (bottom).
    }
    \label{fig:symmetric_result}
\end{figure}

{\bf Results.} 
Figure~\ref{fig:symmetric_result} shows that we recover the qualitative trends observed in Section~\ref{sec:experimental_evaluation}. First, for small values of $\sigma^2$, CF outperforms $\mathrm{AS}$ and $\mathrm{AS}_{\rho}$. Second, for both $\rho\in\{0.3,0.9\}$, smoothing improves the performance of CF whenever $\sigma^2>0$. In particular, $\textsc{CF}_{0.3}$ performs better at low noise levels, whereas $\textsc{CF}_{0.9}$ becomes preferable as $\sigma^2$ increases.

Last, the adaptive algorithm $\textsc{CF}_{\hat\rho}$ performs well across the entire range of noise levels. Compared with each fixed smoothing parameter, it achieves comparable performance in the regime where that parameter is most effective, while outperforming it outside that regime. Specifically, by measuring the average difference between the empirical acceleration ratio of $\textsc{CF}_{\hat\rho}$ and the empirical acceleration ratio of the hindsight benchmark $\textsc{CF}_{\rho_h}$, we report a reduction of $58.47\%$ and $48.45\%$ relative to $\textsc{CF}_{0.3}$ and $\textsc{CF}_{0.9}$, respectively. These averages are computed over all tested values of $\sigma^2\in[0,0.5]$ and $R\in{2.7,3}$.

\subsection{Experiments on Convergence}

We investigate how the history size $n$ affects the convergence of the learned smoothing parameter $\hat\rho$ and the performance of the adaptive algorithm CF$_{\hat \rho}$. Recall that $\hat\rho$ estimates the minimizer of the upper bound in \eqref{eq:upper_bound_smooth}, denoted $\rho_{b}$, which may differ from the hindsight-optimal parameter $\rho_h$, defined as the minimizer of the expected loss in \eqref{eq:expected_loss}.

We considered $P$ in the family of log--normal distribution introduced in Section~\ref{sec:experimental_evaluation} with variance $\sigma^2$. For each $\sigma^2$ and history size $n$, we generate $500$ independent histories $\mathcal H_n^{(1)},\ldots,\mathcal H_n^{(500)}$, each containing $n$ prediction-interruption pairs. From each history $\mathcal H_n^{(j)}$, we compute the learned parameter $\hat\rho_n^{(j)}$ according to Theorem~\ref{thm:learning_smoothness}. To study convergence, we plot the average learned parameter
\(
\bar\rho_n=\frac{1}{500}\sum_{j=1}^{500}\hat\rho_n^{(j)}
\)
as a function of $n$, alongside the numerically computed values of $\rho_b$ and $\rho_h$, and the fixed parameters $\rho\in\{0.3,0.9\}$.

Beyond parameter convergence, we investigate how the discrepancy between the learned parameter $\hat\rho_n^{(j)}$ and the hindsight-optimal parameter $\rho_h$ translates into differences in empirical acceleration ratios as the history size $n$ increases.

For each history index $j$, we independently generate a set $\mathcal{E}^{(j)}= \{(\widehat{T_k^{(j)}}, T_k^{(j)})\}$ of $200$ prediction–interruption pairs from $P$, which is kept fixed across all history sizes $n$. We evaluate the learned algorithm using the parameter $\hat\rho_n^{(j)}$ obtained from its corresponding history, and average the resulting acceleration ratios over all $500$ sets $\mathcal{E}^{(j)}$ as the quantity :
\(
\frac{1}{500}\sum_{j=1}^{500}\frac{1}{200}\sum_{k=1}^{200}
\frac{T_k^{(j)}}{\widehat\ell(\textsc{CF}_{\hat\rho_n^{(j)}},T_k^{(j)})}, 
\)

with $\widehat\ell$ as defined in Section~\ref{sec:experimental_evaluation}. Importantly, this quantity evaluates the performance of the learning procedure across independent histories, rather than the performance of $\textsc{CF}_{\bar\rho_n}$. We use the same evaluation sets to compute the empirical acceleration ratios of $\textsc{CF}_{0.3}$, $\textsc{CF}_{0.9}$, $\textsc{CF}_{\rho_b}$, and $\textsc{CF}_{\rho_h}$.

\begin{figure}[t]
    \centering
        \centering
        \includegraphics[width=\linewidth]{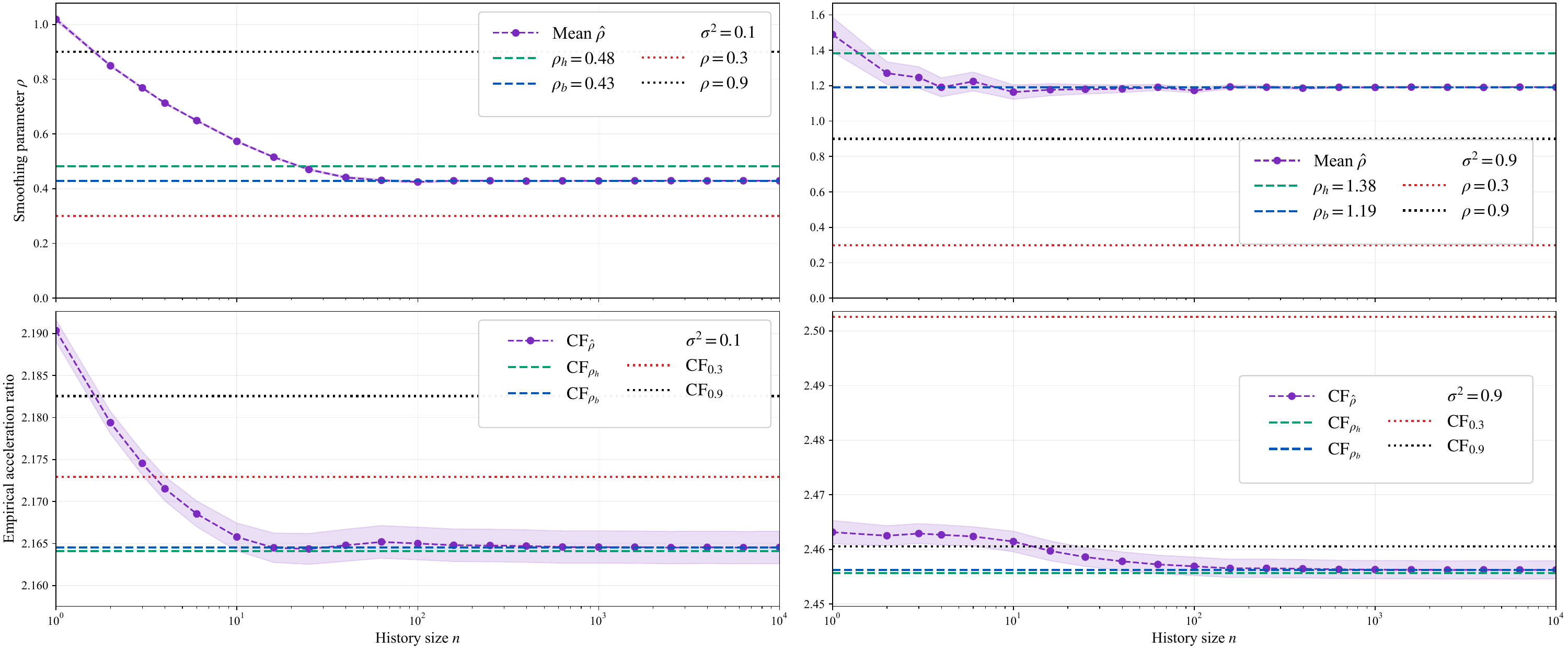}
  
    \caption{\centering 
    Average learned parameter (top) and empirical acceleration ratio (bottom) at $R=3$ with $\sigma^2=0.1$ (left) and $0.9$ (right).}
    \label{fig:convergence}
\end{figure}

{\bf Results.} 
We consider $R=3$. Figure~\ref{fig:convergence} presents the results for $\sigma^2\in\{0.1,0.9\}$. First, we observe that the upper-bound minimizer $\rho_b$ is relatively close to the hindsight-optimal parameter $\rho_h$ for the considered $\sigma^2$. Moreover, the average learned parameter $\bar\rho_n$ approaches $\rho_b$ rapidly, requiring approximately at most $30$ historical observations in the tested configurations. 

This convergence is also reflected in the empirical performance of the learned algorithm. After convergence, the average gap in empirical acceleration ratio to the hindsight benchmark $\textsc{CF}_{\rho_h}$ is reduced by $96.51\%$ and $92.55\%$ relative to the fixed choices $\textsc{CF}_{0.3}$ and $\textsc{CF}_{0.9}$, respectively, averaged over the two values of $\sigma^2$. These results highlight the benefits of adapting the smoothing parameter to the prediction-error distribution rather than using a fixed value.


Last, we remark that, in all our experiments, we compute the average largest contract $\widehat \ell$  by running  $3000$ times the algorithm to control the inner randomness of the algorithm. This value is based on an inner Monte Carlo convergence study (maximum relative RMSE below $0.16\%$ across the tested configurations).

\subsection{Pseudocode of the algorithm}
\label{app:pseudocode}
Algorithm~\ref{alg:unified_cf} provides unified pseudocode for $\textsc{CF}$, $\cf$, and $\textsc{CF}_{\hat\rho}$. It assumes a known, arbitrarily small lower bound $T_0>0$ on the interruption time. It constructs the contract function according to $R$, learns $\rho$ when the history is nonempty, and otherwise uses the input value, with the default value $\rho=0$ disabling smoothing. It then merges the prefix completed by $T_0$ and executes the remaining contracts according to the contract. It outputs the corresponding scheduling. The original setting is recovered in the limit as $T_0\downarrow0$.

\begin{algorithm}[t]
\caption{CF schedules.}
\label{alg:unified_cf}
\small

\begin{algorithmic}[1]
\Require Robustness $R\geq R^\ast$;
         prediction $\widehat T>0$;
         lower bound $T_0>0$ such that $T\geq T_0$;
         \Statex \hspace{\algorithmicindent}
         smoothing parameter $\rho\geq0$ (default $0$);
         history $\mathcal H_n$ (default $\varnothing$).
\Ensure Schedule $(X_j)_{j\geq0}$.

\State $\beta,\alpha\gets$ the positive solutions of
       $\Phi(x)=R$, with $\beta\leq\alpha$
\algstore{cfparameters}
\end{algorithmic}

\begin{CFblock}{teal}{
    \textit{Contract function}\\[3pt]
    $R\geq2.65$\\[3pt]
    Theorem~\ref{thm:upper.easy}
}
\begin{algorithmic}[1]
\algrestore{cfparameters}
\If{$R\geq2.65$}
    \State
        $\displaystyle
        \tau\gets1-\frac{\log(2-e^{-\alpha})}{\alpha}$
    \State
        $\displaystyle
        \mathrm{CF}(t)\gets
        \begin{cases}
            e^{\alpha(t+\tau)}, & t<-\tau,\\
            1, & -\tau\leq t\leq0,\\
            R\tau e^{\beta t}, & t>0.
        \end{cases}$
\algstore{cfeasy}
\end{algorithmic}
\end{CFblock}

\begin{CFblock}{cyan}{
    \textit{Contract function}\\[3pt]
    $R<2.65$\\[3pt]
    Theorem~\ref{thm:upper.hard}
}
\begin{algorithmic}[1]
\algrestore{cfeasy}
\Else
    \If{$R\geq 2.538$}
        \State
            $\displaystyle
            \tau\gets1-\frac{\log(2-e^{-\alpha})}{\alpha}$
    \Else
        \State Find $p\in
            \left[e^{-\alpha},(2-e^{-\alpha})^{-1}\right]$
            such that $\Xi_\alpha(p)=0$\vspace{3pt}
        \State
            $\displaystyle \tau\gets1+\frac{\log p}{\alpha}$
    \EndIf
    \State
        $\displaystyle
        \mathrm{CF}(t)\gets
        \begin{cases}
            e^{\alpha(t+\tau)}, & t<-\tau,\\
            1, & -\tau\leq t\leq0
        \end{cases}$\vspace{3pt}
    \State
        $\displaystyle
        \mathrm{CF}(0^+)\gets
        R\left[
            \tau+
            \frac{1-(2-e^{-\alpha})e^{\alpha(\tau-1)}}{\alpha}
        \right]$\vspace{3pt}
    \State Extend $\mathrm{CF}$ to $t>0$ by the method of steps:
    \Statex \hspace{\algorithmicindent}
        $\displaystyle
        \mathrm{CF}'(t)=
        R\bigl(
            \mathrm{CF}(t)
            -2\mathrm{CF}(t-1)
            +\mathrm{CF}(t-2)
        \bigr)$
\EndIf
\algstore{cfsetup}
\end{algorithmic}
\end{CFblock}

\begin{CFblock}{blue}{\textit{Learn smoothing}}
\begin{algorithmic}[1]
\algrestore{cfsetup}
\If{$\mathcal H_n\neq\varnothing $ and $R\geq2.65$}
    \State $n\gets|\mathcal H_n|$
    \State $\displaystyle
        \widehat\mu\gets
        \frac{1}{n}\sum_{j=1}^{n}
        \max\!\left\{\frac{\widehat T_j}{T_j}-1,0\right\}$
    \State $\varepsilon\gets n^{-1/4}$
    \State $\displaystyle
        \hat\rho\gets
        G^{-1}\!\left(
            \max\!\left\{
                G(\varepsilon),
                \frac{2(R-C_R)}{L_R}\widehat\mu
            \right\}
        \right)$
    \State $\rho\gets\hat\rho$
\EndIf
\algstore{cflearning}
\end{algorithmic}
\end{CFblock}

\begin{CFblock}{orange}{\textit{Smoothing mechanism}}
\begin{algorithmic}[1]
\algrestore{cflearning}
\If{$\rho=0$}
    \State $\widetilde T\gets\widehat T$
\Else
    \State $U\sim\mathcal U(0,1)$
    \State $\xi\gets U^{-1/2}-1$
    \State $\widetilde T\gets\widehat T/(1+\rho\xi)$
\EndIf
\algstore{cfsmoothing}
\end{algorithmic}
\end{CFblock}

\begin{algorithmic}[1]
\algrestore{cfsmoothing}
\State $\lambda\sim\mathcal U[0,1)$
\State Completion time:
       $S_i\gets\widetilde T\,\mathrm{CF}(i+\lambda)$,
       $\forall i\in\mathbb Z$
       \Comment{Scale on the prediction.}
\algstore{cfschedule}
\end{algorithmic}

\begin{CFblock}{violet}{\textit{Contract generation}}
\begin{algorithmic}[1]
\algrestore{cfschedule}
\State $k_0\gets\max\{i\in\mathbb Z:S_i\leq T_0\}$
\State $X_0\gets S_{k_0}$
       \Comment{Merge the prefix}
\State $X_j\gets S_{k_0+j}-S_{k_0+j-1}$,
       $\forall j\geq1$
\State \Return $(X_j)_{j\geq0}$
\end{algorithmic}
\end{CFblock}

\end{algorithm}

\end{document}